\documentclass[aps,prb,twocolumn,10pt,superscriptaddress,showpacs]{revtex4-2}
\usepackage{amsmath,extarrows,amssymb,graphics,epsfig,epstopdf,color,verbatim,ulem,braket,tabularx,multirow,array,diagbox,colortbl,hhline}
\usepackage[colorlinks,linkcolor=blue,citecolor=blue,urlcolor=blue]{hyperref}
\usepackage{physics}
\usepackage{bm}
\usepackage{blindtext}
\usepackage{booktabs}
\usepackage{csquotes}
\usepackage{slashed}
\usepackage{siunitx}
\graphicspath{{figs/}}

\begin{document}

\title{Continuous-time quantum Monte Carlo method for the transverse-field Ising model: algorithmic developments and benchmarks}

\author{Chun-Yang Wang}
\thanks{These authors contributed equally to this work.}
\affiliation{Institute of Modern Physics, Northwest University, Xi'an 710127, China}

\author{Qian Sun}
\thanks{These authors contributed equally to this work.}
\affiliation{School of Physics, Northwest University, Xi'an 710127, China}

\author{Yuan-Yao He}
\email{heyuanyao@nwu.edu.cn}
\affiliation{Institute of Modern Physics, Northwest University, Xi'an 710127, China}
\affiliation{Shaanxi Key Laboratory for Theoretical Physics Frontiers, Xi'an 710127, China}
\affiliation{Fundamental Discipline Research Center for Quantum Science and Technology of Shaanxi Province, Xi'an 710127, China}
\affiliation{Hefei National Laboratory, Hefei 230088, China}
%\affiliation{Peng Huanwu Center for Fundamental Theory, Xi'an 710127, China}

\begin{abstract}
Continuous-time quantum Monte Carlo (CT-QMC) algorithms, which eliminate time discretization errors, have become standard tools for simulating a broad class of quantum many-body systems. In this work, we revisit the CT-QMC method for the transverse-field Ising model proposed by Bl\"ote and Deng [Phys. Rev. E {\bf 66}, 066110 (2002)], and further develop complementary configuration update algorithms within that framework. The method employs a segment representation of spin worldlines in continuous imaginary time, thereby avoiding Trotter errors in the corresponding discrete-time formulation. In addition to the Wolff cluster update used previously, we introduce a time-only Wolff cluster update and a geometric cluster update to enhance the efficiency and applicability of the CT-QMC method. We then systematically benchmark the method against conventional discrete-time simulations for the two-dimensional transverse-field Ising model on various properties, including the fundamental observables, quantum criticality, and imaginary-time dynamics and spectral properties. Furthermore, we apply the improved CT-QMC method in the $J_1$-$J_2$ transverse-field Ising model and find that it remains robust and efficient in the presence of frustrating interactions. Our work demonstrates the broad applicability of the CT-QMC framework and paves the way for its extension to more complex systems, such as those with coupled fermions and Ising spins.
\end{abstract}

\date{\today}

\maketitle

%&&&&&&&&&&&&&&&&&&&&&&&&&&&&&&&&&&&&&&&&&&&&&&&&&&&&&&&&&&&&&&&&&&&&&&&&&&
%____________________________ New Section _________________________________
%&&&&&&&&&&&&&&&&&&&&&&&&&&&&&&&&&&&&&&&&&&&&&&&&&&&&&&&&&&&&&&&&&&&&&&&&&&
\section{Introduction}

Monte Carlo simulations of quantum many-body systems commonly employ an imaginary-time path-integral formulation~\cite{Feynman1953,Schultz1964,Linden1992,Ceperley1995,Foulkes2001}. In this framework, the partition function of a $D$-dimensional quantum system can be mapped onto that of an equivalent $(D+1)$-dimensional classical system~\cite{Suzuki1971,Suzuki1976,Suzuki1977,Barker1979,Sondhi1997}. The resulting configurations, represented by imaginary-time paths whose extent is set by inverse temperature $\beta=1/k_BT$, are then sampled using classical Monte Carlo algorithms~\cite{Metropolis1953,Hastings1970,Michael1986}. Conventionally, a discrete time mesh with a nonzero imaginary-time step $\Delta\tau$ is often applied to formulate and evaluate the path integral~\cite{Suzuki1971,Suzuki1976,Suzuki1977}. In such discrete-time approach, the imaginary-time evolution operator $e^{-\Delta\tau\hat{H}}$ is approximated using a Trotter-Suzuki decomposition~\cite{Suzuki1971,Suzuki1976,Trotter1959} for the noncommuting terms in the Hamiltonian $\hat{H}$, which introduces a systematic error known as the Trotter error that vanishes as $\Delta\tau\to0$. This error can grow with increasing system size and depends on model parameters~\cite{Trotter1959}, potentially compromising the reliability of simulation results, particularly for large systems. In practical simulations, an extrapolation to $\Delta\tau=0$ for measured observables is required to eliminate the Trotter error, which can be computationally demanding.

A representative example of the path-integral approach is the discrete-time quantum Monte Carlo (DT-QMC) method for the transverse-field Ising model (TFIM)~\cite{Suzuki1971,Suzuki1976,Suzuki1977,Moessner2001,Wang2017}. This model provides a simple and paradigmatic setting for studying quantum phase transitions~\cite{Sondhi1997,Vojta2003,Sachdev2011} in quantum spin systems. Through the quantum-to-classical mapping, the TFIM is transformed into a discrete and anisotropic classical Ising model in one higher dimension~\cite{Suzuki1976}, which can be simulated by Monte Carlo method using various update algorithms~\cite{Wang2017}, including the local Metropolis~\cite{Metropolis1953}, Swendsen-Wang cluster~\cite{Swendsen1987,Swendsen1990}, Wolff cluster~\cite{Wolff1989}, and geometric cluster~\cite{Blote1995,Heringa1998} updates. However, the anisotropy between the imaginary-time and spatial directions in the mapped Ising model becomes increasingly pronounced as $\Delta\tau\to0$~\cite{Suzuki1976}, which reduces the efficiency of the DT-QMC method and leads to practical difficulties in eliminating the Trotter error. To overcome this limitation, continuous-time quantum Monte Carlo (CT-QMC) method for the TFIM based on spin worldlines in imaginary time was developed using the Swendsen-Wang cluster~\cite{Pich1998,Rieger1999} and Wolff cluster~\cite{Deng2002} updates, and was applied to study the quantum criticality in the model. Yet, a systematic benchmark of this CT-QMC method, including its connection to the DT-QMC method and its applicability to the TFIM with frustrating interactions, remains lacking. 

Besides the above worldline-based CT-QMC method, there are other QMC methods for the TFIM that also operate directly in the continuous-time limit, such as the stochastic series expansion (SSE) QMC approach~\cite{Sandvik2003,Biswas2016,Zhou2022,Xu2025} and the worm-type QMC algorithm~\cite{Huang2020}. Although both approaches are efficient in simulating the TFIM, they face different challenges in practical applications. In the SSE-QMC framework, designing efficient cluster updates can be challenging for certain TFIM models and parameter regimes~\cite{Biswas2016,Xu2025}, whereas the worm-type algorithm encounters a sign problem in the presence of frustrating interactions~\cite{Huang2020}. By comparison, the worldline-based CT-QMC method represents a natural and direct implementation of the path-integral formulation for the TFIM. Its configuration is simply the continuous-time counterpart of classical Ising spin configuration, explicitly formulated by spin worldlines in imaginary time. The corresponding update schemes can be constructed directly in terms of these worldlines~\cite{Rieger1999,Deng2002}. This simple structure provides a natural and readily implementable framework for developing and analyzing Monte Carlo algorithms for the TFIM. Furthermore, the CT-QMC framework is particularly relevant for studying exotic quantum critical points and associated physics in the systems with coupled fermionic and quantum Ising degrees of freedom~\cite{Berg2012,Xu2017,Liu2018,Liu2019A,Xu2019,Hong2024,Schattner2016,Lederer2017,Grossman2021,He2018,Liu2026}.

In this work, we revisit and extend the path-integral CT-QMC method for the TFIM developed in Ref.~\cite{Deng2002}. Beyond the Wolff cluster update~\cite{Deng2002}, we introduce two alternative update algorithms, the time-only Wolff cluster update (which we term the $\tau$-Wolff update) and the geometric cluster update, to further enhance the efficiency of the CT-QMC method. We then carry out systematic tests for this improved method and benchmark it against the conventional DT-QMC approach~\cite{Suzuki1971,Suzuki1976,Suzuki1977,Moessner2001,Wang2017} in the two-dimensional (2D) TFIM on square lattice. Our benchmark results cover the fundamental observables, quantum criticality, imaginary-time dynamics, and spectral properties. We further test the CT-QMC method in the $J_1$-$J_2$ TFIM and demonstrate its applicability and robustness in the presence of frustrating interactions.

The remainder of this paper is organized as follows. In Sec.~\ref{sec:Modelmethod}, we introduce the TFIM, review the path-integral formulation of the QMC method, and outline the physical observables computed in this work. In Sec.~\ref{sec:CTQMCUpdate}, we describe the CT-QMC method and the three configuration-update schemes, i.e., the $\tau$-Wolff, Wolff, and geometric cluster updates. Then, in Sec.~\ref{sec:NumResults}, we present the benchmark results of CT-QMC against DT-QMC for the simple TFIM with only ferromagnetic interaction. In Sec.~\ref{sec:FrustratedTFIM}, we apply the CT-QMC method to a frustrated $J_1$-$J_2$ TFIM and determine its quantum critical properties. Finally, in Sec.~\ref{sec:Summary}, we summarize our work and discuss possible extensions of our CT-QMC method. In Appendixes, we provide further details on the Trotter-Suzuki decompositions in DT-QMC, along with the storage and manipulation of spin configurations in the CT-QMC framework.

%&&&&&&&&&&&&&&&&&&&&&&&&&&&&&&&&&&&&&&&&&&&&&&&&&&&&&&&&&&&&&&&&&&&&&&&&&&
%____________________________ New Section _________________________________
%&&&&&&&&&&&&&&&&&&&&&&&&&&&&&&&&&&&&&&&&&&&&&&&&&&&&&&&&&&&&&&&&&&&&&&&&&&
\section{The TFIM, DT-QMC formulation, and physical observables}
\label{sec:Modelmethod}

This section is structured as follows. We begin by describing the TFIM and its underlying physics in Sec.~\ref{subsec:Model}, followed by a review of the DT-QMC method within the path-integral framework in Sec.~\ref{subsec:DT-QMC}. We then present an initial discussion of the QMC method in the continuous-time limit in Sec.~\ref{subsec:continuous_limit}, and finally define the physical observables involved in our study in Sec.~\ref{subsec:PhyObs}.

%=================================================================
%_____________________________ New Subsection ____________________
%=================================================================
\subsection{The 2D transverse-field Ising model}
\label{subsec:Model}

We focus on the 2D TFIM on a square lattice described by the following Hamiltonian
\begin{equation}\begin{aligned}
\label{Eq:TFIMmodel}
\hat{H} = \sum_{ij} J_{ij} \hat{\sigma}_{i}^{z}\hat{\sigma}_{j}^{z} - h \sum_{i} \hat{\sigma}_i^{x},
\end{aligned}\end{equation}
where $\hat{\sigma}_{i}^{\alpha}$ ($\alpha = x,z$) are the Pauli operators at site $i$, $J_{ij}$ denotes the coupling strength between spins on sites $i$ and $j$, and $h$ is the transverse field. The interaction is ferromagnetic (FM) for $J_{ij} < 0$ and antiferromagnetic (AFM) for $J_{ij} > 0$. In this study, we consider the FM-type nearest-neighbor (NN) interaction $J_1=-J$ with $J>0$, and include the next-nearest-neighbor (NNN) interaction $J_2$ only when applying the CT-QMC method to the frustrated TFIM. We perform QMC simulations on a supercell with linear system size $L$ (the number of lattice sites $N_s=L^2$) and periodic boundary conditions. The momentum $q_x,q_y$ [with the wave vector $\mathbf{q}=(q_x,q_y)$] are defined in units of $2\pi/L$. We set $J$ as the energy unit throughout this work. 

The Hamiltonian in Eq.~(\ref{Eq:TFIMmodel}) has a global $Z_2$ symmetry generated by the operator
\begin{equation}\begin{aligned}
\hat{\mathcal P}=\prod_i \hat{\sigma}_i^x.
\end{aligned}\end{equation}
Physically, $\hat{\mathcal P}$ is a $\pi$ rotation of all spins about the $x$ axis. It transforms the spin operators as
\begin{equation}
\hat{\mathcal P}\hat{\sigma}_i^z\hat{\mathcal P}^{-1}
=-\hat{\sigma}_i^z, \qquad \hat{\mathcal P}\hat{\sigma}_i^x\hat{\mathcal P}^{-1}
=\hat{\sigma}_i^x .
\end{equation}
Hence, it leads to $\hat{\mathcal P}\hat{\sigma}_i^z\hat{\sigma}_j^z\hat{\mathcal P}^{-1}=\hat{\sigma}_i^z\hat{\sigma}_j^z$, and subsequently $[\hat{\mathcal P},\hat{H}]=0$. With only the FM $J_1$ interaction, at weak transverse field $h$, the model has two degenerate ground states, in which all Ising spins point along either the $+z$ or the $-z$ direction. These two states are related by the above $Z_2$ symmetry. For this case, in the thermodynamic limit (TDL), the ground state develops FM spin long-range order and spontaneously breaks the $Z_2$ symmetry by choosing one of two symmetry-related ordered configurations. At strong $h$, the ground state is a quantum paramagnet (PM) with all spins polarized to the $x$ direction and preserves the $Z_2$ symmetry. Therefore, tuning $h$ drives a FM-to-PM quantum phase transition, whose quantum critical point (QCP) belongs to the $(2+1)$D Ising universality class~\cite{Andrea2002,Martin2010,Kos2016,Alan2018,Chang2025,Shapoval2026}, characterized by the critical exponents $z=1$, $\nu=0.629971(4)$, and $\eta=0.03630(3)$~\cite{Shapoval2026}. On the FM side ($h<h_c$), the system also exhibits a finite-temperature Ising phase transition. As the QCP at $h=h_c$ is approached, the critical temperature vanishes according to $T_c(h)\propto |h-h_c|^{z\nu}$~\cite{Sachdev2011}. In previous studies, the best estimates of the QCP location for the 2D square-lattice TFIM are $h_c/J=3.04438(2)$ obtained using the CT-QMC method with Wolff cluster algorithm~\cite{Deng2002}, and $h_c/J=3.044330(6)$ achieved with a worm-type QMC algorithm~\cite{Huang2020}. 

The TFIM and its QCP have also become the test platform for various quantum many-body approaches beyond QMC, such as the transfer-matrix method~\cite{kaya2010}, tensor renormalization group method~\cite{Xie2012}, projected entangled-pair states~\cite{Cirac2004}, and machine learning methods~\cite{Carleo2017,Melko2017}. In addition, the TFIM can serve as an effective description of the low-energy bosonic degrees of freedom in correlated fermion systems~\cite{Berg2012,Xu2017,Liu2018,Liu2019A,Xu2019,Hong2024,Schattner2016,Lederer2017,Grossman2021,He2018,Liu2026}, and the resulting fermion-boson coupling systems provide a sign-problem-free framework for investigating exotic quantum critical phenomena~\cite{Xu2019}. These considerations necessitate the developments of accurate and computationally efficient QMC method for the TFIM. 

%=================================================================
%_____________________________ New Subsection ____________________
%=================================================================
\subsection{The DT-QMC formulation for the TFIM}
\label{subsec:DT-QMC}

For convenience, we rewrite the Hamiltonian in Eq.~(\ref{Eq:TFIMmodel}) as $\hat{H}=\hat{H}_0+\hat{H}_1$, where $\hat{H}_{0}$ and $\hat{H}_{1}$ represent the spin-interaction and transverse-field terms, respectively. The discrete-time (DT) formulation starts from discretizing the inverse temperature, i.e., $\beta=M\Delta\tau$ with $\Delta\tau$ as the imaginary-time step. Accordingly, the partition function can be expressed as $Z={\rm Tr}(e^{-\beta\hat{H}})={\rm Tr}[(e^{-\Delta\tau\hat{H}})^M]$. Then the Trotter-Suzuki (TS) decomposition~\cite{Suzuki1971,Suzuki1976,Trotter1959} is applied to separate $\hat{H}_{0}$ and $\hat{H}_{1}$. In this work, we adopt the asymmetric (second-order) formula in DT-QMC simulations following
\begin{equation}\begin{aligned}
\label{eq:Trotter}
e^{-\Delta\tau\hat{H}}=e^{-\Delta\tau\hat{H}_0}e^{-\Delta\tau\hat{H}_1}+\mathcal{O}[(\Delta\tau)^2],
\end{aligned}\end{equation}
where the subleading term $\propto(\Delta\tau)^2$ arises from the noncommuting relation $[\hat{H}_0,\hat{H}_1]\ne0$, and it is known as the Trotter error. This error is proportional to the system size $N_s$ and model parameters ($J_{ij}$ and $h$). For calculating the partition function $Z$, we choose the $\hat{\sigma}^z$ representation and proceed by inserting complete basis sets (i.e., $|\sigma_1^z,\sigma_2^z,\cdots,\sigma_{N_s}^z\rangle$) at each time slice. The evaluation of the trace in $Z$ yields (see details in Supplementary Materials of Ref.~\cite{He2018}; ``$\simeq$'' indicates the Trotter error)
\begin{equation}\begin{gathered}
\label{Eq:partition}
Z \simeq \lambda^{MN_s} \sum_{\{\sigma_{i,\ell}^z=\pm1\}} e^{-H_{\rm class}(\{\sigma_{i,\ell}^z\})},  \\
\hspace*{-0.15cm} H_{\rm class} = \Delta\tau\sum_{\ell=1}^{M}\sum_{i,j=1}^{N_s} J_{ij}\sigma_{i,\ell}^z\sigma_{j,\ell}^z - \gamma\sum_{i=1}^{N_s}\sum_{\ell=1}^{M}\sigma_{i,\ell}^z\sigma_{i,\ell+1}^z,
\end{gathered}\end{equation}
where $\ell$ is the index in the imaginary-time axis, and $\sigma_{i,\ell}^z=\pm1$ denotes the Ising spin at the $i$-th lattice site and $\ell$-th time slice. The summation over $\{\sigma_{i,\ell}^z\}$ accounts for a total of $2^{MN_s}$ classical spin configurations in three dimensions (3D). The periodic boundary condition along the time direction is naturally imposed via $\sigma_{i,M+1}^z=\sigma_{i,1}^z$. The constant $\lambda=\sqrt{\sinh(\Delta\tau h)\cosh(\Delta\tau h)}$ is independent of the Ising spin configuration. Theoretically, $H_{\rm class}$ in Eq.~(\ref{Eq:partition}) can be taken as a {\it temperature-encoded} 3D classical Ising model, with the real-space coupling strength as $K_{\mathbf{r}}=\Delta\tau J_{ij}$ and the imaginary-time coupling strength given by~\cite{Deng2002,Wang2017,He2018}
\begin{equation}\begin{aligned}
\label{Eq:GammaTau}
\gamma = -\frac{1}{2} {\rm ln}\big[ \tanh (\Delta\tau h) \big].
\end{aligned}\end{equation}
In the small-$\Delta\tau$ limit, $\Delta\tau h\ll 1$ leads to $\gamma>0$, meaning the FM interaction along the imaginary-time direction. 

As established by Eq.~(\ref{Eq:partition}), the DT-QMC simulation for the 2D TFIM~(\ref{Eq:TFIMmodel}) is mapped onto a classical Monte Carlo simulation for the 3D anisotropic Ising model described by $H_{\rm class}$ in Eq.~(\ref{Eq:partition}), with the configuration weight $W_{\mathcal{C}}=e^{-H_{\rm class}(\{\sigma_{i,\ell}^z\})}$ (up to a constant factor $\lambda^{MN_s}$ that does not affect the sampling). When $\Delta\tau$ is not too small, the simulation can be performed efficiently using Markov Chain Monte Carlo process, with a combined use~\cite{Wang2017} of the local Metropolis~\cite{Metropolis1953}, Wolff cluster~\cite{Wolff1989}, and geometric cluster~\cite{Blote1995,Heringa1998} updates. These discrete-time cluster update schemes are even applicable to the TFIM with frustrating interactions~\cite{Wang2017}. Regarding the discrete-time formalism, there are two important observations that are worth emphasizing, and they are essentially related to the continuous-time (CT) framework. 

The {\it first} concerns the Trotter error associated with a finite $\Delta\tau$. The asymmetric TS formula in Eq.~(\ref{eq:Trotter}) generally induces an overall Trotter error $\propto\Delta\tau$ in both the partition function and the calculated physical observables~\cite{Suzuki1971,Suzuki1976,Trotter1959}. However, for the TFIM, the combination of a real-valued formulation and the spin-$\sigma^z$ representation causes the linear-order contribution in $\Delta\tau$ to vanish, thereby reducing the systematic Trotter error $\propto(\Delta\tau)^2$. We provide a detailed proof for this property in Appendix~\ref{App:Trotter}, and further confirm the $(\Delta\tau)^2$ dependence in computed observables (see Sec.~\ref{sec:NumResults}). Consequently, the asymmetric TS decomposition for the TFIM yields the same order of Trotter error in physical observables as the symmetric TS decomposition, namely, $e^{-\Delta\tau\hat{H}}=e^{-\Delta\tau\hat{H}_0/2}e^{-\Delta\tau\hat{H}_1}e^{-\Delta\tau\hat{H}_0/2}+\mathcal{O}[(\Delta\tau)^3]$. Based on this insight, we adopt quadratic polynomials to fit the DT-QMC results versus $\Delta\tau$ (see Sec.~\ref{sec:NumResults}), despite employing the asymmetric TS decomposition in Eq.~(\ref{eq:Trotter}). Moreover, our DT-QMC simulations for the TFIM reveal that, contrary to the conventional intuition, the symmetric TS formula can yield larger Trotter errors than the asymmetric one for certain observables (see Appendix~\ref{App:Trotter}). 

The {\it second} concerns the interaction anisotropy in the mapped classical Ising model $H_{\rm class}$ in Eq.~(\ref{Eq:partition}), and motivates the development of a CT-QMC algorithm~\cite{Deng2002}. In DT-QMC simulations, the Trotter step $\Delta\tau$ must be progressively reduced to eliminate the Trotter error, particularly as the system size increases. However, reducing $\Delta\tau$ makes the anisotropy in $H_{\rm class}$ more pronounced, as characterized by the ratio of $\gamma/K_{\mathbf{r}}$. As $\Delta\tau\to0$, the system approaches the extreme anisotropic limit, with the singular behavior of $K_{\mathbf{r}}\to0$ and $\gamma\to+\infty$. This makes the DT-QMC simulations increasingly inefficient~\cite{Deng2002}, as the number of imaginary-time slices $M$ becomes very large and the cluster update schemes~\cite{Swendsen1987,Swendsen1990,Wolff1989,Blote1995,Heringa1998} gradually lose efficiency, e.g., the cluster growth is restricted to few lattice sites. These practical difficulties illustrate the algorithmic challenges of eliminating the Trotter error simply by reducing $\Delta\tau$ in DT-QMC simulations. 

The two issues discussed above become particularly relevant to resolving the quantum criticality in the TFIM. In finite-size scaling analyses, numerical results for large systems play the dominant role in accurately determining the critical properties, yet the Trotter error increases linearly with the system size $N_s$ at fixed $\Delta\tau$. Smaller values of $\Delta\tau$ are accordingly required for larger systems to control the Trotter error in DT-QMC simulations. Nevertheless, reducing $\Delta\tau$ encounters the algorithmic challenges induced by the increasing anisotropy, as discussed in the {\it second} issue. Therefore, to completely remove the Trotter error within DT-QMC simulations can be computationally prohibitive, and developing the CT-QMC algorithm is thus essential.

%=================================================================
%_____________________________ New Subsection ____________________
%=================================================================
\subsection{The continuous-time framework}
\label{subsec:continuous_limit}

\begin{figure}[t]
\includegraphics[width=0.943\columnwidth]{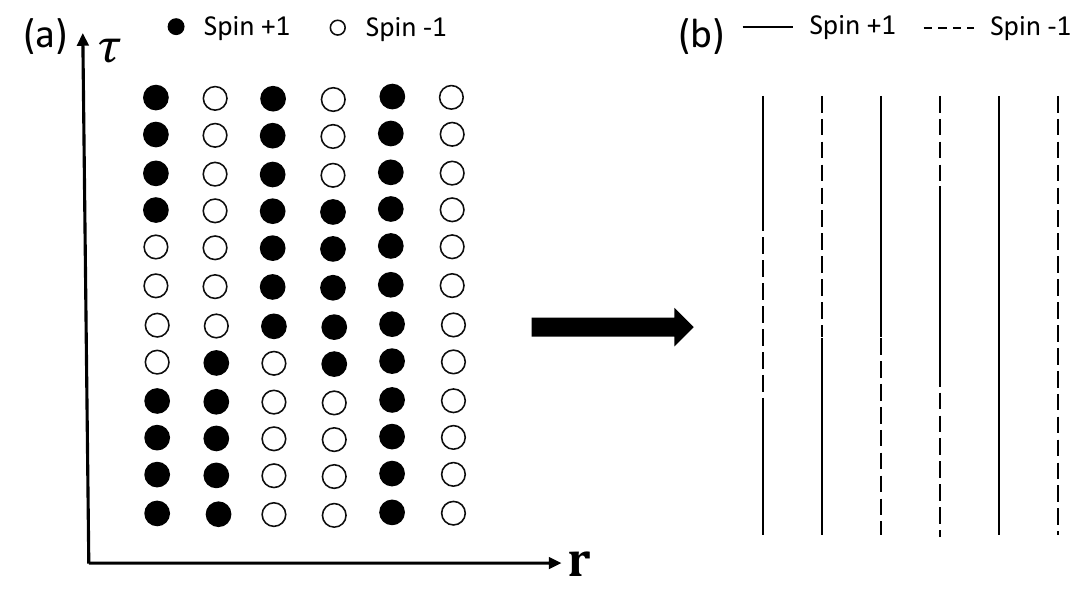}
\caption{Illustration of the Ising spin configuration in both the discrete-time (left) and continuous-time (right) frameworks. The vertical axis denotes the imaginary-time axis ($\tau$), and the horizontal axis represents the spatial direction ($\mathbf{r}$). The left panel shows the discrete-time Ising spin configuration, while the right panel shows the continuous-time worldline-based spin configuration obtained in the $\Delta\tau\to0$ limit.}
\label{fig:Fig01_DtCTCfg}
\end{figure}

When transferred from the discrete to the continuous-time framework, the change of Ising spin configurations is clear, as illustrated in Fig.~\ref{fig:Fig01_DtCTCfg}. In the discrete-time representation for the 2D TFIM, the Ising spin configuration is defined on a 3D space-time grid as $\mathcal{C}=\{\boldsymbol{\sigma}_1,\boldsymbol{\sigma}_2,\cdots,\boldsymbol{\sigma}_M\}$ with $\boldsymbol{\sigma}_{\ell}=(\sigma_{1,\ell}^z,\sigma_{2,\ell}^z,\cdots,\sigma_{N_s,\ell}^z)$, where each spin variable $\sigma_{i,\ell}^z$ is associated with a specific imaginary-time slice $\ell$ ($1\le\ell\le M$) and spatial site $i$ ($1\le i\le N_s$). The value $\sigma_{i,\ell}^z=+1$ ($-1$) represents the up (down) Ising spin state. Due to the FM-type coupling $\gamma$ along the imaginary-time direction, the Ising spins tend to form segments on the time axis and each segment is an imaginary-time interval over which $\sigma_{i,\ell}^z$ remains unchanged [see Fig.~\ref{fig:Fig01_DtCTCfg}(a)]. In the continuous-time limit ($\Delta\tau\to0$), the imaginary-time axis becomes continuous, and the {\it segment} structure is preserved. The resulting Ising spin configuration is represented by $N_s$ worldlines consisting of continuous segments along the time direction [see Fig.~\ref{fig:Fig01_DtCTCfg}(b)]. Two adjacent segments carry opposite spin orientations, and their interface is denoted as a {\it cut}, which marks the location of a spin-flip event. There can be only one segment on a worldline, which corresponds to a ring without cuts. The number of cuts on a worldline must be even. The storage of the Ising spin configuration in the continuous-time framework is also quite different from that in the discrete-time framework (see Sec.~\ref{subsec:CTReps} and Appendix~\ref{App:segment_storage}). 

In the continuous-time framework, the Ising spin variable $\sigma_{i,\ell}^z$ is represented as a function of imaginary time $\tau$, denoted as $\sigma_i^z(\tau)$. Accordingly, the configuration weight $W_{\mathcal{C}}=e^{-H_{\rm class}}$ in Eq.~(\ref{Eq:partition}) can be reformulated as
\begin{equation}\begin{aligned}
\label{Eq:HclassCT}
W_{\mathcal{C}}
= \mathcal{W}_{\tau} \times
{\rm exp}\Big\{-\sum_{i,j=1}^{N_s}J_{ij}\int_0^{\beta}\sigma_i^z(\tau)\sigma_j^z(\tau)d\tau\Big\},
\end{aligned}\end{equation}
where $\mathcal{W}_{\tau}$ is the contribution from the coupling in the imaginary-time direction, and the second term (denoted $\mathcal{W}_{\mathbf{r}}$) involves the interaction energy between spins at different spatial sites, which is obtained by integrating over the time axis. The configuration update algorithms are then constructed for the continuous-time framework based on $W_{\mathcal{C}}$ in Eq.~(\ref{Eq:HclassCT}). To avoid the issues of diverging $\gamma$ and vanishing $K_{\mathbf{r}}$ in the $\Delta\tau\to0$ limit (as discussed in Sec.~\ref{subsec:DT-QMC}), a bond-accumulation sampling procedure~\cite{Deng2002} must be applied in the update. It first grows an Ising spin cluster in the imaginary-time direction according to $\mathcal{W}_{\tau}$, and then extends the cluster to the spatial direction using the second term in Eq.~(\ref{Eq:HclassCT}) when the cluster update is performed. The CT-QMC method based on the segment representation and continuous-time update algorithms directly works in the $\Delta\tau=0$ condition, and thus completely eliminates the Trotter error. All the details for the Ising spin configuration and the associated update algorithms in the continuous-time framework are presented in Sec.~\ref{sec:CTQMCUpdate}.

%=================================================================
%_____________________________ New Subsection ____________________
%=================================================================
\subsection{Physical observables}
\label{subsec:PhyObs}

In this subsection, we define the physical observables computed in our simulations. These observables are formulated in both the discrete-time and continuous-time frameworks, to facilitate the benchmark between DT-QMC and CT-QMC methods. In the following, we adopt $\langle\cdots\rangle_{\mathcal{C}}$ to denote the measurement of an observable for a given configuration $\mathcal{C}$, and $\langle\cdots\rangle$ for the ensemble average, i.e., $\langle\hat{O}\rangle=Z^{-1}{\rm Tr}(\hat{O}e^{-\beta\hat{H}})=\sum_{\mathcal{C}} W_{\mathcal{C}} \langle\hat{O}\rangle_{\mathcal{C}} / \sum_{\mathcal{C}}W_{\mathcal{C}}$. The second equality is used to compute the Monte Carlo average of $\langle\hat{O}\rangle$ over the configurations sampled according to the normalized weight $\omega_{\mathcal{C}}=W_{\mathcal{C}}/\sum_{\mathcal{C}}W_{\mathcal{C}}$. An Ising spin configuration is expressed as $\mathcal{C}=\{\sigma_{i,\ell}^z,1\le\ell\le M\}$ and $\mathcal{C}=\{\sigma_i^z(\tau),0\le\tau\le\beta\}$ (with $1\le i\le N_s$) for the discrete- and continuous-time frameworks, respectively. 

For thermodynamic properties, we focus on the total energy density $e=\langle\hat{H}\rangle/N_s$, which involves the ensemble averages $\langle\hat{\sigma}_i^z\hat{\sigma}_j^z\rangle$ and $\langle\hat{\sigma}_i^x\rangle$. For a given configuration $\mathcal{C}$, we measure $\langle\hat{\sigma}_i^z\hat{\sigma}_j^z\rangle$ in DT-QMC simulations using
\begin{equation}\begin{aligned}
\label{Eq:SzSzCrF0}
\langle\hat{\sigma}_i^z\hat{\sigma}_j^z\rangle_{\mathcal{C}}
=\frac{1}{M}\sum_{\ell=1}^M \sigma_{i,\ell}^z \sigma_{j,\ell}^z,
\end{aligned}\end{equation}
which in CT-QMC becomes
\begin{equation}\begin{aligned}
\label{Eq:SzSzCrF1}
\langle\hat{\sigma}_i^z\hat{\sigma}_j^z\rangle_{\mathcal{C}}
=\frac{1}{\beta}\int_0^{\beta}\sigma_{i}^z(\tau) \sigma_{j}^z(\tau)\, d\tau.
\end{aligned}\end{equation}
For $\hat{\sigma}_i^x$, we measure it in DT-QMC via
\begin{equation}\begin{aligned}
\label{Eq:SigmaX0}
\langle\hat{\sigma}_i^x\rangle_{\mathcal{C}}
=\frac{1}{M}\sum_{\ell=1}^M e^{-2\gamma\sigma^z_{i,\ell}\sigma^z_{i,\ell+1}}.
\end{aligned}\end{equation}
The exponential factor simplifies for the two possible values of $\sigma^z_{i,\ell}\sigma^z_{i,\ell+1}$, i.e., $e^{-2\gamma\sigma^z_{i,\ell}\sigma^z_{i,\ell+1}}=e^{-2\gamma}$ for $\sigma^z_{i,\ell}\sigma^z_{i,\ell+1}=+1$ and $e^{+2\gamma}$ for $\sigma^z_{i,\ell}\sigma^z_{i,\ell+1}=-1$. In the limit $\Delta\tau\to0$, these two factors approach $e^{-2\gamma}=\tanh(\Delta\tau h)\to0$ and $e^{+2\gamma}=1/\tanh(\Delta\tau h)\to1/(\Delta\tau h)$. Therefore, within the {\it segment} representation, the contribution to $\langle\hat{\sigma}_i^x\rangle_{\mathcal{C}}$ is dominated by the number of cuts, denoted $N_{{\rm cut},i}$, on the $i$-th worldline ($i$-th lattice site) as
\begin{equation}\begin{aligned}
\label{Eq:sigmax_ct_limit}
\hspace*{-0.20cm}
\frac{1}{M}\sum_{\ell=1}^{M}e^{-2\gamma\sigma^z_{i,\ell}\sigma^z_{i,\ell+1}}
&= \frac{M-N_{\text{cut},i}}{M}e^{-2\gamma} +
      \frac{N_{\text{cut},i}}{M}e^{2\gamma} \\
&\xlongequal{\Delta\tau\to0}\frac{N_{\text{cut},i}}{M}\frac{1}{\Delta\tau h}
=\frac{N_{\text{cut},i}}{\beta h}.
\end{aligned}\end{equation}
In practice, $N_{{\rm cut},i}$ can be directly counted for a given configuration. This result leads to the transverse magnetization in CT-QMC as
\begin{equation}\begin{aligned}
\label{Eq:sigmaxCut}
\langle\sigma^x\rangle
=\frac{1}{N_s}\sum_{i=1}^{N_s}\langle\hat{\sigma}_i^x\rangle_{\mathcal{C}}
=\frac{N_{\text{cut}}}{\beta h},
\end{aligned}\end{equation}
with $N_{\rm cut}=N_s^{-1}\sum_i N_{\text{cut},i}$ as the average number of cuts per worldline (per lattice site). Then the total energy can be computed combining the results of $\langle\hat{\sigma}_i^z\hat{\sigma}_j^z\rangle$ and $\langle\hat{\sigma}_i^x\rangle$ in both DT-QMC and CT-QMC simulations. 

For the magnetic properties, we concentrate on the FM-to-PM quantum phase transition and the associated longitudinal magnetization $\hat{m}=N_s^{-1}\sum_{i}\hat{\sigma}_i^z$ in the TFIM, which is measured in DT-QMC for a given configuration $\mathcal{C}$ as~\cite{FMorder}
\begin{equation}\begin{aligned}
\label{Eq:SigmaZ0}
\langle\hat{m}\rangle_{\mathcal{C}}
=\frac{1}{M N_s}\sum_{\ell=1}^{M}\sum_{i=1}^{N_s} \sigma_{i,\ell}^{z}.
\end{aligned}\end{equation}
In CT-QMC, it becomes an integral over $\tau$ as
\begin{equation}\begin{aligned}
\label{Eq:SigmaZ1}
\langle\hat{m}\rangle_{\mathcal{C}} 
= \frac{1}{\beta N_s} \sum_{i=1}^{N_s}\int_{0}^{\beta}\sigma_{i}^{z}(\tau)\, d\tau.
\end{aligned}\end{equation}
Via the second and fourth moments of the magnetization, we further measure the Binder ratio $R=\langle\hat{m}^2\rangle^2/\langle\hat{m}^4\rangle$ to determine the critical properties~\cite{Binder1981,Deng2002,Wang2017,He2018}. For the configuration measurements, we have $\langle\hat{m}^2\rangle_{\mathcal{C}}=(\langle\hat{m}\rangle_{\mathcal{C}})^2$ and $\langle\hat{m}^4\rangle_{\mathcal{C}}=(\langle\hat{m}\rangle_{\mathcal{C}})^4$ in both DT-QMC and CT-QMC. 

Besides the magnetization, we also compute the static and imaginary-time spin structure factors. The former is defined as
\begin{equation}\begin{aligned}
\label{Eq:SpinStrucFact}
S_{zz}(\mathbf q)
= \frac{1}{N_s} \sum_{ij} e^{\mathrm{i}\mathbf q\cdot(\mathbf r_i-\mathbf r_j)} 
\big(\langle\hat\sigma_i^z\hat\sigma_j^z\rangle -\langle\hat\sigma_i^z\rangle\langle\hat\sigma_j^z\rangle\big),
\end{aligned}\end{equation}
which is formally connected to the mean-squared magnetization $\langle\hat{m}^2\rangle$ as $\langle\hat{m}^2\rangle=S_{zz}(\boldsymbol{\Gamma})/N_s$ with $\boldsymbol{\Gamma}=(0,0)$. The measurements of $\langle\hat\sigma_i^z\hat\sigma_j^z\rangle$ and $\langle\hat{\sigma}_i^z\rangle$ in $S_{zz}(\mathbf q)$ are performed using Eqs.~(\ref{Eq:SzSzCrF0}) and~(\ref{Eq:SzSzCrF1}), and Eqs.~(\ref{Eq:SigmaZ0}) and~(\ref{Eq:SigmaZ1}), respectively. The imaginary-time spin structure factor is formulated as
\begin{equation}\begin{aligned}
\label{Eq:Szz_tau}
S_{zz}(\mathbf{q},\tau) 
= \frac{1}{N_s}\sum_{ij}
& e^{\mathrm{i}\mathbf{q}\cdot(\mathbf{r}_i-\mathbf{r}_j)}
   \big(\langle\hat{\sigma}_i^z(\tau)\hat{\sigma}_j^z(0)
      \rangle \\
&  - \langle \hat{\sigma}_i^z(\tau)\rangle\langle \hat{\sigma}_j^z(0)\rangle
      \big).
\end{aligned}\end{equation}
In DT-QMC, we measure the dynamic correlation (with $\tau=\ell^{\prime}\Delta\tau$) via
\begin{equation}\begin{aligned}
\label{Eq:DynCrF0}
\langle\hat{\sigma}_i^z(\tau)\hat{\sigma}_j^z(0)\rangle_{\mathcal{C}}
= \frac{1}{M}\sum_{\ell=1}^{M} \sigma_{i,\ell+\ell^{\prime}}^z \sigma_{j,\ell}^z,
\end{aligned}\end{equation}
and in CT-QMC, the formula evolves into
\begin{equation}\begin{aligned}
\label{Eq:DynCrF1}
\langle\hat{\sigma}_i^z(\tau)\hat{\sigma}_j^z(0)\rangle_{\mathcal{C}}
= \frac{1}{\beta}\int_{0}^{\beta} \sigma_i^z(\tau^{\prime}+\tau) \sigma_j^z(\tau)\, d\tau^{\prime},
\end{aligned}\end{equation}
where the periodic boundary condition in the imaginary-time direction is imposed as $\sigma_i^z(\tau^{\prime}+\tau)=\sigma_i^z(\tau^{\prime}+\tau-\beta)$ for $\tau^{\prime}+\tau>\beta$. Via the Fourier transform of $S_{zz}(\mathbf{q},\tau)$, we can obtain the imaginary-frequency spin structure factor $S_{zz}(\mathbf{q},{\rm i}\omega_l)$ as
\begin{equation}\begin{aligned}
\label{Eq:DynCrFOmega}
S_{zz}(\mathbf{q},{\rm i}\omega_l)
= \int_{0}^{\beta} e^{{\rm i}\omega_l \tau} S_{zz}(\mathbf{q},\tau) \, d\tau,
\end{aligned}\end{equation}
with the bosonic Matsubara frequency $\omega_l=2\pi l/\beta$ (with $l$ as an integer). The integral in Eq.~(\ref{Eq:DynCrFOmega}) is evaluated by first fitting $S_{zz}(\mathbf{q},\tau)$ (i.e., with a cubic spline function) and then performing the integration analytically using the fitted function. From numerical results of $S_{zz}(\mathbf{q},\tau)$, we also compute the real-frequency dynamic structure factor $S_{zz}(\mathbf{q},\omega)$ via the stochastic analytic continuation (SAC) method~\cite{Sandvik1998,Sandvik2016,Sandvik2023}.

%&&&&&&&&&&&&&&&&&&&&&&&&&&&&&&&&&&&&&&&&&&&&&&&&&&&&&&&&&&&&&&&&&&&&&&&&&&
%____________________________ New Section _________________________________
%&&&&&&&&&&&&&&&&&&&&&&&&&&&&&&&&&&&&&&&&&&&&&&&&&&&&&&&&&&&&&&&&&&&&&&&&&&
\section{CT-QMC with cluster update algorithms}
\label{sec:CTQMCUpdate}

In this section, we expand the content in Sec.~\ref{subsec:continuous_limit} and present important details of the CT-QMC method for the TFIM. First, in Sec.~\ref{subsec:CTReps}, we introduce the segment representation of the continuous-time Ising spin configuration. We then introduce the $\tau$-Wolff, Wolff, and geometric cluster update algorithms as well as their implementation details for the CT-QMC method in Sec.~\ref{subsec:Imple_details}. 

%=================================================================
%_____________________________ New Subsection ____________________
%=================================================================
\subsection{Segment representation for the Ising spin configuration in CT-QMC}
\label{subsec:CTReps}

As illustrated in Fig.~\ref{fig:Fig01_DtCTCfg}(b) and discussed in Sec.~\ref{subsec:continuous_limit}, CT-QMC method for the TFIM proceeds by sampling the continuous-time Ising spin configurations. Hence, the storage and manipulation of these configurations are crucial to the update algorithms in CT-QMC. For this purpose, we outline below the key ingredients of the segment representation used to encode the configurations.

In principle, a continuous-time spin configuration can be stored by the $N_s$ worldlines with real-valued time coordinates. For each worldline, one records the beginning and end points of every segment (or equivalently, the positions of cuts), together with the spin orientation on each segment. Such a storage is conceptually transparent, but in practice it is not suitable for Monte Carlo updates. Since the cut positions between segments are continuous and real variables, any update that moves a cut requires generating and storing floating-point numbers whose precision must be tracked and controlled. Repeating the update process can accumulate significant round-off error, which might eventually affect the detailed balance during sampling. Moreover, as the number of segments on a worldline fluctuates in the simulation, the floating-point endpoints of segments must be constantly inserted, removed, and reordered, making the record itself unstable and expensive to maintain.

To avoid the above difficulties, we introduce a manually chosen imaginary-time spacing $\delta_\tau$ and represent each worldline with integers. Specifically, the continuous time axis is divided into $\mathcal{M}=\beta/\delta_\tau$ intervals, and accordingly the position of every cut is recorded as an integer index. The worldline of each lattice site is then stored as an integer list of cut positions and segment lengths, so that all bookkeeping, including insertion, deletion, reordering, and periodic wrapping, is performed exactly with integer operations. Note that the interval $\delta_\tau$ plays a role fundamentally different from the Trotter step $\Delta\tau$ in DT-QMC. Here, $\delta_\tau$ does not discretize the imaginary-time evolution and introduces no Trotter error, but merely sets the resolution at which the segment boundaries (cuts) are recorded. In the simulations, $\delta_\tau$ can be chosen independently of the temperature and system size, and is taken small enough such that the residual errors in measured observables are negligible compared with statistical uncertainty. Moreover, the computational effort is independent of the chosen $\delta_\tau$. Such an integer-based segment representation thus makes the bookkeeping exact and keeps the update algorithms efficient in the CT-QMC method.

In practical CT-QMC simulations, we first build the link-segment tables for the initial configuration, which may be randomly generated or read from a previous simulation, and store the auxiliary information of each segment, such as its site index, spin value, and the lists of its previous and next segments. To efficiently locate the segment containing a given imaginary-time coordinate $\tau^{\star}$, we adopt a partition-assisted search: the time axis is first coarsely divided into a small number of partitions (e.g., ten), and then locating $\tau^{\star}$ reduces to identifying the partition that contains it and searching only several segments in that partition. The integer arrays used to store a continuous-time Ising spin configuration, together with the partition-assisted search procedure, are described in detail in Appendix~\ref{App:segment_storage}.

Within the integer-based segment representation, the configuration update in CT-QMC is implemented with the bond-accumulation sampling procedure~\cite{Deng2002}. In this procedure, the update always deals with a finite-length interval on the imaginary-time axis, thereby avoiding the scan over every integer coordinate (as is necessary in conventional cluster updates in DT-QMC). Moreover, the cluster updates can be decomposed into segment operations on a single worldline, 
which can involve moving a cut, and inserting or removing a segment (see more details in Appendix~\ref{App:segment_storage}). These operations during sampling change the link-segment tables and the segment information dynamically, and the required modifications are straightforward to record. Altogether, the integer-based segment representation and the bond-accumulation sampling procedure provide a robust and efficient framework for implementing the cluster updates in CT-QMC.

\subsection{The update algorithms and implementation details} \label{subsec:Imple_details}

In this subsection, we focus on the update schemes in the CT-QMC method, including the $\tau$-Wolff, Wolff, and geometric cluster updates. We first briefly describe these update schemes in DT-QMC, and introduce the bond-accumulation sampling procedure, which is essential for generalizing the cluster updates to CT-QMC. We then present the corresponding $\tau$-Wolff, Wolff, and geometric cluster updates in CT-QMC, and provide their key implementation details. As an illustrative example, we use the TFIM~(\ref{Eq:TFIMmodel}) with only NN FM-type interaction, $J_1=-J$ (with $J=1$), to demonstrate the update schemes. Finally, we discuss the extensions of these update schemes in CT-QMC to AFM-type interactions and to the frustrated TFIM.

We first review the cluster updates in DT-QMC. In the Wolff update~\cite{Wolff1989}, one starts from a randomly chosen coordinate $(i,\ell)$ [where $i$ and $\ell$ are the lattice-site and time-slice indexes], and grows the cluster by adding neighboring spins whose value equals $\sigma_{i,\ell}^z$, with the probabilities $p_{\tau}^{\rm W}=1-e^{-2\gamma}=1-\tanh(\Delta\tau h)$ and $p_{\mathbf{r}}^{\rm W}=1-e^{-2\Delta\tau J}$ along the imaginary-time and spatial directions, respectively. In practice, this is done by comparing $p_{\tau}^{\rm W}$ or $p_{\mathbf{r}}^{\rm W}$ with a uniformly distributed random number $r$ ($0<r<1$), and including the spin into the cluster if $r<p_{\tau}^{\rm W}$ or $r<p_{\mathbf{r}}^{\rm W}$. A neighboring spin with unequal spin value is simply skipped and never added to the cluster. Once the cluster growth is complete, flip all spins inside the cluster. Here, $p_{\tau}^{\rm W}$ and $p_{\mathbf{r}}^{\rm W}$ are chosen such that the resulting cluster move is always accepted within Metropolis-Hastings algorithm~\cite{Hastings1970}, i.e., the acceptance probability is exactly equal to one. The geometric cluster update~\cite{Blote1995,Heringa1998} is a two-cluster update scheme based on the Wolff update. It first chooses a space-time combined symmetry operation, e.g., a spatial inversion with a synchronous extension in imaginary time, as used in this work. Then it proceeds by randomly choosing a seed coordinate $(i,\ell_i)$ with its partner coordinate $(j,\ell_j)$ determined by the symmetry operation, and the pair is activated only when the two seed spins are opposite, i.e., $\sigma_{i,\ell_i}^z=-\sigma_{j,\ell_j}^z$. The two clusters then grow simultaneously at space-time coordinates related by the chosen symmetry operation, by adding neighboring spins whose value matches that of the cluster they are attached to, with probabilities $p_{\tau}^{\rm G}=1-e^{-4\gamma}$ and $p_{\mathbf{r}}^{\rm G}=1-e^{-4\Delta\tau J}$ along the imaginary-time and spatial directions, respectively. If the neighboring spin of either cluster has a spin value different from that cluster, the candidate step is skipped and neither cluster is extended. Once the growth of both clusters is completed, all spins in the two clusters are flipped simultaneously. As in the Wolff update, $p_{\tau}^{\rm G}$ and $p_{\mathbf{r}}^{\rm G}$ are likewise designed to ensure that the two-cluster update is always accepted. Besides, the $\tau$-Wolff update provides a complementary update scheme to the Wolff and geometric cluster updates described above. It grows the Wolff cluster only along the imaginary-time direction, by adding neighboring spins with the probability $p_{\tau}^{\rm W}=1-e^{-2\gamma}$. The energy change arising from the spatial interactions [the first term of $H_{\rm class}$ in Eq.~(\ref{Eq:partition})] upon flipping the cluster is then incorporated into the acceptance probability, according to which the update is accepted or rejected. Finally, the local update is also frequently used in DT-QMC simulations of the TFIM. From a physical perspective, the local, $\tau$-Wolff, and Wolff updates change the total magnetization (i.e., $\sum_{\ell}\sum_i\sigma_{i,\ell}^z$) of the system, whereas the geometric cluster update preserves this quantity. Hence, a combination of these different update schemes in DT-QMC enables efficient and ergodic sampling of all relevant Ising spin configurations.

\subsubsection{The bond-accumulation sampling procedure} %\label{subsec:Imple_details}

Although the cluster update schemes work well in DT-QMC with a finite $\Delta\tau$, the cluster-growth process can be inefficient as it requires a large number of random numbers. Below, we use the Wolff cluster update scheme as a representative example to illustrate this issue. For a small $\Delta\tau$, the two bond probabilities $p_{\tau}^{\rm W}$ and $p_{\mathbf{r}}^{\rm W}$ behave quite differently, as $p_{\tau}^{\rm W}=1-e^{-2\gamma}\simeq 1-\Delta\tau h$ approaches unity, while $p_{\mathbf{r}}^{\rm W}=1-e^{-2\Delta\tau J}\simeq 2\Delta\tau J$ becomes vanishingly small. Hence, in the imaginary-time direction, the cluster extends almost freely and a neighboring bond connecting two equal spins is rejected (with the random number $r>p_{\tau}^{\rm W}$) only with the small probability $(1-p_{\tau}^{\rm W})\sim\Delta\tau h$. This means that, if the cluster growth does not reach a cut first, on average $\sim$$1/(\Delta\tau h)$ random numbers need to be drawn before it stops. By contrast, in the spatial direction, the cluster growth is strongly suppressed due to the small probability $\sim$$2\Delta\tau J$, and thus $\sim$$1/(2\Delta\tau J)$ random numbers are needed to achieve an accepted bond (satisfying $r<p_{\mathbf{r}}^{\rm W}$). Therefore, in both directions, the number of random numbers consumed per growth step scales as $1/\Delta\tau$, which renders the cluster updates increasingly inefficient as $\Delta\tau$ decreases. 

To overcome the issue, a bond-accumulation sampling procedure~\cite{Deng2002} was proposed to operate directly on finite-length intervals in the imaginary-time direction, thereby avoiding the need to visit every pair of neighboring spins. For convenience, we consider only bonds connecting two equal spins: such a bond is termed a ``frozen bond'' if the bond satisfies the cluster-growth condition of $r<p_{\tau}^{\rm W}$ or $r<p_{\mathbf{r}}^{\rm W}$ for the corresponding direction, and a ``broken bond'' otherwise. In contrast, bonds connecting unequal spins are simply skipped, and thus belong to neither category. During the cluster updates, spins connected by frozen bonds are included into the same cluster. In the following, we use Wolff cluster update in DT-QMC to illustrate the bond-accumulation sampling procedure. It considers the cumulative probability $\mathcal{P}_{\tau}(n)$ of encountering a broken bond within $n$ successive bonds on the imaginary-time axis at a fixed lattice site, and the analogous probability $\mathcal{P}_{\mathbf{r}}(n)$ of encountering a frozen bond within $n$ successive bonds across imaginary-time slices for a fixed pair of neighboring lattice sites $(i,j)$. Both cumulative probabilities sum over mutually exclusive events in which the corresponding event [i.e., a broken bond for $\mathcal{P}_{\tau}(n)$ and a frozen bond for $\mathcal{P}_{\mathbf{r}}(n)$] first occurs at the $k$-th (with $1\le k\le n$) of the $n$ successive bonds that connects two equal spins. For $\mathcal{P}_{\tau}(n)$, the event in which the first $(k-1)$ bonds are frozen and the $k$-th bond is broken has probability $(p_{\tau}^{\rm W})^{k-1}(1-p_{\tau}^{\rm W})$. Hence, $\mathcal{P}_{\tau}(n)$ can be evaluated by the summation as 
\begin{equation}\begin{aligned}
\label{Eq:CumuProbTau}
\mathcal{P}_{\tau}(n)
= \sum_{k=1}^n (p_{\tau}^{\rm W})^{k-1}(1-p_{\tau}^{\rm W})
= 1 - (p_{\tau}^{\rm W})^n.
\end{aligned}\end{equation}
The procedure then follows by mapping $\mathcal{P}_{\tau}(n)$ on the uniform distribution of the random number $r$ ($0<r<1$), yielding the solution of $n$ as $n_{\tau}=1+\bm{[}{\rm ln}(r)/{\rm ln}(p_{\tau}^{\rm W})\bm{]}$~\cite{CumuSample}, where ``$\bm{[}\cdot\bm{]}$'' denotes the integer part. If there is no cut within these $n_{\tau}$ bonds, the first $(n_{\tau}-1)$ bonds are set to frozen bonds (with the spins they connect added to the cluster), and the $n_{\tau}$-th bond is set to a broken bond; otherwise, the cluster growth simply terminates upon reaching the cut. Similarly, the cumulative probability $\mathcal{P}_{\mathbf{r}}(n)$ for spatial bonds is computed as
\begin{equation}\begin{aligned}
\label{Eq:CumuProbSpace}
\mathcal{P}_{\mathbf{r}}(n)
= \sum_{k=1}^n (1-p_{\mathbf{r}}^{\rm W})^{k-1}(p_{\mathbf{r}}^{\rm W})
= 1 - (1-p_{\mathbf{r}}^{\rm W})^n.
\end{aligned}\end{equation}
An analogous solution $n_{\mathbf{r}}$ can be obtained from comparing $\mathcal{P}_{\mathbf{r}}(n)$ with a uniform random number $r$, which gives $n_{\mathbf{r}}=1+\bm{[}{\rm ln}(r)/{\rm ln}(1-p_{\mathbf{r}}^{\rm W})\bm{]}$~\cite{CumuSample}. Then, for the fixed pair of neighboring sites $(i,j)$, the first $(n_{\mathbf{r}}-1)$ appearances of this spatial bond across imaginary-time slices are marked as broken, and the $n_{\mathbf{r}}$-th appearance is set to a frozen bond, through which the cluster extends to the neighboring lattice site. Note that $n_{\mathbf{r}}$ counts only bonds connecting equal spins, with bonds connecting unequal spins being skipped. We refer to such a spatial frozen bond as a ``bridge'', since it links the cluster across the spatial direction. Hence, instead of consuming $n_{\tau}$ or $n_{\mathbf{r}}$ random numbers by visiting each bond sequentially, the above bond-accumulation sampling achieves the same step with only a single random number. This overcomes the issue of drawing a large number of random numbers in the cluster updates in DT-QMC simulations.

The above bond-accumulation sampling procedure can be readily generalized to the cluster updates in CT-QMC. In the continuous-time limit (i.e., $\Delta\tau\to0$), the probabilities $\mathcal{P}_{\tau}(n)$ and $\mathcal{P}_{\mathbf{r}}(n)$ should be replaced by $\mathcal{P}_{\tau}(l)$ and $\mathcal{P}_{\mathbf{r}}(l)$, where $l=n\Delta\tau$ denotes the imaginary-time length. These functions describe the probabilities of encountering a broken bond and a frozen bond, respectively, within an interval of length $l$. From the equality (note $n=l/\Delta\tau$)
\begin{equation}\begin{aligned}
\label{Eq:Dtau0ptN}
\lim_{\Delta\tau\to0} (p_{\tau}^{\rm W})^n
= \lim_{\Delta\tau\to0}\big(1-\Delta\tau h\big)^{(hl)/(\Delta\tau h)}
= e^{-hl},
\end{aligned}\end{equation}
we arrive at $\mathcal{P}_{\tau}(l)=1-e^{-hl}$. This result reveals that, in the continuous-time limit, the probability of encountering a broken bond (a cut) follows a Poisson distribution~\cite{Rieger1999}. By drawing a random number $r$, the continuous length $l$ can be directly sampled, without iterating over discrete time slices, as~\cite{CumuSample}
\begin{equation}\begin{aligned}
\label{Eq:SampleLtau}
l_{\tau} = - \frac{\ln r}{h}.
\end{aligned}\end{equation}
An analogous result holds for the spatial probability $\mathcal{P}_{\mathbf{r}}(n)$. Based on the equality
\begin{equation}\begin{aligned}
\label{Eq:Dtau0prN}
\lim_{\Delta\tau\to0} (1-p_{\mathbf{r}}^{\rm W})^n
= \lim_{\Delta\tau\to0}(1-2\Delta\tau J)^{l/\Delta\tau}
= e^{-2Jl},
\end{aligned}\end{equation}
we obtain $\mathcal{P}_{\mathbf{r}}(l)=1-e^{-2Jl}$ using Eq.~(\ref{Eq:CumuProbSpace}). The length $l$ can then be similarly sampled as~\cite{CumuSample}
\begin{equation}\begin{aligned}
\label{Eq:SampleLr}
l_{\mathbf{r}} = - \frac{\ln r}{2J}.
\end{aligned}\end{equation}
In CT-QMC simulations, Eqs.~(\ref{Eq:SampleLtau}) and~(\ref{Eq:SampleLr}) are the central formulas used to implement the $\tau$-Wolff and Wolff cluster updates. Within the integer-based computation framework of CT-QMC (see Sec.~\ref{subsec:CTReps}), the lengths $l_{\tau}$ and $l_{\mathbf{r}}$ are transformed into integers as $n_{\tau}=\bm{[}l_{\tau}/\delta_{\tau}\bm{]}+1$ and $n_{\mathbf{r}}=\bm{[}l_{\mathbf{r}}/\delta_{\tau}\bm{]}+1$, respectively. Below, we provide the implementation details of the cluster update schemes in CT-QMC simulations for the TFIM based on the bond-accumulation sampling procedure.

\begin{figure}[t]
\includegraphics[width=0.958\columnwidth]{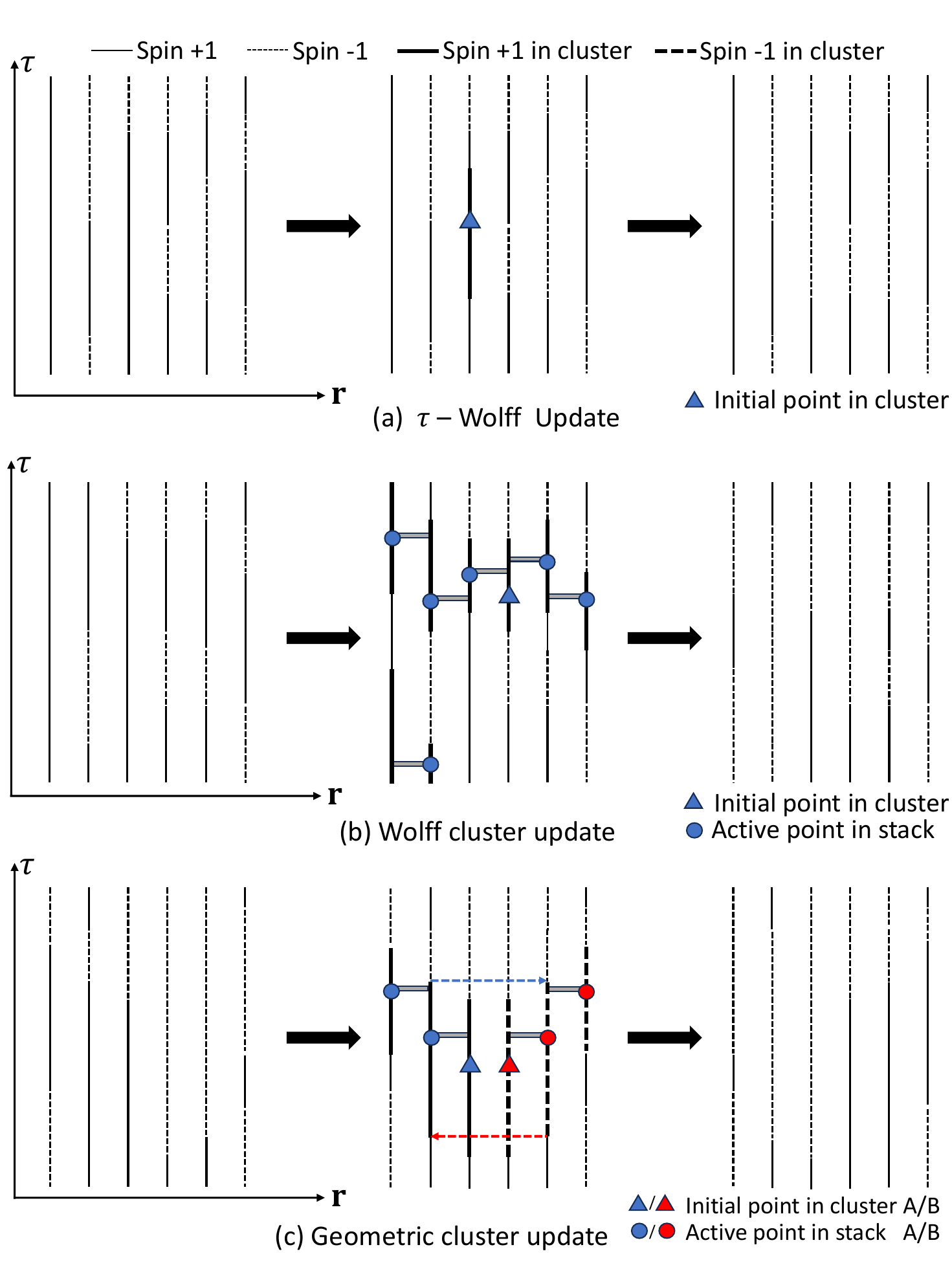}
\caption{
Illustration of three update schemes in CT-QMC for the TFIM: (a) $\tau$-Wolff update, (b) Wolff cluster update, and (c) geometric cluster update. In all panels, the left, middle, and right subplots correspond to the initial spin configuration, the cluster-growth process, and the final configuration, respectively. In (a), the cluster grows only along the imaginary-time direction from the initial point. In (b), the cluster grows along both the time and spatial directions from the initial point. In (c), two clusters with opposite spins grow simultaneously from two initial points, and they extend along the spatial direction with inversion symmetry but uniformly along the imaginary-time axis. In (b) and (c), blue/red triangles mark the randomly chosen initial points, blue/red circles denote points added to the stack during the cluster growth, and gray horizontal lines represent the bridges (spatial frozen bonds) connecting the worldlines of two NN lattice sites. In (c), the blue/red horizontal dashed lines illustrate the combined space-time symmetry used in the geometric cluster update, which relates the two clusters.
}
\label{fig:Fig_2Updates}
\end{figure}

\subsubsection{The \texorpdfstring{$\tau$}{}-Wolff update}
\label{subsubsec:TauWolffScheme}

We first discuss the $\tau$-Wolff update. As illustrated in Fig.~\ref{fig:Fig_2Updates}(a), a single $\tau$-Wolff update starts from a randomly chosen space-time point $(i_0,\tau_0)$, where $i_0$ denotes the lattice site index and $\tau_0$ the imaginary-time coordinate. The time distance $d_{+}$ from $\tau_0$ to the first cut on the same worldline towards the $\tau=\beta$ direction can be determined, and similarly the distance $d_{-}$ towards $\tau=0$. Then two lengths $l_{\tau}^+$ and $l_{\tau}^-$ are sampled via Eq.~(\ref{Eq:SampleLtau}), and the corresponding effective lengths $c_{\tau}^+$ and $c_{\tau}^-$ can be computed as $c_{\tau}^+={\rm min}(d_{+},l_{\tau}^+)$ and $c_{\tau}^-={\rm min}(d_{-},l_{\tau}^-)$. Hence, the imaginary-time range from $(i_0,\tau_1)$ to $(i_0,\tau_2)$ is included as the $\tau$-Wolff cluster, with $\tau_1=\tau_0-c_{\tau}^-$ and $\tau_2=\tau_0+c_{\tau}^+$. Subsequently, by applying the Metropolis-Hastings algorithm~\cite{Hastings1970} with the configuration weight $W_{\mathcal{C}}$ in Eq.~(\ref{Eq:HclassCT}), the cluster is flipped with an acceptance probability
\begin{equation}\begin{aligned}
\label{Eq:TauWolff}
\mathcal{A}
&= {\rm min}\Big\{1,\frac{\mathcal{P}(\mathcal{C}^{\prime}\to\mathcal{C})}{\mathcal{P}(\mathcal{C}\to\mathcal{C}^{\prime})}\frac{W_{\mathcal{C}^{\prime}}}{W_{\mathcal{C}}}\Big\}
 = {\rm min}\Big\{1,\frac{\mathcal{W}_{\mathbf{r}}(\mathcal{C}^{\prime})}{\mathcal{W}_{\mathbf{r}}(\mathcal{C})}\Big\} \\
&= {\rm exp}\Big\{-\Big[2J\sigma_{i_0}^z(\tau_0)\sum_{\langle i_0i_1\rangle}\int_{\tau_1}^{\tau_2}\sigma_{i_1}^z(\tau)d\tau\Big]^+\Big\},
\end{aligned}\end{equation}
where $\mathcal{P}(\mathcal{C}\to\mathcal{C}^{\prime})$ is the {\it a priori} proposal probability~\cite{Hastings1970}, $\sigma_{i_0}^z(\tau_0)$ is the spin at $(i_0,\tau_0)$ point in the initial configuration $\mathcal{C}$, $\langle i_0i_1\rangle$ denotes the NN lattice site $i_1$ of $i_0$ site, and the notation ``$[\cdot]^+$'' is defined as $[x]^+\equiv{\rm max}(0,x)$. Note that, $W_{\mathcal{C}}=\mathcal{W}_{\tau}(\mathcal{C})\mathcal{W}_{\mathbf{r}}(\mathcal{C})$ based on Eq.~(\ref{Eq:HclassCT}), and the imaginary-time weight ratio $\mathcal{W}_{\tau}(\mathcal{C}^{\prime})/\mathcal{W}_{\tau}(\mathcal{C})$ and the ratio $\mathcal{P}(\mathcal{C}^{\prime}\to\mathcal{C})/\mathcal{P}(\mathcal{C}\to\mathcal{C}^{\prime})$ exactly cancel each other, leading to the second equality in Eq.~(\ref{Eq:TauWolff}). Once the update is accepted, the spin inside the cluster range is flipped. This modifies the configuration and its structure of segments and cuts: if $l_{\tau}^-<d_{-}$, a new cut is created at $(i_0,\tau_1)$; otherwise, the lower cut at $(i_0,\tau_0-d_{-})$ is annihilated. Analogously, for the positive direction, if $l_{\tau}^+<d_{+}$, a new cut is created at $(i_0,\tau_2)$; otherwise, the upper cut at $(i_0,\tau_0+d_{+})$ is annihilated. Accordingly, the link-segment tables and the associated segment information must be updated. Regarding a flipped cluster, there are four possibilities for the configuration change: (i) the lower cut is shifted; (ii) the upper cut is shifted; (iii) two cuts are created; (iv) two cuts are annihilated. While (i) and (ii) leave the numbers of cuts and segments unchanged, (iii) creates two cuts and inserts a new segment, and (iv) removes two cuts and deletes one segment. All these four cases are illustrated in Fig.~\ref{Fig:segment_reconnections} and described in detail in Appendix~\ref{App:segment_storage}. A representative configuration change upon an accepted $\tau$-Wolff update for the case (iii), which involves creating two cuts and inserting a new segment, is depicted in Fig.~\ref{fig:Fig_2Updates}(a). 

\subsubsection{The Wolff cluster update} 
%\label{subsubsec:WolffScheme}

The Wolff cluster update can be viewed as a generalization of the $\tau$-Wolff update. It additionally samples an imaginary-time length $l_{\mathbf{r}}$ using Eq.~(\ref{Eq:SampleLr}), and creates the bridges (spatial frozen bonds) to extend the cluster along the spatial direction. In this way, the spatial weight ratio $\mathcal{W}_{\mathbf{r}}(\mathcal{C}^{\prime})/\mathcal{W}_{\mathbf{r}}(\mathcal{C})$ in Eq.~(\ref{Eq:TauWolff}) also cancels out, and thus the acceptance probability $\mathcal{A}$ of the cluster update (from $\mathcal{C}$ to $\mathcal{C}^{\prime}$) is guaranteed to be unity, i.e., the cluster move is always accepted, as in the Wolff update of DT-QMC. In CT-QMC simulations, a single Wolff cluster update can be divided into the following steps:

(1) Randomly choose a space-time point $(i_0,\tau_0)$, record its spin $\sigma_0^z$, and identify the segment containing it.

(2) Grow the cluster along the imaginary-time direction starting from $(i_0,\tau_0)$, following the same procedure as in the $\tau$-Wolff update. The resulting cluster range is the imaginary-time interval from $(i_0,\tau_1)$ to $(i_0,\tau_2)$ [hereafter denoted as $(i_0,[\tau_1,\tau_2])$ for brevity]. Store this interval as a part of the entire Wolff cluster.

(3) Extend the cluster along the spatial direction by creating bridges between the interval $(i_0,[\tau_1,\tau_2])$ and the worldlines of the NN lattice sites of $i_0$. For a NN site $i_1$ of $i_0$, determine the overlap length $d_{\rm o}$ between the two intervals $(i_0,[\tau_1,\tau_2])$ and $(i_1,[\tau_1,\tau_2])$ that has the same spin $\sigma_0^z$. Here, $d_{\rm o}$ satisfies $d_{\rm o}\le (\tau_2-\tau_1)$. Then draw a random number $r$ and obtain $l_{\mathbf{r}}$ via Eq.~(\ref{Eq:SampleLr}). If $l_{\mathbf{r}}>d_{\rm o}$, skip this NN site and proceed to the next one; otherwise, scan the worldline of $i_1$ site from $\tau=\tau_1$ to $\tau=\tau_2$, sum the lengths of spin-$\sigma_0^z$ intervals, find the point $(i_1,\tau_{\rm s})$ at which the accumulated length reaches $l_{\mathbf{r}}$, and then store the point $(i_1,\tau_{\rm s})$ into the stack. Repeat this procedure till the entire length $d_{\rm o}$ has been covered. Iterate this process over all remaining NN sites of $i_0$.

(4) Check if the stack is empty. If so, go to step (5); otherwise, read a space-time point $(i_0,\tau_0)$ from the stack, and erase it from the stack. Go to step (2).

(5) The cluster is now completed. Flip the spin of all the intervals (the entire Wolff cluster) stored in step (2). Update the link-segment tables and the associated segment information used to record the spin configuration.

The above steps of a single Wolff cluster update are illustrated schematically in Fig.~\ref{fig:Fig_2Updates}(b). Several other important details for its implementation are worth noting. {\it First}, there can be multiple bridges connecting the intervals $(i_0,[\tau_1,\tau_2])$ and $(i_1,[\tau_1,\tau_2])$ in step (3), a situation not shown in Fig.~\ref{fig:Fig_2Updates}(b). {\it Second}, during the cluster growth in steps (2) and (3), one must check whether the involved intervals on the worldlines of $i_0$ and $i_1$ sites have already been included in the Wolff cluster. {\it Third}, for the unfrustrated TFIM (e.g., with only NN FM-type interaction), there is no need to store the time intervals identified in step (2), and one can instead flip the spin in each interval and update the configuration storage immediately after it is identified. For the frustrated TFIM (either physical or geometric frustration), however, it is necessary to store the entire Wolff cluster and flip it only after it is fully constructed, to avoid inconsistencies during the cluster growth. {\it Fourth}, in step (5), updating the configuration storage can be decomposed into modifying each time interval stored in step (2), and thus the four cases (i)-(iv) introduced for the $\tau$-Wolff update apply directly (see Fig.~\ref{Fig:segment_reconnections} and Appendix~\ref{App:segment_storage} for details).

\subsubsection{The geometric cluster update}
%\label{subsubsec:GeometricScheme}

The geometric cluster update follows a procedure similar to that of the Wolff update, except that it operates simultaneously on two clusters related by a space-time symmetry. In DT-QMC, the bond probabilities $p_{\tau}^{\rm G}$ and $p_{\mathbf{r}}^{\rm G}$ for the geometric cluster update read $p_{\tau}^{\rm G}=1-e^{-4\gamma}$ and $p_{\mathbf{r}}^{\rm G}=1-e^{-4\Delta\tau J}$. Similar to Eqs.~(\ref{Eq:CumuProbTau}) and~(\ref{Eq:CumuProbSpace}), this yields the integer solutions $n_{\tau}=1+\bm{[}{\rm ln}(r)/{\rm ln}(p_{\tau}^{\rm G})\bm{]}$ and $n_{\mathbf{r}}=1+\bm{[}{\rm ln}(r)/{\rm ln}(1-p_{\mathbf{r}}^{\rm G})\bm{]}$. Extending to CT-QMC, there are several adaptations regarding the bond-accumulation sampling. {\it First}, we note that, as $\Delta\tau\to0$ in DT-QMC, $p_{\tau}^{\rm G}=1-e^{-4\gamma}=1-\tanh^2(\Delta\tau h)\simeq 1 - (\Delta\tau h)^2$, leading to the following relation (with $n=l/\Delta\tau$)
\begin{equation}\begin{aligned}
\label{Eq:Dtau0ptNGeom}
\lim_{\Delta\tau\to0} (p_{\tau}^{\rm G})^n
&= \lim_{\Delta\tau\to0}\big[1-(\Delta\tau h)^2\big]^{\Delta\tau (h^2l)/(\Delta\tau h)^2} \\
&= \lim_{\Delta\tau\to0}e^{-\Delta\tau(h^2l)}= 1.
\end{aligned}\end{equation}
This means that, within the geometric cluster update, the probability of encountering a broken bond over a finite-time interval of length $l$, i.e., $\mathcal{P}_{\tau}(l)=1-(p_{\tau}^{\rm G})^{l/\Delta\tau}$ [analogous to Eq.~(\ref{Eq:CumuProbTau})], vanishes as $\Delta\tau\to0$. Consequently, in the continuous-time limit, the two clusters grow freely on the imaginary-time axis until either of them reaches a cut. {\it Second}, the spatial bond probability $p_{\mathbf{r}}^{\rm G}$ simplifies as $p_{\mathbf{r}}^{\rm G}=1-e^{-4\Delta\tau J}\simeq 4\Delta\tau J$ for small $\Delta\tau$, which yields
\begin{equation}\begin{aligned}
\label{Eq:Dtau0prNGeom}
\lim_{\Delta\tau\to0} (1-p_{\mathbf{r}}^{\rm G})^n
= \lim_{\Delta\tau\to0}(1-4\Delta\tau J)^{l/\Delta\tau}
= e^{-4Jl}.
\end{aligned}\end{equation}
Then, similar to Eq.~(\ref{Eq:SampleLr}) for the Wolff cluster update, a corresponding length $l_{\mathbf{r}}$ for the geometric cluster update can be sampled from a random number $r$ as
\begin{equation}\begin{aligned}
\label{Eq:SampleLrGeom}
l_{\mathbf{r}} = - \frac{\ln r}{4J},
\end{aligned}\end{equation}
through which the spatial bridges are identified and the two clusters then extend along the spatial direction. 

A single geometric cluster update proceeds analogously to steps (1)-(5) of the Wolff update, with several modifications to account for the two-cluster nature of the update. Here, we adopt the space-time symmetry that combines a spatial inversion with an imaginary-time alignment to discuss these modifications. In step (1), the update starts from a pair of space-time points $(i_0,\tau_0)$ and $(j_0,\tau_0)$ with opposite spins (i.e., $\sigma_0^z$ and $-\sigma_0^z$), where the lattice sites $i_0$ and $j_0$ are related by spatial inversion. In step (2), both clusters grow freely on the imaginary-time axis before they reach cuts, and a common cluster range $[\tau_1,\tau_2]$ needs to be identified. Using the distances from $\tau_0$ to the first cuts, i.e., $(d_+)_{i_0}$, $(d_-)_{i_0}$ for the $i_0$ cluster and $(d_+)_{j_0}$, $(d_-)_{j_0}$ for the $j_0$ cluster, the time coordinates $\tau_1$ and $\tau_2$ are given by $\tau_1=\tau_0-{\rm min}[(d_-)_{i_0},(d_-)_{j_0}]$ and $\tau_2=\tau_0+{\rm min}[(d_+)_{i_0},(d_+)_{j_0}]$. In step (3), the spatial NN site pairs $(i_0,i_1)$ and $(j_0,j_1)$ are also related by spatial inversion. For the two clusters, a common overlap length $d_{\rm o}$ must be identified. This overlap might consist of multiple intervals, and within each interval, the worldlines of $i_0$ and $i_1$ carry the spin $\sigma_0^z$, while those of $j_0$ and $j_1$ carry the spin $-\sigma_0^z$. Then, the bridges are built by sampling $l_{\mathbf{r}}$ via Eq.~(\ref{Eq:SampleLrGeom}) and comparing it with $d_{\rm o}$, and if they exist, the associated points $(i_1,\tau_{\rm s})$ and $(j_1,\tau_{\rm s})$ are added to the stack. In step (4), a pair of points, one for each cluster, is read from the stack, and these points serve as the new starting seeds for the subsequent cluster growth by steps (2) and (3). In step (5), once the two clusters are completed and flipped, updating the configuration storage proceeds in the same way as in the Wolff cluster update. The entire process of a single geometric cluster update is shown schematically in Fig.~\ref{fig:Fig_2Updates}(c).

\subsubsection{Extensions to AFM interactions and to the frustrated TFIM}
%\label{subsubsec:GeometricScheme}

All the above discussions for the three update schemes focus on the simple TFIM with only NN FM-type interaction. Extensions to NN AFM-type interaction and to frustrated $J_1$-$J_2$ TFIM are straightforward. First of all, in DT-QMC, regardless of whether the interaction $J_{\alpha}$ is FM or AFM, the spatial bond probability for the Wolff cluster update is generally given by $p_{\mathbf{r}}^{\rm W}=1-e^{-2\Delta\tau|J_{\alpha}|}$, where $\alpha$ labels the neighbor range, e.g., $\alpha=1$ for NN and $\alpha=2$ for NNN. Similarly, the geometric cluster update features $p_{\mathbf{r}}^{\rm G}=1-e^{-4\Delta\tau|J_{\alpha}|}$. Accordingly, in CT-QMC, the sampled length $l_{\mathbf{r}}$ in Eqs.~(\ref{Eq:SampleLr}) and~(\ref{Eq:SampleLrGeom}) should be replaced by $l_{\mathbf{r}}=-\ln r/(2|J_{\alpha}|)$ for the Wolff cluster update and $l_{\mathbf{r}}=-\ln r/(4|J_{\alpha}|)$ for the geometric cluster update, respectively. For NN AFM interaction (i.e., $J_1>0$), the Wolff cluster grows along the spatial direction through spatial NN bonds that connect opposite spins, whereas the remaining steps are identical. For the frustrated $J_1$-$J_2$ TFIM, e.g., $J_1<0$ and $J_2>0$, all the NN and NNN bonds need to be checked when extending the Wolff cluster spatially, and the cluster grows via either NN bonds connecting equal spins or NNN bonds connecting opposite spins. In this case, the cluster can contain disjoint time intervals with opposite spins on the same worldline, which makes additional storage for the cluster necessary. These implementation modifications relative to the simple NN FM-type TFIM also apply to the geometric cluster update. In addition, these extensions do not affect the cluster growth along the imaginary-time axis, since the coupling in this direction is always FM-type [see Eq.~(\ref{Eq:GammaTau})]. Hence, the $\tau$-Wolff update scheme applies directly to these extended cases, and Eq.~(\ref{Eq:TauWolff}) remains valid with only the spatial interaction energy being modified. Finally, these three update schemes are readily applicable to the TFIM on arbitrary lattice geometries and in arbitrary dimensions, for both DT-QMC and CT-QMC.

%&&&&&&&&&&&&&&&&&&&&&&&&&&&&&&&&&&&&&&&&&&&&&&&&&&&&&&&&&&&&&&&&&&&&&&&&&&
%____________________________ New Section _________________________________
%&&&&&&&&&&&&&&&&&&&&&&&&&&&&&&&&&&&&&&&&&&&&&&&&&&&&&&&&&&&&&&&&&&&&&&&&&&
\section{Benchmark results for the simple TFIM}
\label{sec:NumResults}

In this section, we concentrate on the benchmark results of CT-QMC against the conventional DT-QMC on the simple 2D TFIM with only NN FM-type interaction, namely $J_1=-J$ with $J=1$ in the Hamiltonian~(\ref{Eq:TFIMmodel}). These results include the algorithmic check and fundamental observables (Sec.~\ref{subsec:Basic}), quantum critical properties (Sec.~\ref{subsec:QCPtests}), and dynamical properties (Sec.~\ref{subsec:Dynamical}). 

In both DT-QMC and CT-QMC simulations, we use a combined algorithm of the $\tau$-Wolff, Wolff, and geometric cluster updates. Specifically, in each Monte Carlo sweep, we perform five rounds of $\tau$-Wolff updates, five Wolff cluster updates, and five geometric cluster updates. Here, a round of $\tau$-Wolff updates consists of $\sim$$N_s$ individual $\tau$-Wolff moves, i.e., approximately one move per lattice site (worldline). We verify that such a setup can significantly suppress the autocorrelation between successive sweeps even near the QCP. Moreover, we find that the acceptance rate of the $\tau$-Wolff update is consistently around $0.5$ in practical simulations. For statistics, we typically use $\sim$$10^4$ measurement samples after sufficient thermalization to obtain the averages and error bars of physical observables, using a standard binning analysis. 

\subsection{Algorithmic check and fundamental observables}
\label{subsec:Basic}

\begin{figure}[t]
\includegraphics[width=0.905\columnwidth]{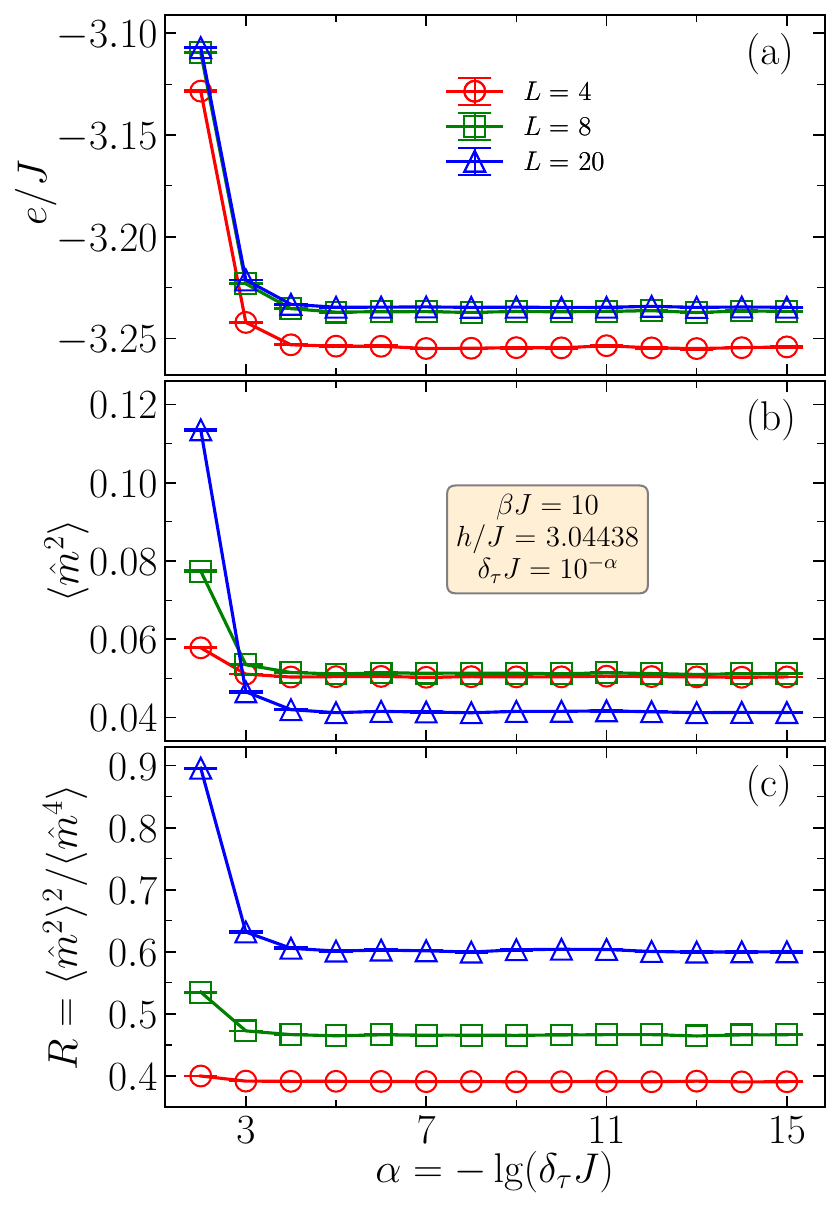}
\caption{
Convergence tests of physical observables with respect to the manually chosen imaginary-time spacing $\delta_\tau=\beta/\mathcal{M}$ in CT-QMC simulations for the TFIM. Panels (a)--(c) show the total energy density $e/J$, mean-squared magnetization $\langle\hat{m}^2\rangle$, and Binder ratio $R=\langle\hat{m}^2\rangle^2/\langle\hat{m}^4\rangle$, respectively, for $L=4,8,20$ as functions of $\alpha=-\lg(\delta_\tau J)$ [with $\delta_\tau J=10^{-\alpha}$]. The parameters are $\beta J=10$ and $h/J=3.04438$. All quantities converge within statistical uncertainties for $\delta_\tau J\lesssim 10^{-5}$.
}
\label{fig:Fig_3TestNmGrid}
\end{figure}

As discussed in Sec.~\ref{subsec:CTReps}, we introduce a prescribed imaginary-time spacing $\delta_\tau=\beta/\mathcal{M}$ to achieve an integer-based computation framework for the CT-QMC method. Theoretically, measured physical observables should converge with respect to $\delta_\tau$, as long as it is sufficiently small to correctly resolve the segment boundaries (cuts). Practically, the rounding error arising from mapping cuts to the integer grid (of order $\delta_\tau$) must be much smaller than the statistical uncertainty. In Fig.~\ref{fig:Fig_3TestNmGrid}, we show the convergence of several physical observables with $\alpha=-\lg(\delta_\tau J)$ (where we use $\delta_\tau J=10^{-\alpha}$) in CT-QMC simulations, including the total energy density $e/J$, mean-squared magnetization $\langle\hat{m}^2\rangle$, and Binder ratio $R=\langle\hat{m}^2\rangle^2/\langle\hat{m}^4\rangle$. The simulations are performed for a representative parameter set of the TFIM, with $\beta J=10$ and $h/J=3.04438$ near the corresponding FM-PM QCP~\cite{Deng2002,Huang2020}. We confirm that the convergence behavior is similar for all other physical quantities involved in our simulations, as well as for other parameter sets. Moreover, we observe a slightly slower convergence for larger system sizes, especially for $\langle\hat{m}^2\rangle$ and $R$. Importantly, this does not pose a practical bottleneck in CT-QMC, since its computational cost remains essentially independent of $\delta_\tau$ (due to the bond-accumulation sampling). Hence, one can always choose a sufficiently small $\delta_\tau$ to ensure convergence of all observables, without incurring additional computational effort. Based on the convergence tests, we adopt $\delta_\tau J=10^{-8}$ in all subsequent CT-QMC simulations, for which we verify that the measured observables converge well even for the largest simulated system size $L=96$.

\begin{figure}[t]
\includegraphics[width=0.903\columnwidth]{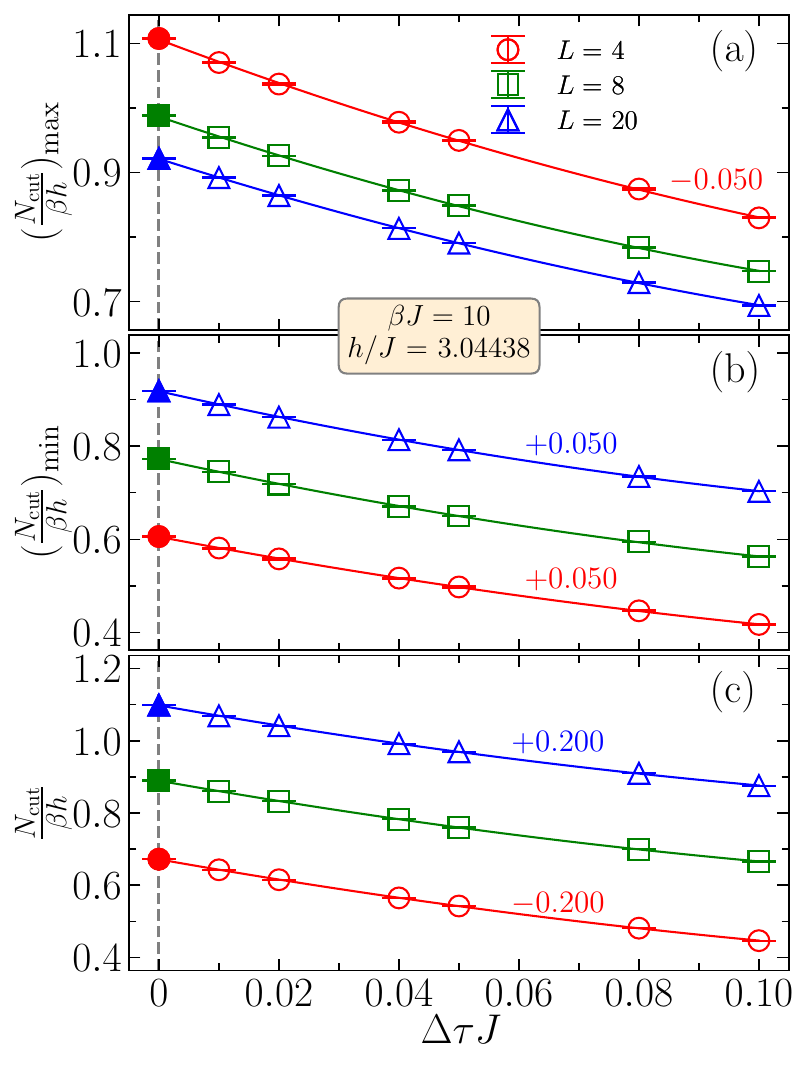}
\caption{
Benchmark of the normalized cut number $N_{\text{cut}}/(\beta h)$ in the spin configuration in CT-QMC against DT-QMC for the TFIM. Panels (a)--(c) show the maximum, minimum, and average of $N_{\text{cut}}/(\beta h)$, respectively, as functions of the Trotter step $\Delta\tau J$ in DT-QMC, for $L=4, 8, 20$. Filled symbols at $\Delta\tau J=0$ denote the CT-QMC results, whereas open symbols represent the DT-QMC results. Solid curves are least-squares fits to all displayed data with quadratic polynomials in $\Delta\tau J$. For clarity, some curves are vertically shifted by constant offsets, as indicated by the numbers next to them. The parameters are $\beta J =10$ and $h/J=3.04438$.
}
\label{fig:Fig_4NmInterface}
\end{figure}

\begin{figure}[t]
\includegraphics[width=0.910\columnwidth]{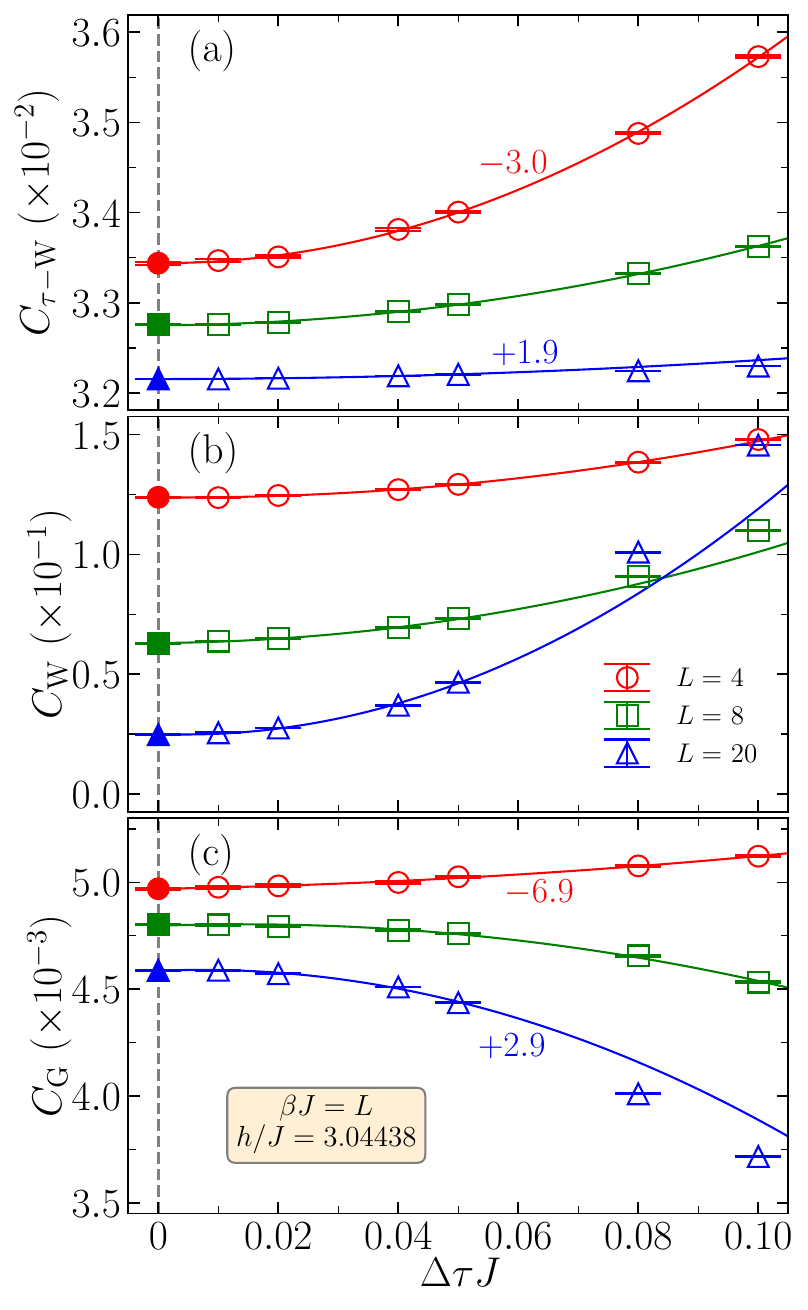}
\caption{
Benchmark of the cluster size fractions (denoted as $C_{\tau{\rm-W}}$, $C_{\rm W}$, $C_{\rm G}$) for the $\tau$-Wolff, Wolff, and geometric cluster updates in CT-QMC against DT-QMC for the TFIM. Panels (a)--(c) plot $C_{\tau{\rm-W}}$, $C_{\rm W}$, and $C_{\rm G}$, respectively, as functions of the Trotter step $\Delta\tau J$ in DT-QMC, for $L=4, 8, 20$. Filled symbols at $\Delta\tau J=0$ denote the CT-QMC results, whereas open symbols represent the DT-QMC results. Solid curves are least-squares fits to the data with quadratic polynomials in $\Delta\tau J$ (restricted to the small-$\Delta\tau J$ regime). For clarity, some curves are vertically shifted by constant offsets, as indicated by the numbers next to them. The parameters are $\beta J =L$ and $h/J=3.04438$.
}
\label{fig:Fig_5ClustSize_tanh}
\end{figure}

The key insight for extending the DT-QMC method to the continuous-time limit (i.e., CT-QMC) is that, while the number of imaginary-time slices in DT-QMC diverges as $\Delta\tau\to0$, the segment and cut structure of the spin worldlines remains well-defined and finite in number, as illustrated in Fig.~\ref{fig:Fig01_DtCTCfg}. Physically, this can be inferred from Eq.~(\ref{Eq:sigmaxCut}), which relates the cut number $N_{\rm cut}$ to the transverse magnetization $\langle\sigma^x \rangle$. Since $\langle\sigma^x \rangle$ always remains finite, it directly follows that $N_{\rm cut}$ must also be finite. This finite cut number is the cornerstone of the CT-QMC method, enabling the segment representation of spin configurations. To explicitly show this property, we perform a benchmark of the normalized cut number $N_{\text{cut}}/(\beta h)$ in CT-QMC against DT-QMC for the TFIM. In Fig.~\ref{fig:Fig_4NmInterface}, we plot the maximum, minimum, and average of $N_{\text{cut}}/(\beta h)$ from DT-QMC as functions of the Trotter step $\Delta\tau J$, and include the CT-QMC results at $\Delta\tau J=0$ for comparison. These simulations are performed at $h/J=3.04438$ with $\beta J=10$ for system sizes $L=4, 8, 20$, and $N_{\text{cut}}$ is obtained by directly counting the number of cuts in the spin configuration. We observe that all three quantities from DT-QMC converge to the corresponding CT-QMC results as $\Delta\tau J\to0$, thus confirming the finite-cut-number property. In addition, we find that all the displayed data of $N_{\text{cut}}/(\beta h)$ from both DT-QMC and CT-QMC are well described by quadratic polynomials in $\Delta\tau J$.

\begin{figure}[t]
\includegraphics[width=1.00\columnwidth]{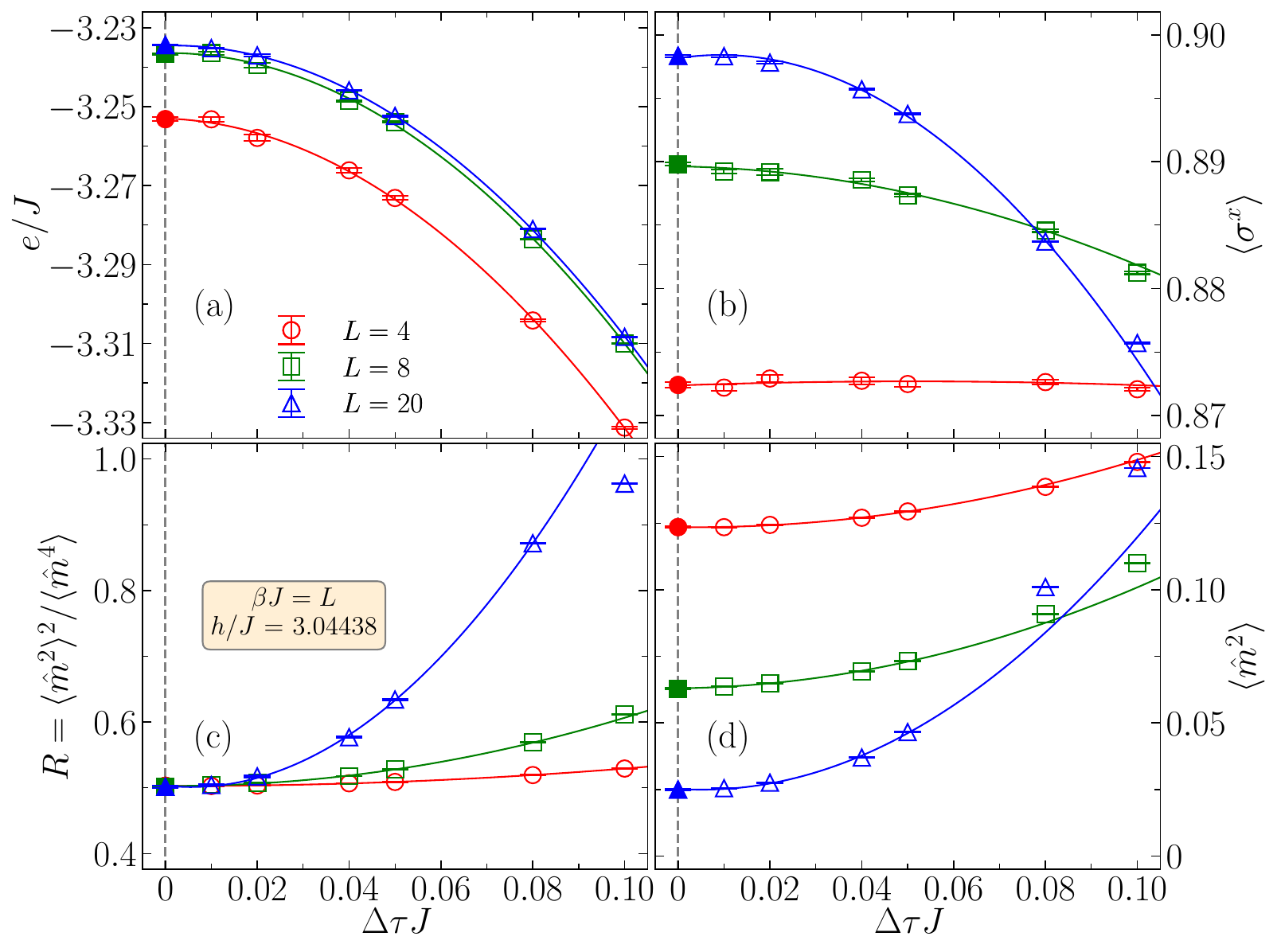}
\caption{
Benchmark of several physical observables in CT-QMC against DT-QMC. Panels (a)--(d) show the total energy density $e/J$, transverse magnetization $\langle \hat{\sigma}^{x}\rangle$, Binder ratio $R=\langle\hat{m}^2\rangle^2/\langle\hat{m}^4\rangle$, and mean-squared magnetization $\langle\hat{m}^2\rangle$, respectively, as functions of the Trotter step $\Delta\tau J$ in DT-QMC, for $L=4, 8, 20$. Filled symbols at $\Delta\tau J=0$ denote the CT-QMC results, whereas open symbols represent the DT-QMC results. Solid curves are least-squares fits to the data with quadratic polynomials in $\Delta\tau J$ (in the small-$\Delta\tau J$ regime). The parameters are $\beta J=L$ and $h/J=3.04438$.
}
\label{fig:Fig_6StaDtCTtanh}
\end{figure}

We then benchmark the update schemes in CT-QMC against those in DT-QMC. Specifically, we examine the cluster size fractions for the $\tau$-Wolff, Wolff, and geometric cluster updates, denoted as $C_{\tau{\rm-W}}$, $C_{\rm W}$, and $C_{\rm G}$, respectively. In DT-QMC, $C_{\tau{\rm-W}}$ is defined as the number of imaginary-time slices contained in the cluster, normalized by $M$ (with $M=\beta/\Delta\tau$), while $C_{\rm W}$ and $C_{\rm G}$ are defined as the number of space-time lattice points contained in the cluster, normalized by $N_sM$ (with $N_s=L^2$). In CT-QMC, these three quantities are instead defined as the total length of imaginary-time intervals in the cluster, normalized by $\beta$ (for the $\tau$-Wolff update) or by $N_s\beta$ (for the Wolff and geometric cluster updates). In Fig.~\ref{fig:Fig_5ClustSize_tanh}, we plot $C_{\tau{\rm-W}}$, $C_{\rm W}$, and $C_{\rm G}$ from DT-QMC as functions of the Trotter step $\Delta\tau J$, and include the CT-QMC results at $\Delta\tau J=0$ for comparison. These simulations are performed at $h/J=3.04438$ with $\beta J=L$ for $L=4,8,20$. It is evident that all three quantities connect smoothly from DT-QMC to CT-QMC as $\Delta\tau J\to0$. As in Fig.~\ref{fig:Fig_4NmInterface}, we also note that the data of $C_{\tau{\rm-W}}$, $C_{\rm W}$, and $C_{\rm G}$ from both DT-QMC and CT-QMC are well fitted by quadratic polynomials in $\Delta\tau J$. Besides, we find that the cluster size of the Wolff update is consistently larger than that of the geometric update. This is expected, since the latter requires two clusters to grow synchronously under a space-time symmetry, making it more difficult to extend across the spatial direction. For the geometric update, we observe that, for $L=8$ and $20$, the cluster size fraction increases with decreasing $\Delta\tau J$ in DT-QMC. We attribute this to the increasingly free extension of the two clusters on the imaginary-time axis as $\Delta\tau J\to0$, as revealed by Eq.~(\ref{Eq:Dtau0ptNGeom}). At $L=4$, the short worldline length (i.e., $\beta J=L=4$) makes the spatial extension of the two clusters more difficult, thus dominating the cluster growth and leading to a reduction of the cluster size fraction as $\Delta\tau J$ decreases. These benchmark results validate our implementation of the three update schemes in CT-QMC simulations.

Finally, we turn to the benchmark for fundamental observables of the TFIM from CT-QMC against DT-QMC. In Fig.~\ref{fig:Fig_6StaDtCTtanh}, we plot the total energy density $e/J$, transverse magnetization $\langle \hat{\sigma}^{x}\rangle$, Binder ratio $R$, and mean-squared magnetization $\langle\hat{m}^2\rangle$ from DT-QMC as functions of the Trotter step $\Delta\tau J$, and include the corresponding CT-QMC results at $\Delta\tau J=0$ for comparison. These simulations are also performed at $h/J=3.04438$ with $\beta J=L$ for $L=4,8,20$. We observe that the DT-QMC results of all four quantities converge smoothly to those from CT-QMC as $\Delta\tau\to0$. The combined data in the small-$\Delta\tau J$ regime from DT-QMC and CT-QMC are well described by quadratic polynomials in $\Delta\tau J$ with a negligible linear term. This is consistent with the quadratic Trotter error scaling in DT-QMC even with the asymmetric TS decomposition [see Eq.~(\ref{eq:Trotter})], as discussed in Sec.~\ref{subsec:DT-QMC}. Such a feature of vanishing linear terms is also observed in the quadratic polynomial fits in Figs.~\ref{fig:Fig_4NmInterface} and~\ref{fig:Fig_5ClustSize_tanh}. Regarding the Trotter errors in DT-QMC, as expected, they are clearly more significant for larger system sizes in $\langle \hat{\sigma}^{x}\rangle$, $R$ and $\langle\hat{m}^2\rangle$, as characterized by $[O(\Delta\tau J)-O(\Delta\tau J=0)]$ (with $O$ being the measured observable). For the total energy density $e/J$, the Trotter errors remain almost identical from $L=4$ to $L=20$, which originates from the compensating Trotter errors between the spin-interaction and transverse-field terms in the TFIM.

All the benchmark results in Figs.~\ref{fig:Fig_4NmInterface}--\ref{fig:Fig_6StaDtCTtanh} unambiguously confirm that the CT-QMC simulations correctly capture the $\Delta\tau J\to0$ limit of DT-QMC and are free of Trotter errors. We next examine the computational efficiency of the two methods. In terms of computational complexity, DT-QMC exhibits a scaling of $\mathcal{O}(M N_s)$, which increases linearly with $1/\Delta\tau$ at fixed $\beta$ (since $M=\beta/\Delta\tau$). In contrast, CT-QMC features a complexity of $\mathcal{O}(\beta N_s)$, which is insensitive to the imaginary-time spacing $\delta_{\tau}$. Regarding the actual simulation time, it was reported in Ref.~\cite{Deng2002} that, when using the same bond-accumulation sampling procedure, the Wolff cluster update in CT-QMC 
outperforms its DT-QMC counterpart when $\Delta\tau J\lesssim 0.05$ is used for the latter. We obtain comparable results for both the Wolff and geometric cluster updates. This reflects the interplay between the asymptotic computational complexity and implementation details of the cluster updates. In particular, cluster updates in CT-QMC require additional search operations to identify the segment containing a given space-time point, as well as more sophisticated data structures to store the spin configurations and to facilitate the cluster growth. On the other hand, the efficiency of Wolff and geometric cluster updates in DT-QMC is strongly suppressed by the increasing coupling anisotropy between the imaginary-time and spatial directions as $\Delta\tau$ decreases (see discussions in Sec.~\ref{subsec:DT-QMC}). Overall, the CT-QMC method provides a more efficient and accurate alternative to DT-QMC for the TFIM, which combines competitive computational performance in the cluster updates with the elimination of Trotter errors. 

%=================================================================
%_____________________________ New Subsection ____________________
%=================================================================
\subsection{Quantum critical properties}
\label{subsec:QCPtests}

\begin{figure*}[t]
\includegraphics[width=0.992\textwidth]{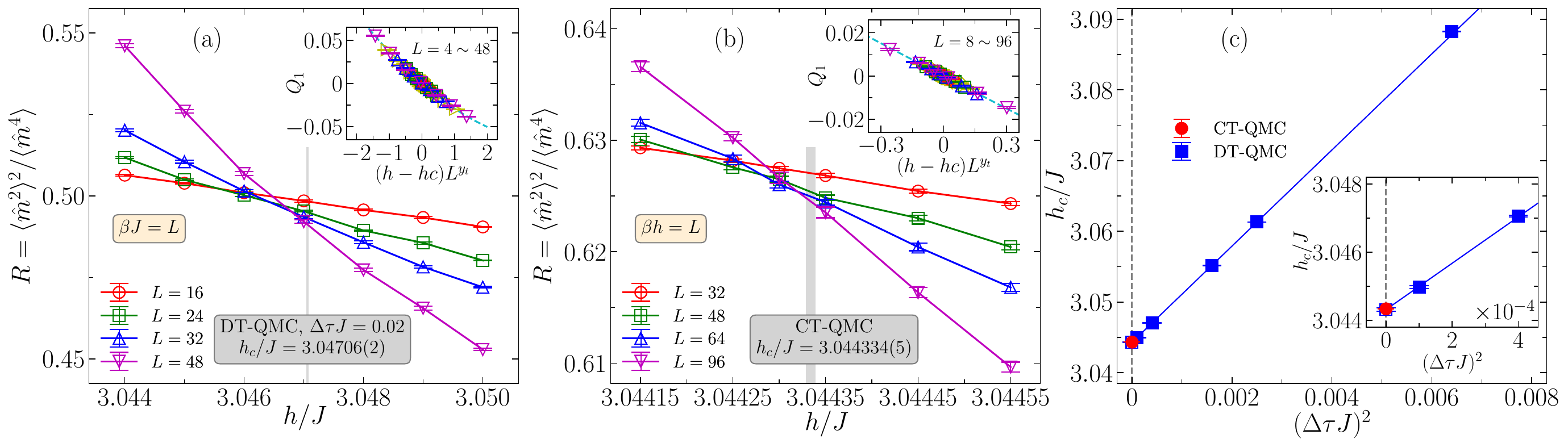}
\caption{
Benchmark of the QCP location $h_c/J$ in the 2D TFIM extracted from CT-QMC against that from DT-QMC. The simulations are performed by setting $\beta J=L$ in DT-QMC and $\beta h=L$ in CT-QMC. Panels (a) and (b) plot the Binder ratio $R=\langle \hat{m}^2\rangle^2/\langle \hat{m}^4\rangle$ as functions of $h/J$ near the QCP, obtained from DT-QMC with a Trotter step $\Delta\tau J=0.02$ and CT-QMC, respectively. Insets display the corresponding data collapse of $Q_1$ versus $(h-h_c)L^{y_t}$ [see Eqs.~(\ref{Eq:Binder_scaling}) and~(\ref{Eq:Q1_collapse})], which yields $h_c/J=3.04706(2)$ in (a) and $h_c/J=3.044334(5)$ in (b). Both $h_c/J$ values are shown as gray shading bands. Panel (c) shows the estimated $h_c/J$ obtained from DT-QMC (blue filled squares) as a function of $(\Delta\tau J)^2$, together with the CT-QMC result (red filled circle at $\Delta\tau J=0$). The solid line is a linear fit to four DT-QMC data points at $\Delta\tau J=0.01,0.02,0.04,0.05$, and the extrapolated value at $\Delta\tau J=0$ is $h_c/J=3.044316(50)$ (blue open square in the inset), which is well consistent with the CT-QMC estimate $h_c/J=3.044334(5)$ in (b). The inset in (c) is a zoom-in of the main panel within $\Delta\tau J\le 0.02$.
}
\label{fig:Fig_7QCPDaColse}
\end{figure*}

\begin{table}[b]
\centering
\caption{
Least-squares fitting results of the Binder ratio $R$ for the QCP in the 2D TFIM based on Eq.~(\ref{Eq:Binder_scaling}). Tables (a) and (b) show results of the fit parameters $(R_0,\{a_k\},b_1,b_2)$ and the QCP location $h_c/J$ for the DT-QMC with $\Delta\tau J=0.02$ and CT-QMC, respectively. The results for the expansion order $n=2$, $3$, and $4$ are included, which yield well converged values for $h_c/J$ in both cases. The $n=2$ results are used for the plots in the insets of Figs.~\ref{fig:Fig_7QCPDaColse}(a) and~\ref{fig:Fig_7QCPDaColse}(b).
}
\label{tab:data_collapse_fit}
\vspace{0.1cm}
\setlength{\tabcolsep}{7pt}
\begin{tabular}{@{}cccc@{}}
   \multicolumn{4}{c}{(a) DT-QMC with $\Delta\tau J=0.02$} \\[0.01cm]
   \toprule
   \begin{tabular}[c]{@{}c@{}}Expansion\\ order $n$\end{tabular}
      & \multicolumn{1}{c}{2}
      & \multicolumn{1}{c}{3}
      & \multicolumn{1}{c}{4}                          \\
      \midrule
      $R_0$ & $\phantom{-}0.4869(3)$ & $\phantom{-}0.4870(3)$ & $\phantom{-}0.4869(3)$ \\
      $a_1$ & $-0.0328(1)$ & $-0.0326(1)$ & $-0.0327(1)$ \\
      $a_2$ & $\phantom{-}0.0038(2)$ & $\phantom{-}0.0039(2)$ & $\phantom{-}0.0047(4)$ \\
      $a_3$ &                        & $-0.0002(1)$ & $-0.0002(1)$ \\
      $a_4$ &                        &              & $-0.0005(2)$ \\
      $b_1$ & $\phantom{-}0.096(2)$ & $\phantom{-}0.095(2)$ & $\phantom{-}0.097(2)$ \\
      $b_2$ & $\phantom{-}0.322(9)$ & $\phantom{-}0.324(9)$ & $\phantom{-}0.319(9)$ \\
      $h_c/J$ & $\phantom{-}3.04706(2)$ & $\phantom{-}3.04705(2)$ & $\phantom{-}3.04705(2)$ \\
      \bottomrule
      \addlinespace[0.2cm]
      \multicolumn{4}{c}{(b) CT-QMC} \\[0.01cm]
      \toprule
   \begin{tabular}[c]{@{}c@{}}Expansion\\ order $n$\end{tabular}
      & \multicolumn{1}{c}{2}
      & \multicolumn{1}{c}{3}
      & \multicolumn{1}{c}{4}                          \\
      \midrule
      $R_0$ & $\phantom{-}0.6226(3)$ & $\phantom{-}0.6226(3)$ & $\phantom{-}0.6226(3)$ \\
      $a_1$ & $-0.0502(6)$ & $-0.0514(8)$ & $-0.0516(9)$ \\
      $a_2$ & $\phantom{-}0.001(5)$ & $-0.002(5)$ & $\phantom{-}0.007(12)$ \\
      $a_3$ &                        & $\phantom{-}0.04(2)$ & $\phantom{-}0.05(2)$ \\
      $a_4$ &                        &              & $-0.1(2)$ \\
      $b_1$ & $\phantom{-}0.072(4)$ & $\phantom{-}0.072(4)$ & $\phantom{-}0.073(4)$ \\
      $b_2$ & $\phantom{-}0.15(3)$ & $\phantom{-}0.15(3)$ & $\phantom{-}0.14(3)$ \\
      $h_c/J$ & $\phantom{-}3.044334(5)$ & $\phantom{-}3.044334(5)$ & $\phantom{-}3.044333(5)$ \\
      \bottomrule
   \end{tabular}
\end{table}

Building on the benchmark data in Sec.~\ref{subsec:Basic}, we now proceed to accurately locate the FM-PM QCP in the simple 2D TFIM. Specifically, we compare the QCP location $h_c/J$ obtained from DT-QMC and CT-QMC calculations, and explicitly quantify the Trotter error in the DT-QMC estimate of $h_c/J$. To this end, we employ the Binder ratio $R$, a convenient dimensionless quantity that exhibits universal scaling behavior near the QCP. We perform the DT-QMC and CT-QMC simulations with $\beta\propto L$, which ensures that the thermodynamic and zero-temperature limits are approached simultaneously, consistent with the dynamical critical exponent $z=1$ at the QCP. The extracted $h_c/J$ is expected to be insensitive to the choice of the prefactor in the relation $\beta\propto L$. Therefore, we set $\beta J=L$ in DT-QMC and $\beta h=L$ in CT-QMC, as an additional consistency check for our results. The choice of $\beta h=L$ in CT-QMC was also adopted in Ref.~\cite{Deng2002}. We then carry out a systematic finite-size scaling analysis for the results of $R$ to extract $h_c/J$, with the critical exponents fixed to the established values of the 3D Ising universality class~\cite{Alan2018,Chang2025,Shapoval2026}. This approach allows us to reach high-precision estimates of $h_c/J$ from both CT-QMC and DT-QMC data.

Around the QCP, the critical scaling behavior of $R$ can be described by the following ansatz~\cite{Deng2002,Huang2020,Blote1995}
\begin{equation}
R = R_0 + \sum_{k=1}^{n}a_k (h-h_c)^k L^{k y_t} + b_1 L^{y_1} + b_2 L^{y_2},
\label{Eq:Binder_scaling}
\end{equation}
where $R_0,a_k,b_1,b_2$ are unknown parameters. The terms $R_0$ and $a_k$ correspond to a polynomial expansion of the scaling function $f[(h-h_c)L^{y_t}]$ (where $y_t=1/\nu$) around $h=h_c$. The $b_1$ and $b_2$ terms account for finite-size corrections beyond the leading scaling term, with exponents $y_1$ and $y_2$, respectively. In practice, we perform the least-squares fits for numerical data of $R$ as a function of $h$ and $L$ using Eq.~\eqref{Eq:Binder_scaling} to extract $h_c$ and the other unknown parameters. In the fitting procedure, we fix the exponents to their established values, i.e., $y_t=1.5868$, $y_1=-0.821$, and $y_2=-2$~\cite{Deng2002,Huang2020,Blote1995,Deng2003,Hou2019}. We have also tested the stability of the fits with respect to the expansion order $n$ in Eq.~\eqref{Eq:Binder_scaling} for $n=2,3,4$. Using the fitted parameters, we further check the data collapse of the quantity
\begin{equation}
Q_1 = R - R_0 - b_1L^{y_1} - b_2L^{y_2},
\label{Eq:Q1_collapse}
\end{equation}
which serves as an approximation of the scaling function $f[(h-h_c)L^{y_t}]$, up to higher-order corrections beyond the expansion order $n$. We note that one can alternatively use the mean-squared magnetization $\langle\hat{m}^2\rangle$ as a probe to determine the quantum critical properties. Similar to $R$, the rescaled quantity $\langle\hat{m}^2\rangle L^{\eta}$ (with $\eta$ as the anomalous dimension exponent) exhibits universal scaling behavior near the QCP and can be analyzed using the same ansatz in Eq.~\eqref{Eq:Binder_scaling}. We have also performed such an analysis for $\langle\hat{m}^2\rangle L^{\eta}$ in our calculations, and obtained almost identical $h_c/J$ results as those extracted from $R$. In the following, we focus on the finite-size scaling results of $R$.

\begin{figure}[t]
\includegraphics[width=0.99\columnwidth]{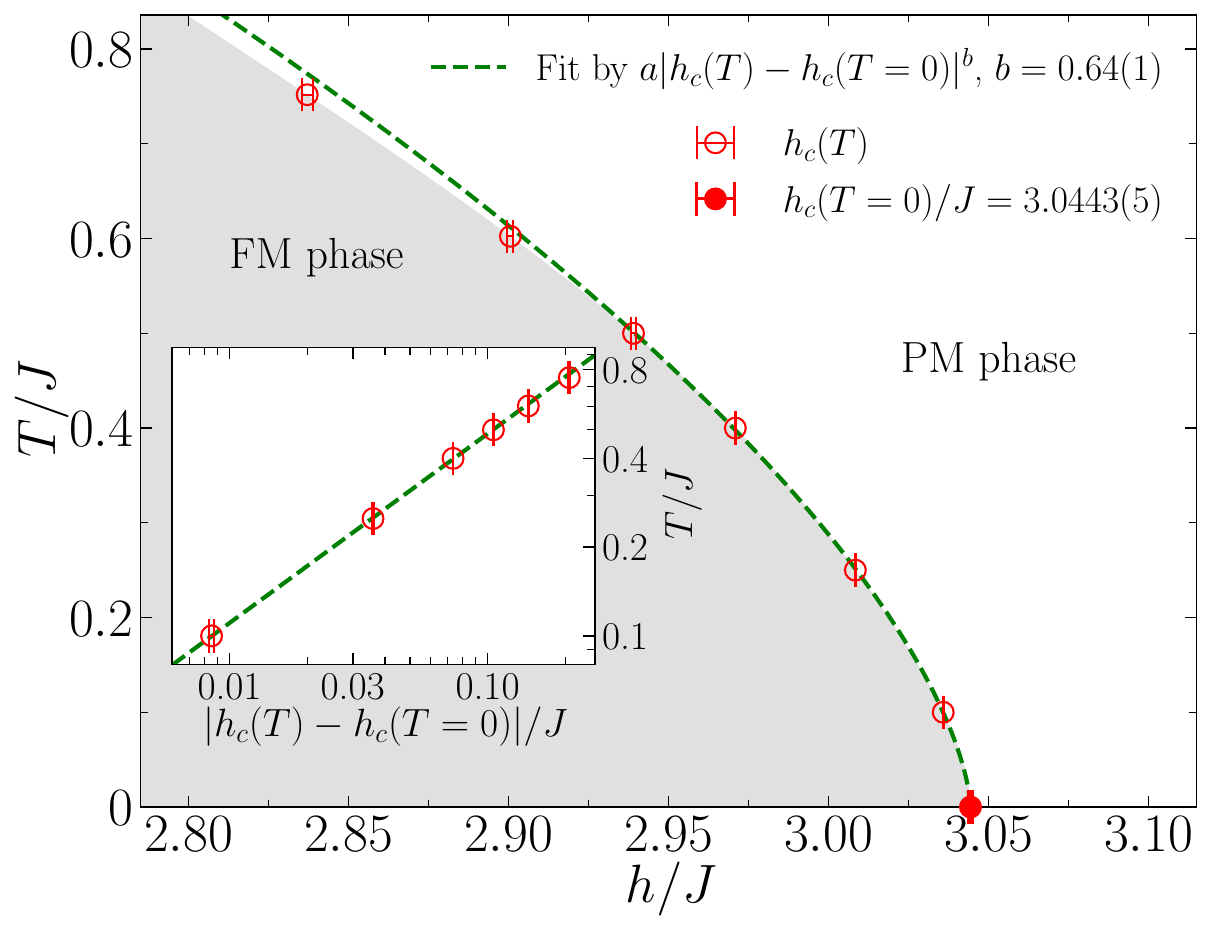}
\caption{
The transverse field-temperature ($h$-$T$) phase diagram of the 2D TFIM from our CT-QMC simulations. Open circles denote the thermal phase transition points $h_c(T)$ separating the FM and PM phases, which are obtained via fixed-$T$ simulations. The green dashed line represents a power-law fit of the form $T= a|h_c(T)-h_c(T=0)|^b$ to the $h_c(T)$ data points within $T/J\le 0.5$. The fit gives $h_c(T=0)/J=3.0443(5)$ (the filled circle) and the exponent $b=0.64(1)$. The former agrees well with our CT-QMC estimate shown in Fig.~\ref{fig:Fig_7QCPDaColse}(b), and the latter is consistent with $z\nu=0.629971(4)$~\cite{Shapoval2026} at the QCP. The FM phase is highlighted by the shaded gray area. The inset shows the log-log plot of $T/J$ versus $|h_c(T)-h_c(T=0)|/J$, along with the fitting curve from the main plot.
}
\label{fig:Fig_8m2Therm}
\end{figure}

In Fig.~\ref{fig:Fig_7QCPDaColse}, we present the finite-size results of $R$ versus $h/J$ around the QCP obtained from DT-QMC with $\Delta\tau J=0.02$ and CT-QMC. As expected, $R$ for different system sizes displays crossings at $h\sim h_c$, which become sharper as $L$ increases and should eventually develop into a discontinuous jump at $h=h_c$ in the TDL. Within the narrow windows near the QCP, both the DT-QMC and CT-QMC data for $R$ exhibit an almost linear dependence on $h/J$, which justifies the scaling ansatz in Eq.~(\ref{Eq:Binder_scaling}). We then perform least-squares fits to these data based on Eq.~(\ref{Eq:Binder_scaling}) to extract $h_c/J$ and the other fit parameters. The fits include DT-QMC data for $L=4\sim48$ and CT-QMC data for $L=8\sim96$, respectively. This yields nice data collapses of $Q_1$ [defined in Eq.~\eqref{Eq:Q1_collapse}] as a function of $(h-h_c)L^{y_t}$ over different system sizes, for both DT-QMC and CT-QMC, as illustrated in the insets of Figs.~\ref{fig:Fig_7QCPDaColse}(a) and~\ref{fig:Fig_7QCPDaColse}(b) [where $n=2$ in Eq.~(\ref{Eq:Binder_scaling}) is used]. From these fits, we obtain high-precision estimates of $h_c/J$ in both DT-QMC and CT-QMC calculations, i.e., $h_c/J=3.04706(2)$ for DT-QMC (with $\Delta\tau J=0.02$) and $h_c/J=3.044334(5)$ for CT-QMC. Their discrepancy is a manifestation of the Trotter error in the DT-QMC simulation. Moreover, our CT-QMC estimate is in excellent agreement with the value $h_c/J=3.044330(6)$ obtained from a worm-type QMC algorithm~\cite{Huang2020}, which is also free of Trotter errors. Subsequently, we repeat the DT-QMC simulations along with the above fitting procedure for different values of the Trotter step $\Delta\tau J$ ranging from $0.01$ to $0.08$, and compute the corresponding $h_c/J$. In Fig.~\ref{fig:Fig_7QCPDaColse}(c), we plot these $h_c/J$ results as a function of $(\Delta\tau J)^2$, and observe a clear linear dependence, which was also noted in Ref.~\cite{Deng2002}. This linearity in $(\Delta\tau J)^2$ again confirms the expected quadratic Trotter error scaling in our DT-QMC simulations. Based on a linear fit of $h_c/J$ as a function of $(\Delta\tau J)^2$ within the range $\Delta\tau J\le0.05$, we obtain the extrapolated value $h_c/J=3.044316(50)$ in the limit $\Delta\tau J\to0$, which agrees well with our CT-QMC estimate [see the inset of Fig.~\ref{fig:Fig_7QCPDaColse}(c)].

To further validate our estimates of $h_c/J$, we perform the fits using different values of the expansion order $n$ in Eq.~\eqref{Eq:Binder_scaling} and check the stability of the fitting procedure. In Table~\ref{tab:data_collapse_fit}, we present the fitting results for $n=2,3,4$ for both DT-QMC with $\Delta\tau J=0.02$ and CT-QMC, which correspond to the results shown in Figs.~\ref{fig:Fig_7QCPDaColse}(a) and~\ref{fig:Fig_7QCPDaColse}(b). We find that the extracted $h_c/J$ values are fairly stable with respect to $n$ for both DT-QMC and CT-QMC data, which differ only in the last decimal digit and are fully consistent within the error bars. The values of relevant fit parameters ($R_0,a_1,a_2,b_1,b_2$) also show reasonable stability with respect to $n$. In addition, we observe that, for DT-QMC data, all three fits ($n=2,3,4$) yield consistent quadratic polynomials (with rather small coefficients $a_2$ for the second-order term), since the contributions of the cubic and quartic terms for $n=3,4$ are negligibly small. As for the CT-QMC data, the fit for $n=2$ yields a clear linear relation as $a_2$ vanishes within the error bar, which is consistent with the $R$ results shown in Fig.~\ref{fig:Fig_7QCPDaColse}(b). The nonzero coefficients $a_3$ and $a_4$ in the fits for $n=3,4$ are attributed to the very narrow fitting window of $h/J$ (i.e., $0.0004$), which provides insufficient constraints and can lead to spurious higher-order coefficients. Nevertheless, this does not affect the extracted $h_c/J$, as evidenced by its consistency across $n=2,3,4$ in Table~\ref{tab:data_collapse_fit}(b).

An alternative way to estimate the QCP location $h_c/J$ in the TFIM is based on the scaling relation of the thermal phase transition temperature $T_c(h)$ in the FM phase near the QCP, i.e., $T_c(h)\propto |h-h_c|^{z\nu}$. To facilitate this analysis, we apply the CT-QMC method to compute the thermal transition point $h_c(T)$ at six fixed temperatures, $T/J=0.1,0.25,0.4,0.5,0.6,0.75$. The determination of $h_c(T)$ is similar to that for the QCP based on Eq.~(\ref{Eq:Binder_scaling}) but using the 2D Ising exponents, i.e., $y_t=1$, $y_1=-2$, and $y_2=-3$~\cite{Huang2020}. In Fig.~\ref{fig:Fig_8m2Therm}, we plot the $h_c(T)$ results, and show the power-law fit for $h_c(T)$ within $T/J\le0.5$ (the four lowest data points), using $T=a|h_c(T)-h_c(T=0)|^b$. This fit yields $h_c(T=0)/J=3.0443(5)$ and $b=0.64(1)$. The former agrees well with our CT-QMC estimate of the QCP location shown in Fig.~\ref{fig:Fig_7QCPDaColse}(b), and the latter is consistent with the established exponent $z\nu=0.629971(4)$~\cite{Shapoval2026} at the QCP. The power-law approach of $h_c(T)$ towards the QCP is further illustrated by the log-log plot in the inset of Fig.~\ref{fig:Fig_8m2Therm}.

\begin{figure*}[ht]
\includegraphics[width=\textwidth]{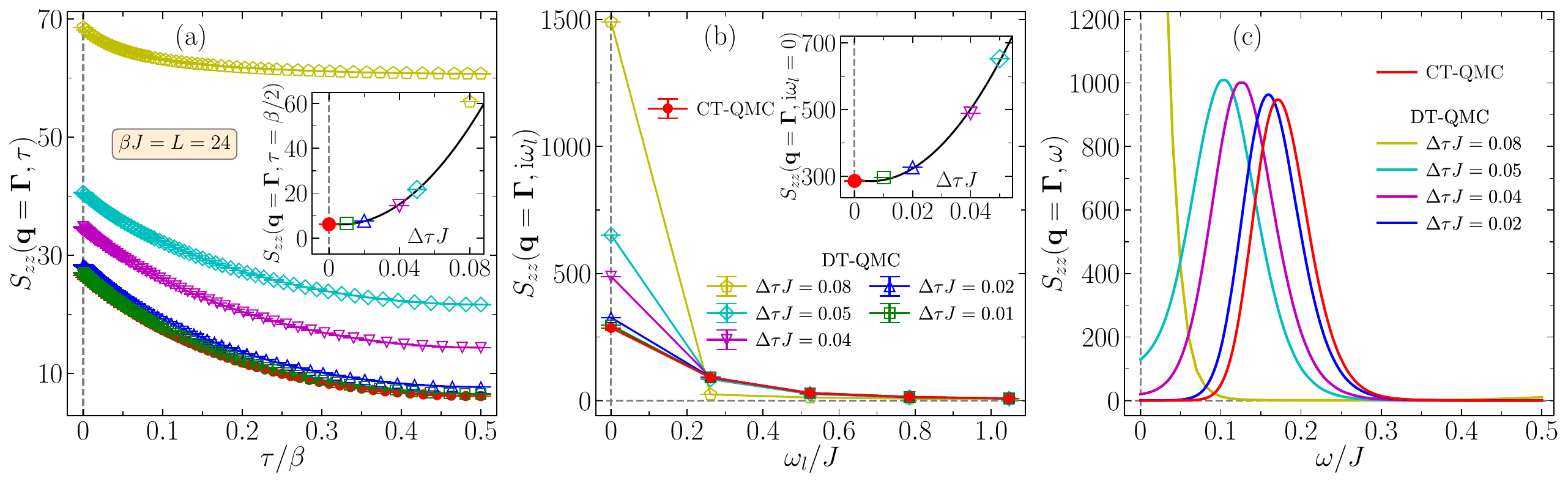}
\caption{
Benchmark of the imaginary-time spin-spin correlation $S_{zz}(\mathbf{q}=\boldsymbol{\Gamma},\tau)$ [with $\mathbf{q}_{\Gamma}=(0,0)$] and the dynamical structure factor $S_{zz}(\mathbf{q}=\boldsymbol{\Gamma},\omega)$ in CT-QMC against DT-QMC for the TFIM. Panels (a) and (b) show the results of $S_{zz}(\mathbf{q}=\boldsymbol{\Gamma},\tau)$ versus $\tau/\beta$ and its Fourier transform counterpart $S_{zz}(\mathbf{q}=\boldsymbol{\Gamma},{\rm i}\omega_l)$ versus $\omega_l/J$, respectively, from DT-QMC with various $\Delta\tau J=0.01$$\sim$$0.08$ and CT-QMC. Insets in (a) and (b) plot $S_{zz}(\mathbf{q}=\boldsymbol{\Gamma},\tau=\beta/2)$ and $S_{zz}(\mathbf{q}=\boldsymbol{\Gamma},{\rm i}\omega_l=0)$ versus $\Delta\tau J$, respectively, and show the corresponding quadratic polynomial fits (black solid lines) within $\Delta\tau J\le 0.05$. (a)(b) Share the same legends. Panel (c) plots the results of $S_{zz}(\mathbf{q}=\boldsymbol{\Gamma},\omega)$ from DT-QMC with $\Delta\tau J=0.04,0.08$ and CT-QMC, obtained by SAC of the $S_{zz}(\mathbf{q}=\boldsymbol{\Gamma},\tau)$ data in panel (a). The simulations are performed at the QCP ($h_c/J=3.044334$) with $\beta J=L=24$.
}
\label{fig:Fig_9Dynamic}
\end{figure*}

A highly precise determination of the QCP location is essential for exploring the corresponding quantum critical properties. For the unfrustrated 2D TFIM, we perform a refined finite-size scaling analysis of the Binder ratio $R$ using both CT-QMC and DT-QMC. Through this analysis, we obtain a high-precision estimate of the FM-PM QCP location $h_c/J$ in CT-QMC, in excellent agreement with the prior best estimate reported in Ref.~\cite{Huang2020}, whereas the DT-QMC results exhibit clear Trotter errors. We further verify the CT-QMC result via the finite-temperature scaling behavior near the QCP, which yields a consistent estimate of $h_c/J$. These two independent analyses for extracting the QCP location are readily applicable to more complicated TFIM systems, including those with frustrating interactions and systems coupled to fermionic degrees of freedom. Overall, our results establish CT-QMC as a highly reliable approach for investigating quantum criticality in the TFIM.

%=================================================================
%_____________________________ New Subsection ____________________
%=================================================================
\subsection{Dynamical properties}
% \subsection{Imaginary-time dynamics and spectral properties}
\label{subsec:Dynamical}

In this subsection, we switch our focus to the dynamical properties of the TFIM, and examine both imaginary-time dynamics and spectral properties via Eqs.~(\ref{Eq:Szz_tau})--~(\ref{Eq:DynCrFOmega}) and SAC calculations~\cite{Sandvik1998,Sandvik2016,Sandvik2023}, using both CT-QMC and DT-QMC simulations.

In Fig.~\ref{fig:Fig_9Dynamic}, we show benchmark results of the imaginary-time spin-spin correlation $S_{zz}(\mathbf{q}=\boldsymbol{\Gamma},\tau)$, its imaginary-frequency counterpart $S_{zz}(\mathbf{q}=\boldsymbol{\Gamma},{\rm i}\omega_l)$, and the dynamical spin structure factor $S_{zz}(\mathbf{q}=\boldsymbol{\Gamma},\omega)$ for the TFIM at the QCP, obtained from CT-QMC and DT-QMC. The simulations are performed using $\beta J=L=24$. In DT-QMC simulations, a group of $\Delta\tau J$ values, ranging from $\Delta\tau J=0.01$ to $0.08$, is used. As illustrated in Fig.~\ref{fig:Fig_9Dynamic}(a), the raw data of $S_{zz}(\boldsymbol{\Gamma},\tau)$ from DT-QMC exhibit significant Trotter errors compared with the CT-QMC results. At $\tau=\beta/2$, such errors are particularly pronounced for larger values of $\Delta\tau J$ [see the inset of Fig.~\ref{fig:Fig_9Dynamic}(a)], where, for instance, the relative deviations with respect to CT-QMC (relative Trotter errors) reach $\sim$$890\%$, $\sim$$134\%$, and $\sim$$25\%$ for $\Delta\tau J=0.08$, $0.04$, and $0.02$, respectively. Remarkably, these Trotter errors are significantly larger than those found for the static observables discussed in Secs.~\ref{subsec:Basic} and~\ref{subsec:QCPtests}. Despite the significant deviations, the entire curve of $S_{zz}(\boldsymbol{\Gamma},\tau)$ versus $\tau/\beta$ from DT-QMC shows clear convergence towards the CT-QMC counterpart as $\Delta\tau J$ decreases. Moreover, the $S_{zz}(\boldsymbol{\Gamma},\tau=\beta/2)$ data from DT-QMC consistently extrapolate to the CT-QMC result, and their associated Trotter errors exhibit a quadratic scaling with $\Delta\tau J$. Accordingly, the quantity $S_{zz}(\boldsymbol{\Gamma},{\rm i}\omega_l)$ computed from $S_{zz}(\boldsymbol{\Gamma},\tau)$ via Eq.~(\ref{Eq:DynCrFOmega}) again shows substantial Trotter errors, especially at low frequencies (e.g., $l=0,1$), as illustrated in Fig.~\ref{fig:Fig_9Dynamic}(b). Specifically, at ${\rm i}\omega_l=0$ (with $l=0$), the relative Trotter errors read $\sim$$421\%$, $\sim$$71\%$, and $\sim$$14\%$ for $\Delta\tau J=0.08$, $0.04$, and $0.02$, respectively. The DT-QMC data of $S_{zz}(\boldsymbol{\Gamma},{\rm i}\omega_l=0)$ similarly display a quadratic dependence on $\Delta\tau J$ [see the inset of Fig.~\ref{fig:Fig_9Dynamic}(b)], and consistently approach the CT-QMC value. As for $S_{zz}(\mathbf{q}=\boldsymbol{\Gamma},\omega)$ plotted in Fig.~\ref{fig:Fig_9Dynamic}(c), we find that it features a low-frequency peak that corresponds to the critical fluctuations in the $L=24$ {\it finite-size} system. The Trotter errors in this spectral property from DT-QMC are also evident. While the $\Delta\tau J=0.08$ case shows no peak in the plotted range, the peak positions and the entire curves of $S_{zz}(\boldsymbol{\Gamma},\omega)$ clearly converge to the CT-QMC result from the lower-frequency side as $\Delta\tau J$ decreases. The deviation of this low-frequency peak position in DT-QMC results can be attributed to the distorted large-$\tau$ behavior induced by Trotter errors, since the low-frequency features of $S_{zz}(\boldsymbol{\Gamma},\omega)$ are dominated by the long-time behavior of $S_{zz}(\boldsymbol{\Gamma},\tau)$ at $\tau\sim \beta/2$. For instance, the $S_{zz}(\boldsymbol{\Gamma},\tau)$ curve is almost flat near $\tau=\beta/2$ for $\Delta\tau J=0.08$ [see Fig.~\ref{fig:Fig_9Dynamic}(a)], which renders the low-frequency peak position in $S_{zz}(\boldsymbol{\Gamma},\omega)$ very close to $\omega=0$. In contrast, for $\Delta\tau J=0.02$, $S_{zz}(\boldsymbol{\Gamma},\tau)$ exhibits a weakly decaying feature near $\tau=\beta/2$, rather similar to that in CT-QMC, which results in a low-frequency peak close to the CT-QMC counterpart.

\begin{figure}[t]
\includegraphics[width=1.00\columnwidth]{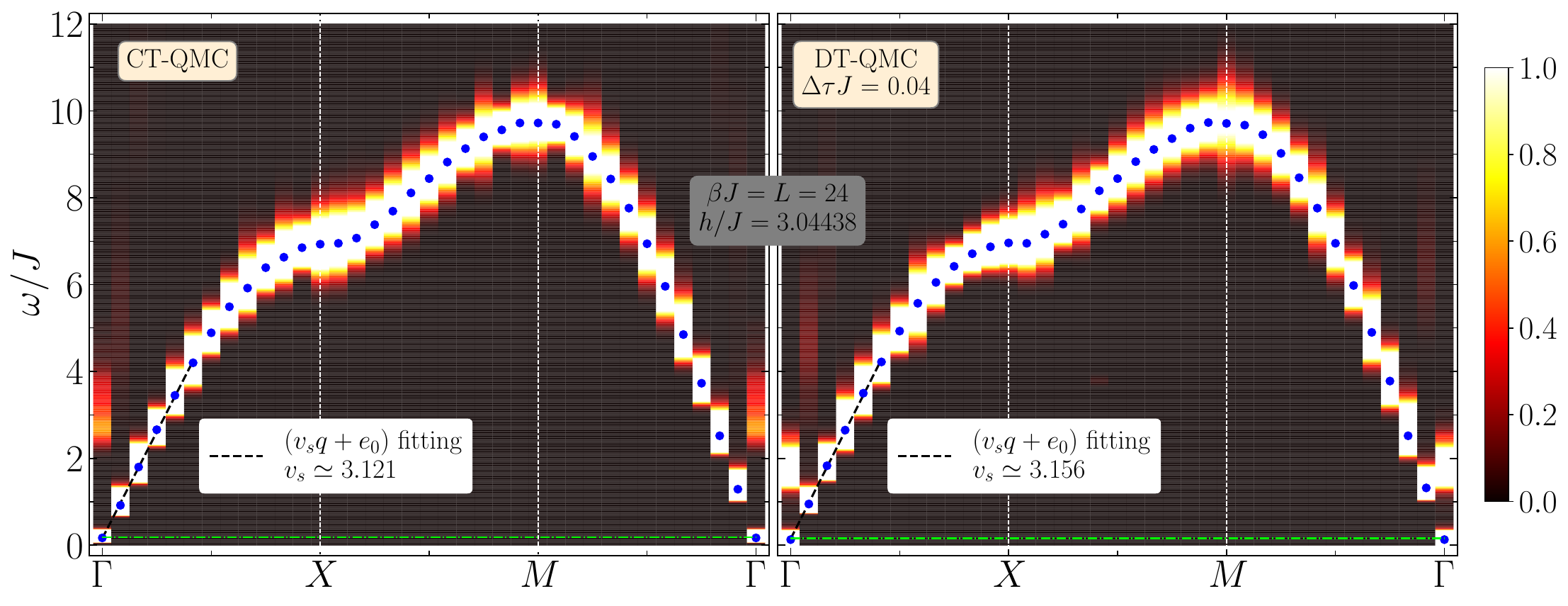}
\caption{
The dynamical structure factor $S_{zz}(\mathbf{q},\omega)$ for the TFIM obtained from (a) CT-QMC and (b) DT-QMC with $\Delta\tau J=0.04$, along the $\Gamma\to X\to M\to\Gamma$ path in the Brillouin zone, with $\mathbf{q}_{\Gamma}=(0,0)$, $\mathbf{q}_{X}=(\pi,0)$, and $\mathbf{q}_{M}=(\pi,\pi)$. Blue circles mark the peak positions of $S_{zz}(\mathbf{q},\omega)$ at each momentum. The dashed line is a linear fit to the peak positions around the $\boldsymbol{\Gamma}$ point, using the form $\omega(q)=v_s q+e_0$. The corresponding fitted results of $v_s$ are also included. The green horizontal dashed line in each panel indicates the peak position at $\mathbf{\Gamma}$, corresponding to the peak in Fig.~\ref{fig:Fig_9Dynamic}(c). The simulation parameters are the same as those in Fig.~\ref{fig:Fig_9Dynamic}.
}
\label{fig:Fig_10SpecTsDT}
\end{figure}

To provide an overview of the spin excitation spectrum, we further compute the dynamical spin structure factor $S_{zz}(\mathbf{q},\omega)$ along the high symmetry path $\Gamma\to X\to M\to\Gamma$ in the Brillouin zone. Results from both CT-QMC and DT-QMC (with $\Delta\tau J=0.04$) are presented in Fig.~\ref{fig:Fig_10SpecTsDT} for the TFIM at the QCP with $\beta J=L=24$. The overall spectral features from these two simulations are quite similar. {\it First}, the peak positions of $S_{zz}(\mathbf{q},\omega)$ indicate that the low-energy spin excitations of the system are primarily located in the vicinity of the $\boldsymbol{\Gamma}$ point, as expected from the critical FM fluctuations near the QCP. {\it Second}, the low-frequency peak of $S_{zz}(\mathbf{q},\omega)$ around the $\boldsymbol{\Gamma}$ point exhibits a clear linear dispersion, which we fit using $\omega(q)=v_sq + e_0$. This linear dependence is a manifestation of the dynamical critical exponent $z=1$ at the QCP~\cite{Sondhi1997,Sachdev2011,Rossini2021}, which implies the emergence of Lorentz invariance. The fit parameter $v_s$ is the critical velocity for the gapless critical mode (which is typically not universal). The slightly different values of $v_s$ from the fits, i.e., $v_s\simeq 3.121$ for CT-QMC and $v_s\simeq 3.156$ for DT-QMC, reflect the residual Trotter error in DT-QMC simulations. The nonzero intercept $e_0$ corresponds to the low-frequency peak position of $S_{zz}(\boldsymbol{\Gamma},\omega)$ [as shown in Fig.~\ref{fig:Fig_9Dynamic}(c)], and it should vanish in the TDL, revealing the gapless nature of the critical mode~\cite{Sachdev2011}. {\it Third}, the additional broad peak at higher energies in $S_{zz}(\boldsymbol{\Gamma},\omega)$, centered at $\omega/J\simeq 2.67$ in CT-QMC data and $\omega/J\simeq 1.69$ in DT-QMC data, originates from multi-particle excitations~\cite{Fauseweh2013,Qiaoyi2022}. The pronounced difference in the peak center between CT-QMC and DT-QMC can be explained by the distinct small-$\tau$ behavior of $S_{zz}(\mathbf{q}=\boldsymbol{\Gamma},\tau)$ [see Fig.~\ref{fig:Fig_9Dynamic}(a)], which governs the high-frequency features of the resulting $S_{zz}(\boldsymbol{\Gamma},\omega)$ obtained from SAC calculations. 

The comparison results in Figs.~\ref{fig:Fig_9Dynamic} and~\ref{fig:Fig_10SpecTsDT} highlight the impact of the Trotter errors on the dynamical properties of the TFIM in DT-QMC simulations. In particular, we observe that both the imaginary-time spin-spin correlation $S_{zz}(\mathbf{q},\tau)$ and its Matsubara-frequency counterpart $S_{zz}(\mathbf{q},{\rm i}\omega_l)$ (also known as the Ising spin susceptibility) exhibit significant Trotter errors, much larger than those in the static observables. Moreover, in fermion-Ising spin coupled systems~\cite{Berg2012,Xu2017,Liu2018,Liu2019A,Xu2019,Hong2024,Schattner2016,Lederer2017,Grossman2021,He2018,Liu2026}, the quantity $S_{zz}(\mathbf{q},{\rm i}\omega_l)$ is frequently used to extract the quantum critical properties (such as the critical exponents)~\cite{Schattner2016,Xu2017,Liu2018,Xu2019}. In these prior studies, this quantity was typically evaluated using the discrete-time determinant quantum Monte Carlo (DQMC) method, e.g., with $\Delta\tau J=0.05$ in Refs.~\cite{Schattner2016,Xu2017}. As indicated by our results in Fig.~\ref{fig:Fig_9Dynamic}(b), such a $\Delta\tau$ value can result in a large relative Trotter error in $S_{zz}(\mathbf{q},{\rm i}\omega_l=0)$, e.g., exceeding $71\%$ in the pure TFIM at $L=24$. This error is expected to further grow with increasing $L$, and thus may compromise the reliability of the extracted critical properties in those studies. Therefore, a Trotter-error-free method, like CT-QMC in this work, is highly demanded for accurately computing the dynamical properties and extracting the quantum critical properties in such coupled systems.

%=================================================================
%_____________________________ New Section ____________________
%=================================================================

\section{Applying CT-QMC method to the frustrated \texorpdfstring{$J_1$}{}-\texorpdfstring{$J_2$}{} TFIM}
\label{sec:FrustratedTFIM}

The benchmark results presented in Sec.~\ref{sec:NumResults} for the unfrustrated TFIM establish the CT-QMC method as a reliable and highly efficient tool for studying both static and dynamical properties. In this section, we extend the application of this method to the frustrated $J_1$-$J_2$ TFIM, where competing interactions introduce additional challenges for numerical simulations. Specifically, we focus on testing the configuration update schemes in the presence of frustration, and estimating the FM-PM QCP location in a representative frustrated $J_1$-$J_2$ TFIM. 

\begin{figure}[t]
\includegraphics[width=0.99\columnwidth]{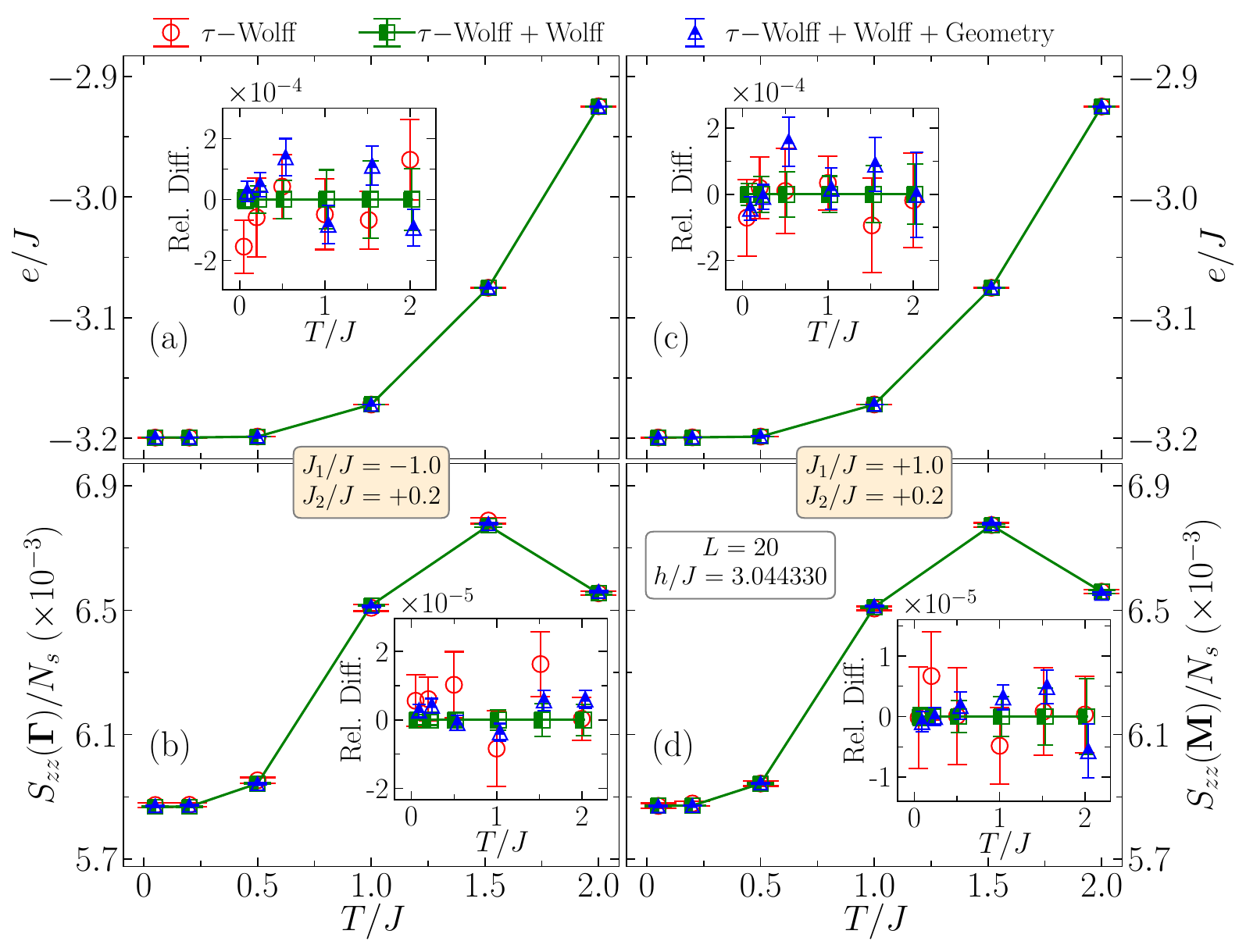}
\caption{
Testing the CT-QMC method in the frustrated $J_1$-$J_2$ TFIM~(\ref{Eq:TFIMmodel}) with (a)(b) $J_1/J=-1,J_2/J=+0.2$ and (c)(d) $J_1/J=+1,J_2/J=+0.2$. Three combinations of the update schemes are employed: $\tau$-Wolff, $\tau$-Wolff + Wolff, and $\tau$-Wolff + Wolff + geometric updates. Panels (a) and (c) plot the total energy density $e/J$ versus $T/J$, and (b)(d) show the static structure factors $S_{zz}(\boldsymbol{\Gamma})/N_s$ and $S_{zz}(\mathbf{M})/N_s$ [with $\mathbf{q}_{\Gamma}=(0,0)$ and $\mathbf{q}_{M}=(\pi,\pi)$], respectively. Insets display the differences in the data relative to the corresponding ($\tau$-Wolff + Wolff) results. The parameters are $L=20$ and $h/J=3.044330$.
}
\label{fig:Fig_11Frustred}
\end{figure}

We begin by examining the three update schemes of CT-QMC in two cases of the frustrated $J_1$-$J_2$ TFIM defined in Eq.~(\ref{Eq:TFIMmodel}), one with $(J_1/J=-1,J_2/J=+0.2)$ and the other with $(J_1/J=+1,J_2/J=+0.2)$, where $J=1$ sets the energy unit. We compare the CT-QMC results of fundamental observables obtained from three distinct combinations of the update schemes: (i) $\tau$-Wolff, (ii) $\tau$-Wolff + Wolff, and (iii) $\tau$-Wolff + Wolff + geometric updates. In Fig.~\ref{fig:Fig_11Frustred}, we show such comparison of the total energy density $e/J$ and normalized static structure factors $S_{zz}(\boldsymbol{\Gamma})/N_s$ and $S_{zz}(\mathbf{M})/N_s$ for both parameter sets of $(J_1,J_2)$. The structure factor $S_{zz}(\mathbf{q})$ at $\mathbf{q}=\boldsymbol{\Gamma}$ and $\mathbf{q}=\mathbf{M}$ [with $\mathbf{q}_{\Gamma}=(0,0)$ and $\mathbf{q}_{M}=(\pi,\pi)$] are computed via Eq.~(\ref{Eq:SpinStrucFact}). All three simulation setups produce consistent results within one or two error bars (see the insets) across a wide temperature range for both parameter sets, thereby validating our implementation of the CT-QMC method in the frustrated systems. Moreover, the statistical uncertainties in the observables from the combination (i) are generally larger compared to those from (ii) and (iii), which can be attributed to the significant reduction in autocorrelation by the Wolff and geometric cluster updates. In addition, we find that the $e/J$ results are almost identical for the two sets of $(J_1,J_2)$, and the $S_{zz}(\boldsymbol{\Gamma})/N_s$ results for the $J_1/J=-1$ case match those of $S_{zz}(\mathbf{M})/N_s$ in the $J_1/J=+1$ case. These agreements can be understood from a local transformation $\hat{\mathcal{U}}$ for the $\sigma_i^z$ operator, as $\hat{\mathcal{U}}^{\dagger}\sigma_i^z\hat{\mathcal{U}}=(-1)^{i_x+i_y}\sigma_i^z$ with $(-1)^{i_x+i_y}$ denoting the parity of the $i$-th lattice site. Through this transformation, the Hamiltonian of TFIM transforms as $\hat{\mathcal{U}}^{\dagger}\hat{H}(+J_1,J_2)\hat{\mathcal{U}}=\hat{H}(-J_1,J_2)$, thereby explicitly revealing the invariance of the total energy. Accordingly, the transformation 
yields the relation between the structure factors as $[S_{zz}(\boldsymbol{\Gamma})]_{(+J_1,J_2)}=[S_{zz}(\mathbf{M})]_{{(-J_1,J_2)}}$. These results perfectly explain our numerical observations. Note that, in actual CT-QMC simulations, the cluster growth along the spatial direction in the cluster updates follows different rules depending on the sign of $J_1$, i.e., through spatial bonds with equal spins for $J_1<0$ and with opposite spins for $J_1>0$. Therefore, the fact that these two completely independent simulations for the $(+J_1,J_2)$ and $(-J_1,J_2)$ cases produce consistent results, serves as another validation for our CT-QMC implementation. 

\begin{figure}[t]
\includegraphics[width=0.999\columnwidth]{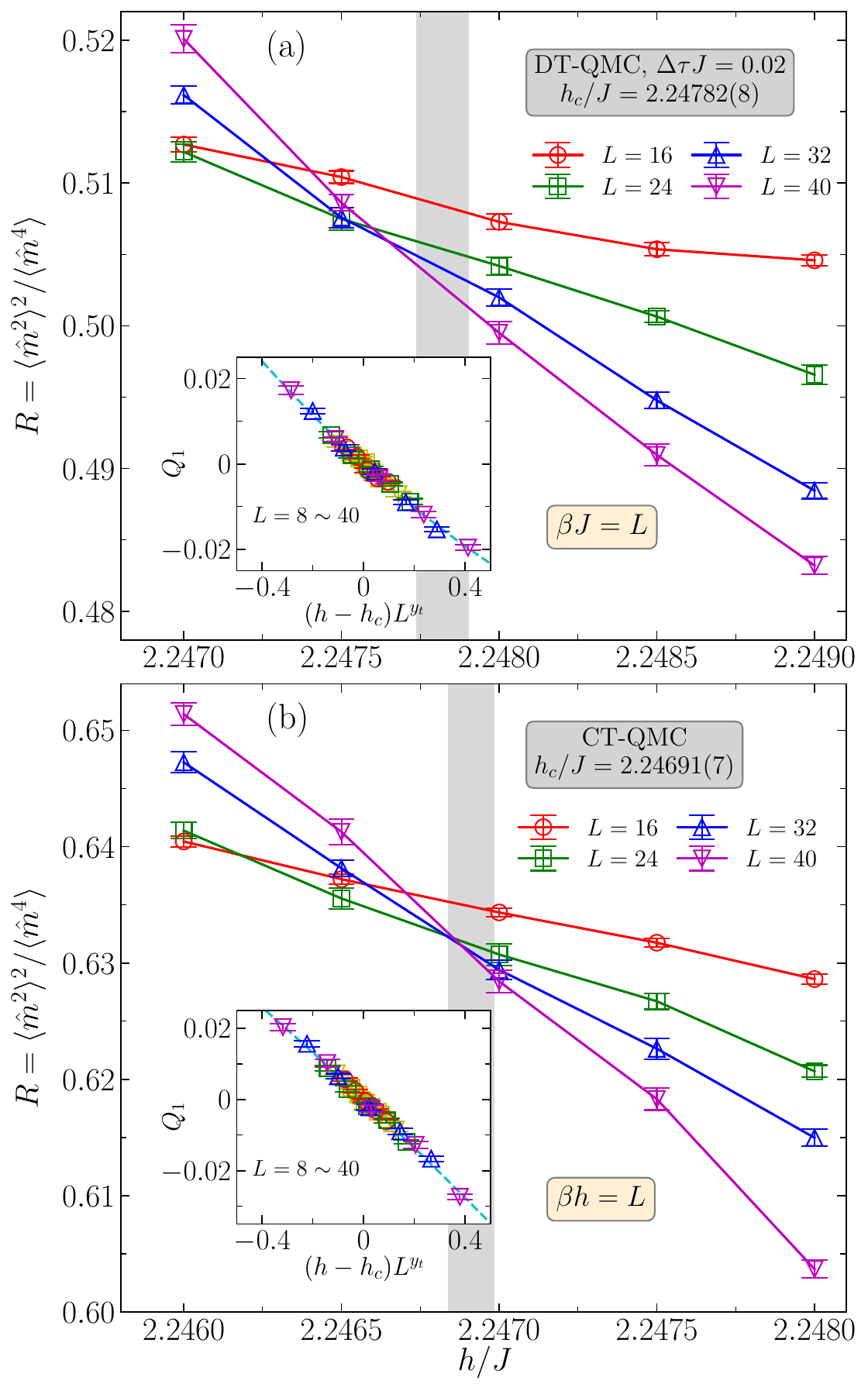}
\caption{
Determination of the FM-PM QCP in the frustrated $J_1$-$J_2$ TFIM~(\ref{Eq:TFIMmodel}) with $J_1/J=-1,J_2/J=+0.2$. Panels (a) and (b) show the Binder ratio $R=\langle \hat{m}^2\rangle^2/\langle \hat{m}^4\rangle$ as functions of $h/J$ near the QCP, obtained from DT-QMC with $\Delta\tau J=0.02$ and CT-QMC, respectively. The simulations are performed by setting $\beta J=L$ in DT-QMC and $\beta h=L$ in CT-QMC. Insets display the corresponding data collapse of $Q_1$ versus $(h-h_c)L^{y_t}$ [see Eqs.~(\ref{Eq:Binder_scaling}) and~(\ref{Eq:Q1_collapse})], yielding the results $h_c/J=2.24782(8)$ in (a) and $h_c/J=2.24691(7)$ in (b). Both $h_c/J$ values are shown as gray shading bands.
}
\label{fig:Fig_12FrustQCP}
\end{figure}

\begin{table}[t]
\centering
\caption{
Least-squares fitting results of the Binder ratio $R$ for the QCP in the 2D frustrated $J_1$-$J_2$ TFIM~(\ref{Eq:TFIMmodel}) with $J_1/J=-1.0,J_2/J=+0.2$ based on Eq.~(\ref{Eq:Binder_scaling}). Tables (a) and (b) show results of the fit parameters $(R_0,\{a_k\},b_1,b_2)$ and the QCP location $h_c/J$ for DT-QMC with $\Delta\tau J=0.02$ and CT-QMC, respectively. The results for the expansion orders $n=2$, $3$, and $4$ are included, which yield well converged values for $h_c/J$ in both cases. The $n=2$ results are used for the plots in the insets of Figs.~\ref{fig:Fig_12FrustQCP}(a) and~\ref{fig:Fig_12FrustQCP}(b).
}
\label{tab:frust_fit}
   \vspace{0.1cm}
   \setlength{\tabcolsep}{7pt}
   \begin{tabular}{@{}cccc@{}}
      \multicolumn{4}{c}{(a) DT-QMC with $\Delta\tau J=0.02$} \\[0.01cm]
      \toprule
      \begin{tabular}[c]{@{}c@{}}Expansion\\ order\ $n$\end{tabular}
            & \multicolumn{1}{c}{2}
            & \multicolumn{1}{c}{3}
            & \multicolumn{1}{c}{4}                              \\
      \midrule
      $R_0$ & $\phantom{-}0.499(2)$ & $\phantom{-}0.499(2)$ & $\phantom{-}0.500(2)$ \\
      $a_1$ & $-0.054(1)$ & $-0.053(2)$ & $-0.052(2)$ \\
      $a_2$ & $\phantom{-}0.015(6)$ & $\phantom{-}0.02(1)$ & $\phantom{-}0.01(1)$ \\
      $a_3$ &                        & $-0.02(2)$ & $-0.08(5)$ \\
      $a_4$ &                        &             & $\phantom{-}0.2(1)$ \\
      $b_1$ & $\phantom{-}0.08(3)$ & $\phantom{-}0.08(2)$ & $\phantom{-}0.06(2)$ \\
      $b_2$ & $\phantom{-}0.5(2)$ & $\phantom{-}0.5(1)$ & $\phantom{-}0.6(1)$ \\
      $h_c/J$ & $\phantom{-}2.24782(8)$ & $\phantom{-}2.24781(8)$ & $\phantom{-}2.24777(8)$ \\
      \bottomrule
      \addlinespace[0.2cm]
      \multicolumn{4}{c}{(b) CT-QMC} \\[0.01cm]
      \toprule
      \begin{tabular}[c]{@{}c@{}}Expansion\\ order\ $n$\end{tabular}
            & \multicolumn{1}{c}{2}
            & \multicolumn{1}{c}{3}
            & \multicolumn{1}{c}{4}                              \\
      \midrule
      $R_0$ & $\phantom{-}0.629(2)$ & $\phantom{-}0.628(2)$ & $\phantom{-}0.626(2)$ \\
      $a_1$ & $-0.067(1)$ & $-0.066(1)$ & $-0.067(2)$ \\
      $a_2$ & $-0.006(7)$ & $-0.002(8)$ & $\phantom{-}0.039(15)$ \\
      $a_3$ &                        & $-0.02(2)$ & $\phantom{-}0.01(3)$ \\
      $a_4$ &                        &             & $-0.4(1)$ \\
      $b_1$ & $\phantom{-}0.05(3)$ & $\phantom{-}0.05(3)$ & $\phantom{-}0.07(2)$ \\
      $b_2$ & $\phantom{-}0.4(2)$ & $\phantom{-}0.4(1)$ & $\phantom{-}0.3(1)$ \\
      $h_c/J$ & $\phantom{-}2.24691(7)$ & $\phantom{-}2.24691(7)$ & $\phantom{-}2.24694(6)$ \\
      \bottomrule
   \end{tabular}
\end{table}

We then choose the parameter set $(J_1/J=-1,J_2/J=+0.2)$, and apply the CT-QMC method to determine the FM-PM QCP location in this frustrated $J_1$-$J_2$ TFIM. To cross-check the results, we also perform DT-QMC simulations using $\Delta\tau J=0.02$ for the same parameter set. Similar to the unfrustrated case, we set $\beta J=L$ for DT-QMC and $\beta h=L$ for CT-QMC in the simulations to approach the thermodynamic and zero-temperature limits simultaneously. We adopt the same procedure as described in Sec.~\ref{subsec:QCPtests} to extract the critical field $h_c$, using the numerical results of the Binder ratio $R$. In Figs.~\ref{fig:Fig_12FrustQCP}(a) and~\ref{fig:Fig_12FrustQCP}(b), we show the finite-size results of $R$ versus $h/J$ around the QCP obtained from DT-QMC and CT-QMC, respectively. Both sets of data exhibit crossing points near the corresponding QCP location, and show an almost linear dependence on $h/J$ within the narrow critical window. We then carry out least-squares fits to these data for $L=8\sim 40$ based on Eq.~(\ref{Eq:Binder_scaling}) to extract $h_c/J$ and the other fit parameters. These fits yield $h_c/J=2.24782(8)$ for DT-QMC and $h_c/J=2.24691(7)$ for CT-QMC, with the small discrepancy reflecting the Trotter error in DT-QMC simulations. This is consistent with the expectation that these $h_c/J$ values are smaller than that obtained for the unfrustrated NN FM-type TFIM in Sec.~\ref{subsec:QCPtests}, as the AFM-type $J_2$ interaction introduces frustration and thus suppresses the FM order. Using the fitted parameters, we plot the data collapse of $Q_1$ versus $(h-h_c)L^{y_t}$ [see Eq.~(\ref{Eq:Q1_collapse}), with $n=2$ used in Eq.~(\ref{Eq:Binder_scaling})] in the insets of Fig.~\ref{fig:Fig_12FrustQCP}. 

To further check the reliability of the $h_c/J$ results obtained above, we repeat the fitting procedure by varying the expansion order $n$ in Eq.~\eqref{Eq:Binder_scaling} and examining the stability of the fitted parameters. In Table~\ref{tab:frust_fit}, we present the fitting results for $n=2,3,4$ for the same frustrated TFIM as in Fig.~\ref{fig:Fig_12FrustQCP}. For both sets of data, the extracted $h_c/J$ values vary only in the last decimal digit and are fully consistent within the error bars. This reveals that the fits are robust and the QCP location is reliably determined. Other relevant fit parameters ($R_0,a_1,a_2,b_1,b_2$) also show clear convergence with respect to $n$. These fits confirm that quadratic polynomials in $h/J$ [with $n=2$ in Eq.~\eqref{Eq:Binder_scaling}] already provide a good description of the data, which is consistent with the behavior of $R$ in the plotted range. Therefore, as in the unfrustrated case, the nonvanishing coefficients $a_3$ and $a_4$ in the fits for $n=3,4$ are merely artifacts of the narrow fitting windows, where higher-order terms are poorly constrained. Consistently, including these higher-order terms has a negligible effect on the extracted $h_c/J$ in both DT-QMC and CT-QMC calculations. 

Based on the numerical results in Figs.~\ref{fig:Fig_11Frustred} and~\ref{fig:Fig_12FrustQCP} and Table~\ref{tab:frust_fit}, we conclude that our CT-QMC method remains efficient and reliable for the frustrated $J_1$-$J_2$ TFIM. For a representative parameter set $(J_1/J=-1,J_2/J=+0.2)$, we determine its high-precision FM-PM QCP location to be $h_c/J=2.24691(7)$. Crucially, this QCP determination extends beyond the scope of previous state-of-the-art simulations for the TFIM, such as the worm-type QMC algorithm~\cite{Huang2020}, which primarily focused on unfrustrated systems. Given the high precision and reliability demonstrated, our accurate $h_c/J$ result for the frustrated $J_1$-$J_2$ TFIM provides a valuable benchmark for future numerical and theoretical studies. This successful application also serves as a solid demonstration that our CT-QMC framework, equipped with the cluster updates, is readily applicable to a broader class of frustrated TFIMs, such as the AFM-type TFIM on the triangular lattice~\cite{Isakov2003,Wang2017}.

%&&&&&&&&&&&&&&&&&&&&&&&&&&&&&&&&&&&&&&&&&&&&&&&&&&&&&&&&&&&&&&&&&&&&&&&&&&
%____________________________ New Section _________________________________
%&&&&&&&&&&&&&&&&&&&&&&&&&&&&&&&&&&&&&&&&&&&&&&&&&&&&&&&&&&&&&&&&&&&&&&&&&&
\section{Summary and discussion}
\label{sec:Summary}

In summary, we have revisited and systematically developed the CT-QMC algorithm for the TFIM based on the integer-based segment representation and the bond-accumulation sampling procedure. Alongside the existing Wolff cluster update, we have proposed two complementary update schemes in CT-QMC, the $\tau$-Wolff update and geometric cluster update, to further enhance the capability and efficiency of the method. We have then performed comprehensive benchmarks of the improved CT-QMC method against the conventional DT-QMC method on the simple 2D TFIM, covering fundamental static observables, quantum criticality, and dynamical properties. Specifically, we observe pronounced Trotter errors in the dynamical properties from DT-QMC simulations. These benchmark results establish that CT-QMC correctly recovers the continuous-time limit and serves as a highly efficient and reliable approach for the TFIM. We have further applied the improved CT-QMC method to the frustrated $J_1$-$J_2$ TFIM, and have accurately determined its FM-PM QCP location, which provides valuable benchmarks for future studies.

The developments presented in this work have important implications on several promising directions for future research. {\it First}, our improved CT-QMC method is readily applicable to a wide range of frustrated TFIMs, which allows for investigating more complicated quantum criticalities~\cite{Wang2017} in a Trotter-error-free manner. {\it Second}, our CT-QMC method can be further generalized to consider the longitudinal magnetic field. The $\tau$-Wolff update can be applied directly, with the acceptance probability in Eq.~(\ref{Eq:TauWolff}) modified to include the longitudinal-field term. 
The Wolff cluster update requires modification to incorporate a ``ghost transformation''~\cite{Jaron2018} and thereby to ensure ideal acceptance of the update. By contrast, the pair of clusters with opposite spins in the geometric cluster update inherently guarantees that the update remains always accepted in the presence of the longitudinal field. {\it Third}, the CT-QMC framework is well-suited for simulating coupled fermion-Ising spin systems~\cite{Berg2012,Xu2017,Liu2018,Liu2019A,Xu2019,Hong2024,Schattner2016,Lederer2017,Grossman2021,He2018,Liu2026}, which can be taken as effective models for exotic quantum criticalities. Hence, extending the current CT-QMC method to such fermion-boson coupled systems, potentially combined with DQMC for the fermionic sector, will be highly desirable. We leave these open possibilities to future work.

\begin{acknowledgments}
The authors thank Youjin Deng and Zhijie Fan for the inspiring discussions. This work was supported by the National Natural Science Foundation of China (under Grants No. 12674308 and No. 12247103), the Quantum Science and Technology-National Science and Technology Major Project (under Grant No. 2021ZD0301900), and the Youth Innovation Team of Shaanxi Universities.
\end{acknowledgments}

\section*{Data Availability}
The data that support the findings of this article are not publicly available. The data are available from the authors upon reasonable request.

\appendix
%=================================================================
%____________________________ Appendix A _________________________
%=================================================================
\section{Comparison between asymmetric and symmetric Trotter-Suzuki decompositions}
\label{App:Trotter}

In Sec.~\ref{subsec:DT-QMC} of the main text, we mention that the overall Trotter error of the computed physical observables in DT-QMC simulations for the TFIM scales as $(\Delta\tau)^2$, even with the asymmetric (second-order) Trotter-Suzuki (TS) decomposition. This error is of the same order as that of the symmetric (third-order) TS decomposition. In this appendix, we present a detailed proof for this conclusion.

We rewrite the Hamiltonian in Eq.~(\ref{Eq:TFIMmodel}) as $\hat{H}=\hat{H}_0+\hat{H}_1$, where $\hat{H}_{0}$ and $\hat{H}_{1}$ represent the spin-interaction and transverse-field terms, respectively. The asymmetric TS decomposition is given by 
\begin{equation}\begin{aligned}
\label{eq:AppATrotter2}
e^{-\Delta\tau\hat{H}}=e^{-\Delta\tau\hat{H}_0}e^{-\Delta\tau\hat{H}_1}+\mathcal{O}[(\Delta\tau)^2],
\end{aligned}\end{equation}
and the symmetric TS decomposition reads
\begin{equation}\begin{aligned}
\label{eq:AppATrotter3}
e^{-\Delta\tau\hat{H}}=e^{-\Delta\tau\hat{H}_0/2}e^{-\Delta\tau\hat{H}_1}e^{-\Delta\tau\hat{H}_0/2}+\mathcal{O}[(\Delta\tau)^3].
\end{aligned}\end{equation}
In principle, at fixed $\beta$ and $N_s$, the single-step errors in these decompositions [i.e., $(\Delta\tau)^2$ and $(\Delta\tau)^3$] accumulate over $M=\beta/\Delta\tau$ imaginary-time slices, and evolve into an overall Trotter error of $\mathcal{O}(\Delta\tau)$ for the asymmetric decomposition and $\mathcal{O}[(\Delta\tau)^2]$ for the symmetric one. In the following, we show that for the TFIM, the actual overall Trotter errors are in fact $\mathcal{O}[(\Delta\tau)^2]$ for both TS decompositions. 

For convenience, we define $\hat{P}=e^{-\Delta\tau\hat H_0/2}$, and introduce the single-step propagator for the asymmetric TS decomposition as $\hat{U}_{\rm A} = e^{-\Delta\tau\hat{H}_0}e^{-\Delta\tau\hat{H}_1}$ [see Eq.~(\ref{eq:AppATrotter2})]. Then the propagator for the symmetric TS decomposition reads $\hat{U}_{\rm S} = e^{-\Delta\tau\hat{H}_0/2}e^{-\Delta\tau\hat{H}_1}e^{-\Delta\tau\hat{H}_0/2}=\hat{P}^{-1}\hat{U}_{\rm A}\hat{P}$, which also means $\hat{U}_{\rm A}=\hat{P}\hat{U}_{\rm S}\hat{P}^{-1}$. Accordingly, we can obtain the following relation
\begin{equation}\begin{aligned}
\label{Eq:A3}
(\hat{U}_{\rm A})^M 
= (\hat{P}\hat{U}_{\rm S}\hat{P}^{-1})^M
= \hat{P}(\hat{U}_{\rm S})^M\hat{P}^{-1}.
\end{aligned}\end{equation}
The partition function $Z={\rm Tr}(e^{-\beta\hat{H}})$ under the asymmetric and symmetric TS decompositions, denoted $Z_{\rm A}$ and $Z_{\rm S}$, respectively, are then related as
\begin{equation}\begin{aligned}
\label{Eq:A4}
Z_{\rm A} 
&= {\rm Tr}[(\hat{U}_{\rm A})^M] = {\rm Tr}[\hat{P}(\hat{U}_{\rm S})^M\hat{P}^{-1}] \\
&= {\rm Tr}[(\hat{U}_{\rm S})^M] = Z_{\rm S},
\end{aligned}\end{equation}
which means that the two decompositions actually produce the same partition function.

\begin{figure}[t]
\includegraphics[width=0.99\columnwidth]{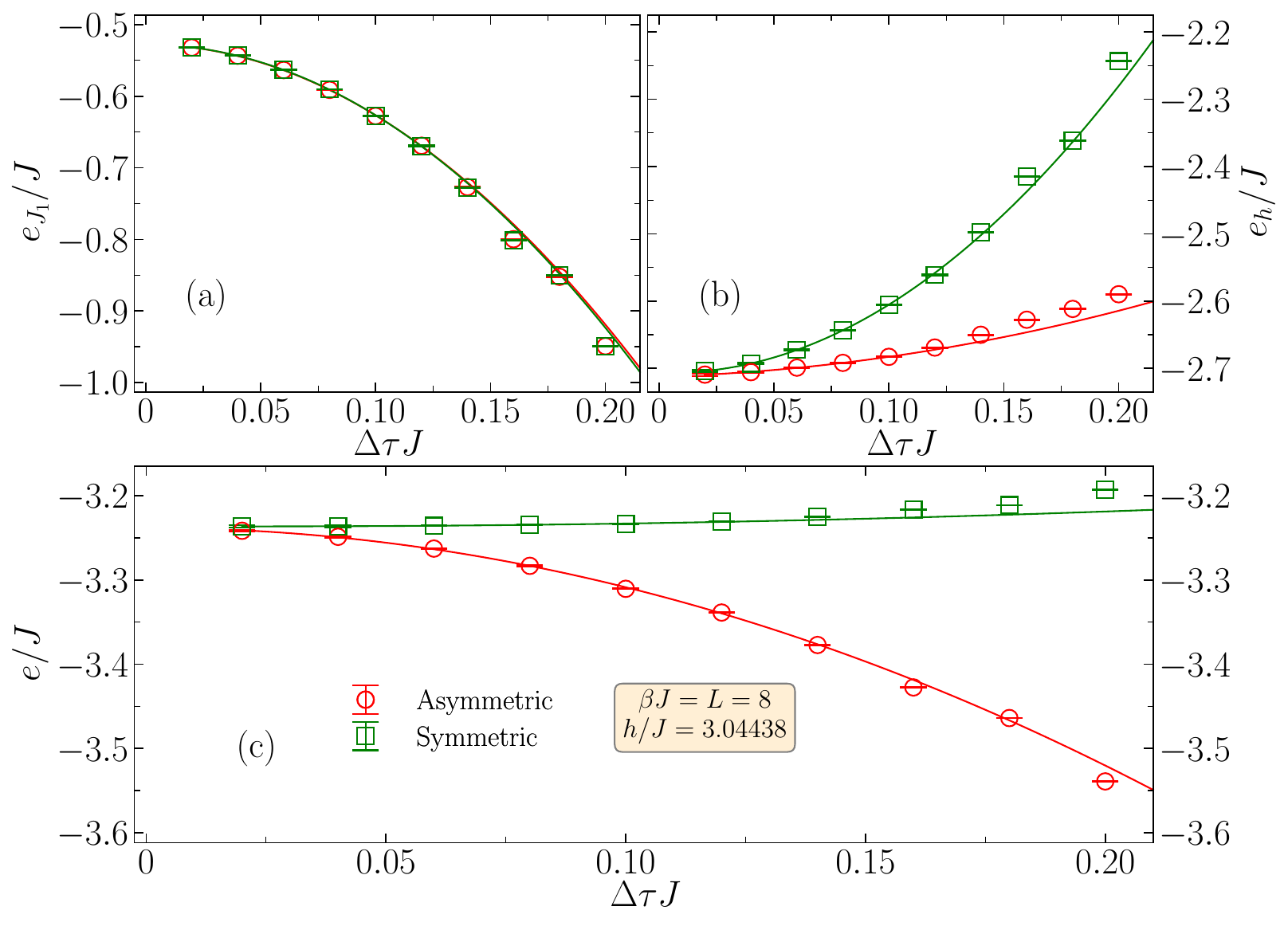}
\caption{Comparison of the $\Delta\tau J$ dependence of the energy densities (a) $e_{J_1}/J$, (b) $e_h/J$, and (c) $e/J$ obtained from the asymmetric and symmetric TS decompositions in DT-QMC, for the NN FM-type TFIM (with $J_1/J=-1$). Solid lines are least-squares fits using purely quadratic polynomials in $\Delta\tau J$ to the data within $\Delta\tau J\le 0.10$. The parameters are $\beta J=L=8$ and $h/J=3.04438$. }
\label{Fig:A1_E1EhAsySym}
\end{figure}

We then proceed by examining the ensemble average of an observable $\hat{O}$ under the two decompositions. For the symmetric TS decomposition, the average is given by
\begin{equation}\begin{aligned}
\label{Eq:ObsSym}
\langle\hat{O}\rangle_{\rm S} = \frac{{\rm Tr}[\hat{O} (\hat{U}_{\rm S})^M]}{Z_{\rm S}},
\end{aligned}\end{equation}
which is evaluated in the asymmetric TS decomposition as [using Eqs.~(\ref{Eq:A3}) and~(\ref{Eq:A4})]
\begin{equation}\begin{aligned}
\label{Eq:ObsAsym}
\langle\hat{O}\rangle_{\rm A} 
&= \frac{{\rm Tr}[\hat{O}(\hat{U}_{\rm A})^M]}{Z_{\rm A}}
 = \frac{{\rm Tr}[\hat{O}\hat{P}(\hat{U}_{\rm S})^M\hat{P}^{-1}]}{Z_{\rm S}} \\
&= \frac{{\rm Tr}[(\hat{P}^{-1}\hat{O}\hat{P})(\hat{U}_{\rm S})^M]}{Z_{\rm S}} \\
&= \langle \hat{P}^{-1}\hat{O}\hat{P} \rangle_{\rm S}.
\end{aligned}\end{equation}
The operator product $(\hat{P}^{-1}\hat{O}\hat{P})$ can be computed using Taylor expansion for $\hat{P}=e^{-\Delta\tau\hat H_0/2}$, which yields 
\begin{equation}\begin{aligned}
\label{Eq:PInvOP}
\hat{P}^{-1}\hat{O}\hat{P}
&= \hat{O} + \frac{\Delta\tau}{2}[\hat{H_0},\hat{O}] + \frac{(\Delta\tau)^2}{8} [\hat{H_0},[\hat{H_0},\hat{O}]] \\
&\hspace{2.8cm}+\mathcal O[(\Delta\tau)^3].
\end{aligned}\end{equation}
Then combining Eq.~\eqref{Eq:ObsAsym} with Eq.~\eqref{Eq:PInvOP}, we have
\begin{equation}\begin{aligned}
\label{Eq:AsymOandSymO}
\langle\hat{O}\rangle_{\rm A} 
&= \langle\hat{O}\rangle_{\rm S}
 + \frac{\Delta\tau}{2}\big\langle[\hat{H_0},\hat{O}]\big\rangle_{\rm S} \\
&\hspace{0.5cm}+ \frac{(\Delta\tau)^2}{8}\big\langle[\hat{H_0},[\hat{H_0},\hat{O}]]\big\rangle_{\rm S} + \mathcal O[(\Delta\tau)^3].
\end{aligned}\end{equation}
For the simple case of $[\hat{H_0},\hat{O}]=0$ meaning that $\hat{O}$ commutes with $\hat{H_0}$, we have $\langle\hat{O}\rangle_{\rm A}=\langle\hat{O}\rangle_{\rm S}$, revealing that the asymmetric and symmetric expectation values are identical. In our simulations, the longitudinal magnetization $\hat{m}=N_s^{-1}\sum_{i}\hat{\sigma}_i^z$ and the spin-spin correlation $\hat{\sigma}_i^z\hat{\sigma}_j^z$ both commute with $\hat{H_0}$, and thus their measured results in DT-QMC using asymmetric and symmetric TS decompositions should coincide. This is confirmed by our numerical results, as shown in Fig.~\ref{Fig:A1_E1EhAsySym}(a) for energy density of the $\hat{H}_0$ term in the TFIM, denoted as $e_{J_1}=\langle\hat{H}_0\rangle/N_s$. For the case of $[\hat{H_0},\hat{O}]\ne0$, we can prove that, if all three operators $\hat{H}_0$, $\hat{O}$, and $\hat{U}_{\rm S}$ can be represented by real matrices under the same basis, the linear term of $\Delta\tau$ in Eq.~(\ref{Eq:AsymOandSymO}) also vanishes. This is true in the $\{\sigma_i^z\}$ basis adopted in our DT-QMC simulations. Here we introduce $\hat{Q}=[\hat{H_0},\hat{O}]$ for brevity, which is also a real matrix under the $\{\sigma_i^z\}$ basis. The observable $\hat{O}$ is a Hermitian operator, i.e., $\hat{O}=\hat{O}^{\dagger}$. Thus, we have the following relation 
\begin{equation}\begin{aligned}
\label{Eq:QOpetator}
\hat{Q}^{\dagger}=(\hat{H_0}\hat{O}-\hat{O}\hat{H_0})^{\dagger}=\hat{O}\hat{H_0}-\hat{H_0}\hat{O}=-\hat{Q}.
\end{aligned}\end{equation}
Then we denote the representation matrices for $\hat{H_0}$, $\hat{Q}$, and $\hat{U}_{\rm S}$ under the $\{\sigma_i^z\}$ basis as $\mathbf{H}_0$, $\mathbf{Q}$, and $\mathbf{U}_{\rm S}$, respectively. According to Eq.~\eqref{Eq:QOpetator}, we have $\mathbf{Q}^{\mathsf{T}}=-\mathbf{Q}$, where the superscript $\mathsf{T}$ denotes the matrix transpose. Hence, $\mathbf{Q}$ is a real antisymmetric matrix. Similarly, we have $\hat{U}_{\rm S}=(\hat{U}_{\rm S})^{\dagger}$, implying that $\mathbf{U}_{\rm S}^{\mathsf{T}}=\mathbf{U}_{\rm S}$ as a real symmetric matrix. Based on these relations, we can now analyze the symmetric average in the linear term in Eq.~(\ref{Eq:AsymOandSymO}) as
\begin{equation}\begin{aligned}
\label{Eq:SymQ}
\big\langle[\hat{H_0},\hat{O}]\big\rangle_{\rm S}
= \big\langle\hat{Q}\big\rangle_{\rm S}
= \frac{{\rm Tr}[\hat{Q}(\hat{U}_{\rm S})^M]}{Z_{\rm S}}.
\end{aligned}\end{equation}
The representation matrix for $(\hat{Q}(\hat{U}_{\rm S})^M)$ should also be real as $\mathbf{Q}(\mathbf{U}_{\rm S})^M$. Then using the property of the trace, ${\rm Tr}(\mathbf{X})={\rm Tr}(\mathbf{X}^\mathsf{T})$, for a matrix $\mathbf{X}$, we can reach 
\begin{equation}\begin{aligned}
\hspace{-0.2cm}
{\rm Tr}[\mathbf{Q}(\mathbf{U}_{\rm S})^M] 
&= {\rm Tr}\{[\mathbf{Q}(\mathbf{U}_{\rm S})^M]^\mathsf{T}\}
 = {\rm Tr}[(\mathbf{U}_{\rm S})^M\mathbf{Q}^\mathsf{T}] \\
&= {\rm Tr}[-(\mathbf{U}_{\rm S})^M\mathbf{Q}]
 = -{\rm Tr}[\mathbf{Q}(\mathbf{U}_{\rm S})^M].
\end{aligned}\end{equation}
This explicitly means ${\rm Tr}[\mathbf{Q}(\mathbf{U}_{\rm S})^M]=0$, which indicates ${\rm Tr}[\hat{Q}(\hat{U}_{\rm S})^M]=0$ and thus $\langle[\hat{H_0},\hat{O}]\rangle_{\rm S}=0$ in Eq.~(\ref{Eq:SymQ}). Therefore, the linear term of $\Delta\tau$ in Eq.~(\ref{Eq:AsymOandSymO}) vanishes under the $\{\sigma_i^z\}$ basis. Consequently, $\langle\hat{O}\rangle_{\rm A}$ differs from $\langle\hat{O}\rangle_{\rm S}$ only starting from the second order in $\Delta\tau$ as
\begin{equation}\begin{aligned}
\label{Eq:AsymOandSymONew}
\langle\hat{O}\rangle_{\rm A}
= \langle\hat{O}\rangle_{\rm S} + \frac{(\Delta\tau)^2}{8}\big\langle[\hat{H_0},[\hat{H_0},\hat{O}]]\big\rangle_{\rm S} + \mathcal O[(\Delta\tau)^3].
\end{aligned}\end{equation}
In our DT-QMC simulations, this new relation holds for any observable $\hat{O}$ that can be represented as a real symmetric matrix under the $\{\sigma_i^z\}$ basis. Notable examples that belong to this case include $\hat{O}=\sum_i\hat{\sigma}_i^x$, $\hat{O}=\hat{H}_1$, and $\hat{O}=\hat{H}$. In addition, we can explicitly prove that the symmetric measurement $\langle\hat{O}\rangle_{\rm S}$ features an overall Trotter error of $\mathcal O[(\Delta\tau)^2]$. Using $(\hat{U}_{\rm S})^M=e^{-\beta\hat{H}}+\mathcal O[(\Delta\tau)^2]$ and $Z_{\rm S}={\rm Tr}[(\hat{U}_{\rm S})^M]={\rm Tr}(e^{-\beta\hat{H}})+\mathcal O[(\Delta\tau)^2]$, we obtain
\begin{equation}\begin{aligned}
\label{Eq:SymOExpect}
\langle\hat{O}\rangle_{\rm S}
&= \frac{{\rm Tr}[\hat{O}(\hat{U}_{\rm S})^M]}{Z_{\rm S}}
 = \frac{{\rm Tr}(\hat{O}e^{-\beta\hat{H}}) + \mathcal{O}[(\Delta\tau)^2]}{Z + \mathcal{O}[(\Delta\tau)^2]} \\
&= \langle\hat{O}\rangle + \mathcal{O}[(\Delta\tau)^2],
\end{aligned}\end{equation}
where $\langle\hat{O}\rangle=Z^{-1}{\rm Tr}(\hat{O}e^{-\beta\hat{H}})$ represents the exact thermal expectation value of $\hat{O}$, with $Z={\rm Tr}(e^{-\beta\hat{H}})$ being the exact partition function. Thus, combining Eq.~(\ref{Eq:AsymOandSymONew}) with Eq.~(\ref{Eq:SymOExpect}), we obtain $\langle\hat{O}\rangle_{\rm A} = \langle\hat{O}\rangle + \mathcal O[(\Delta\tau)^2]$ as the final result, which confirms that the asymmetric measurement $\langle\hat{O}\rangle_{\rm A}$ also has an overall Trotter error of $\mathcal O[(\Delta\tau)^2]$. 

We further verify the above analysis by examining the $\Delta\tau J$ dependence of the energy densities obtained with both asymmetric and symmetric TS decompositions in DT-QMC simulations. In Fig.~\ref{Fig:A1_E1EhAsySym}, we plot the energy densities for $\hat{H}_0$, $\hat{H}_1$, and the total Hamiltonian $\hat{H}$, denoted as $e_{J_1}/J$, $e_h/J$, and $e/J$, respectively, as functions of $\Delta\tau J$, for the NN FM-type TFIM (with $J_1/J=-1$). For $e_{J_1}/J$, we observe that the results from the two decompositions coincide within error bars, which is consistent with $\langle\hat{O}\rangle_{\rm A}=\langle\hat{O}\rangle_{\rm S}$ for the case of $[\hat{H_0},\hat{O}]=0$. For $e_h/J$ and $e/J$, the results from the two decompositions show noticeable differences, which reflects the difference between $\langle\hat{O}\rangle_{\rm A}$ and $\langle\hat{O}\rangle_{\rm S}$ in Eq.~(\ref{Eq:AsymOandSymONew}). More importantly, we confirm that the numerical results of all three observables in the small-$\Delta\tau$ region (with $\Delta\tau J\le 0.10$) are well described by purely quadratic functions of $\Delta\tau J$ (the solid lines in Fig.~\ref{Fig:A1_E1EhAsySym}), namely $y=a + b(\Delta\tau J)^2$, which is consistent with the expected $\mathcal{O}[(\Delta\tau)^2]$ Trotter error. For $e_h/J$ [see Fig.~\ref{Fig:A1_E1EhAsySym}(b)], we find that the asymmetric decomposition consistently exhibits smaller Trotter errors than the symmetric decomposition. We also note that $e_{J_1}/J$ and $e_h/J$ [see Figs.~\ref{Fig:A1_E1EhAsySym}(a) and~\ref{Fig:A1_E1EhAsySym}(b)] show Trotter errors of opposite signs, i.e., negative in the former and positive in the latter case. This leads to a cancellation of Trotter errors in the total energy density $e/J$, and might render its overall Trotter error insensitive to the system size, which is indeed observed in Fig.~\ref{fig:Fig_6StaDtCTtanh}(a).

%=================================================================
%____________________________ Appendix E _________________________
%=================================================================
\section{Configuration storage and local segment reconnections in the CT-QMC method}
\label{App:segment_storage}

In the main text, we introduce the segment representation for the Ising spin configuration in CT-QMC in Sec.~\ref{subsec:CTReps}, and further discuss the changes in the configuration upon an accepted update (e.g., $\tau$-Wolff, Wolff or geometric cluster update) in Sec.~\ref{subsec:Imple_details}. In this appendix, we present additional details on the configuration storage and local segment reconnections during the updates.

\subsection{Segment labels and configuration records}

We use the concepts of segments and cuts in Sec.~\ref{subsec:continuous_limit}. Let $N_i$ be the number of segments on the worldline of the $i$-th lattice site (the $i$-th worldline), and $N_{\mathrm{seg}}=\sum_iN_i$ be the total number of segments in a configuration. Each segment has a unique integer label $\kappa$, which identifies it in the data structure, and an index $a$, which gives its current position in the segment list. All segment records are accessed by label rather than by index.

In Fig.~\ref{Fig:segment_lookup}(a), the top and bottom pieces labeled $\kappa_1$ are connected through the periodic boundary and form one segment. A worldline without cuts consists of a single segment of length $\beta$, so $N_i=\max(1,N_{\mathrm{cut},i})$, where $N_{\mathrm{cut},i}$ is the number of cuts on the $i$-th worldline and it is always even (see Secs.~\ref{subsec:continuous_limit} and~\ref{subsec:PhyObs}).

The configuration is stored in 13 integer arrays, whose sizes are given inside the parentheses. Here $N_{\mathrm{part}}$ is the number of imaginary-time partitions, which we adopt to facilitate the search of the segment containing a given imaginary-time coordinate. Each partition has the same length $K$ (in units of $\delta_\tau$). $N_{\mathrm{seg}}$ is the actual number of segments in the current configuration, which fluctuates during updates. $N_{\mathrm{seg}}^{\max}$ is the initially prescribed maximum number of segments, which should be large enough to accommodate all possible values of $N_{\mathrm{seg}}$. Times and lengths are stored as integers in units of $\delta_\tau$ (see Sec.~\ref{subsec:CTReps}), and multiplying them by $\delta_\tau$ gives imaginary-time coordinates and lengths. Below, we list all the 13 integer arrays.

\begin{enumerate}
   \item \textit{Index-to-label map} (size $N_{\mathrm{seg}}^{\max}$). \\
   Its element $\mathsf{InxLab}[a]$ stores the label of the segment with index $a$. The first $N_{\mathrm{seg}}$ entries hold the labels of all segments in the current configuration, and the remaining entries hold unused labels available for new segments.

   \item \textit{Label-to-index map} (size $N_{\mathrm{seg}}^{\max}$). \\
   Its element $\mathsf{LabInx}[\kappa]$ stores the index of the segment $\kappa$. Arrays 1 and 2 are inverse maps between indices and labels.

   \item \textit{Segment sites} (size $N_{\mathrm{seg}}^{\max}$). \\
   Its element $\mathsf{SgSite}[\kappa]$ stores the site $i$ of the segment $\kappa$.

   \item \textit{Segment spins} (size $N_{\mathrm{seg}}^{\max}$). \\
   Its element $\mathsf{SgSpin}[\kappa]$ stores the spin, $+1$ or $-1$, of the segment $\kappa$.
   
   \item \textit{Segment beginning coordinates} (size $N_{\mathrm{seg}}^{\max}$). \\
   Its element $\mathsf{TauBgn}[\kappa]$ stores the integer-grid coordinate at which the segment $\kappa$ begins. It changes whenever this beginning boundary moves.

   \item \textit{Segment lengths} (size $N_{\mathrm{seg}}^{\max}$). \\
   Its element $\mathsf{TauLgt}[\kappa]$ stores the integer length of segment $\kappa$. The corresponding physical imaginary-time length reads $l_\kappa$$\,=\delta_\tau\mathsf{TauLgt}[\kappa]$.

   \item \textit{Previous-segment labels} (size $N_{\mathrm{seg}}^{\max}$). \\
   Its element $\mathsf{PrevLab}[\kappa]$ stores the label of the segment immediately preceding the element $\kappa$ on the same periodic worldline.

   \item \textit{Next-segment labels} (size $N_{\mathrm{seg}}^{\max}$). \\
   Its element $\mathsf{NextLab}[\kappa]$ stores the label of the segment immediately following the element $\kappa$ on the same periodic worldline. Arrays 7 and 8 link the segments of each worldline into a circular list on the imaginary-time axis. For a worldline with only one segment, we have $\mathsf{PrevLab}[\kappa]=\mathsf{NextLab}[\kappa]=\kappa$.

   \item \textit{Segment labels at imaginary time $\tau=0$} (size $N_s$). \\
   Its element $\mathsf{SgTeq0}[i]$ stores the label of the segment containing $\tau=0$ on the $i$-th worldline. It is the starting point for traversing that worldline and also answers search requests at $\tau=0$.

   \item \textit{Spins at imaginary time $\tau=0$} (size $N_s$). \\
   Its element $\mathsf{SpinTeq0}[i]$ stores the spin at $\tau=0$ on worldline $i$.

   \item \textit{Segment counts} (size $N_s$). \\
   Its element $\mathsf{SegCnt}[i]$ stores $N_i$, the number of segments on the $i$-th worldline.

   \item \textit{Partition coordinates} (size $N_{\mathrm{part}}$). \\
   This array is used in searching the segment containing a given imaginary-time point. Each worldline is divided into $N_{\mathrm{part}}$ partitions. Its element $\mathsf{PartCd}[p]$ stores the starting point $n_p=(p-1)K+1$ of the partition $p$. All sites use the same boundaries, so this one-dimensional array is shared by all $N_s$ sites.

   \item \textit{Partition lookup labels} (size $N_s\times N_{\mathrm{part}}$). \\
   This array is used in quickly searching the segment containing a given imaginary-time point. Its element $\mathsf{Lookup}[i,p]$ stores the label of the segment containing the starting point of each partition $p$ on the $i$-th worldline. The search in Sec.~\ref{subsec:search} starts from this segment (see Fig.~\ref{Fig:segment_lookup}).
\end{enumerate}

We initially set $\mathsf{InxLab}[a]=a$ and $\mathsf{LabInx}[\kappa]=\kappa$. Suppose that the segment with label 4 is removed from a list of nine segments. The label at the last occupied index, 9, is moved to index 4, and label 4 is moved to index 9, the first unused position. Hence $\mathsf{InxLab}[4]=9$, $\mathsf{LabInx}[9]=4$, and $N_{\mathrm{seg}}=8$. The records of segment 9 are still accessed through label 9, so its index changes while its label does not, and the maps remain inverse:
\begin{equation}
   \mathsf{LabInx}[\mathsf{InxLab}[a]]=a .
\end{equation}
A new segment takes the label at index $N_{\mathrm{seg}}+1$, the first unused position, and $N_{\mathrm{seg}}$ increases by one. In the example above, the next new segment therefore reuses label 4. Arrays 7 and 8 of the neighboring segments are revised whenever a segment is inserted or removed, and arrays 9--11 are updated whenever a flip changes them.

\subsection{Partition-assisted segment search}
\label{subsec:search}

\begin{figure}[t]
\includegraphics[width=0.99\columnwidth]{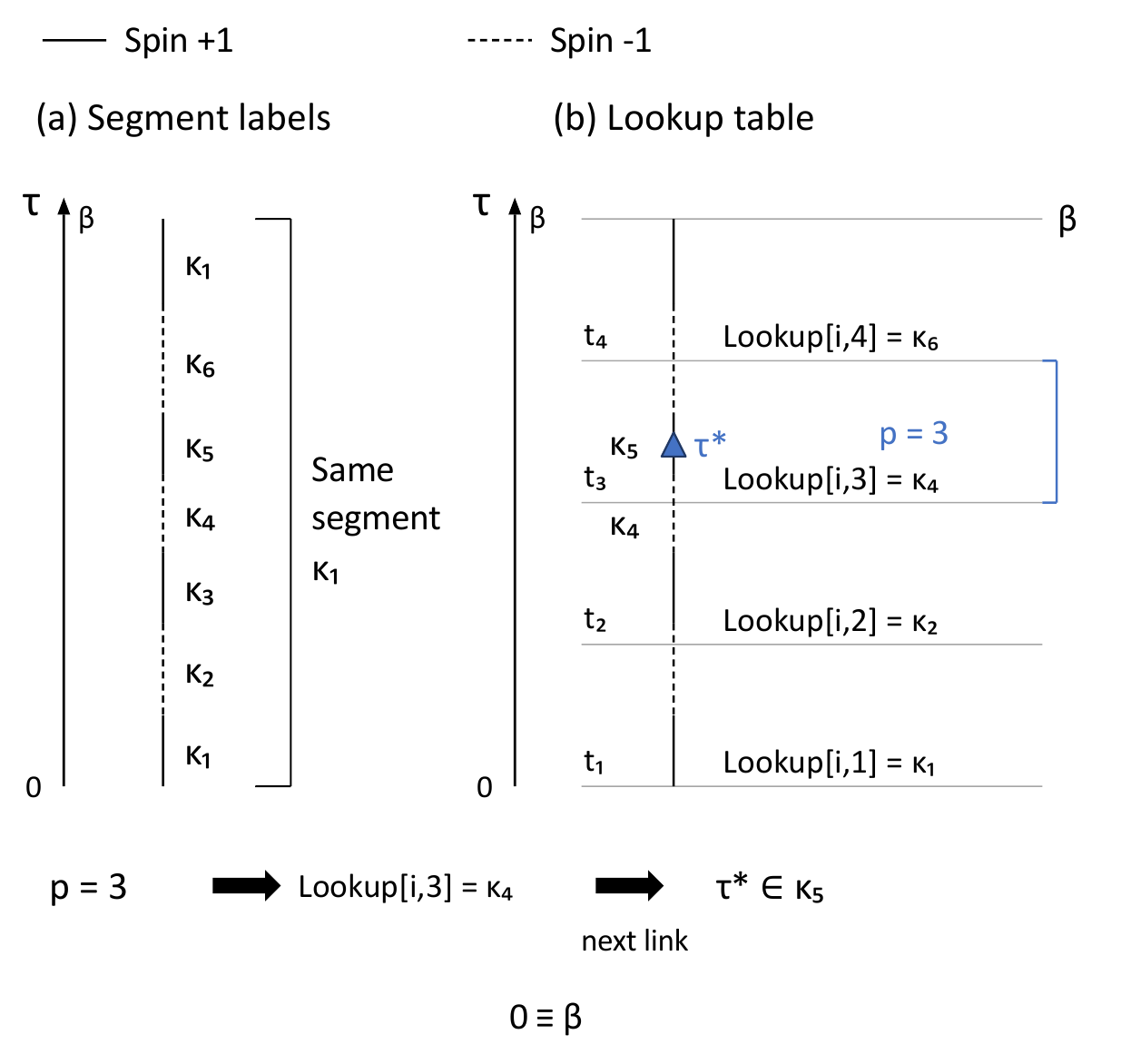}
\caption{Segment labels and partition-assisted search on one worldline. Imaginary time increases upward, with $0\equiv\beta$. Solid and dashed lines denote segments with spins $+1$ and $-1$, respectively. (a) The top and bottom pieces labeled $\kappa_1$ form one segment. (b) For each partition $p$, $\mathsf{Lookup}[i,p]$ stores the label of the segment containing its first grid point $t_p$. The blue triangle marks the requested point $\tau^\star$ in partition 3. The search starts from $\mathsf{Lookup}[i,3]=\kappa_4$, which does not contain $\tau^\star$, and advances to $\mathsf{NextLab}[\kappa_4]=\kappa_5$, which does. The two segments visited by the search are labeled beside the worldline. Partition boundaries are shown schematically.}
\label{Fig:segment_lookup}
\end{figure}

\begin{figure}[t]
\includegraphics[width=0.98\columnwidth]{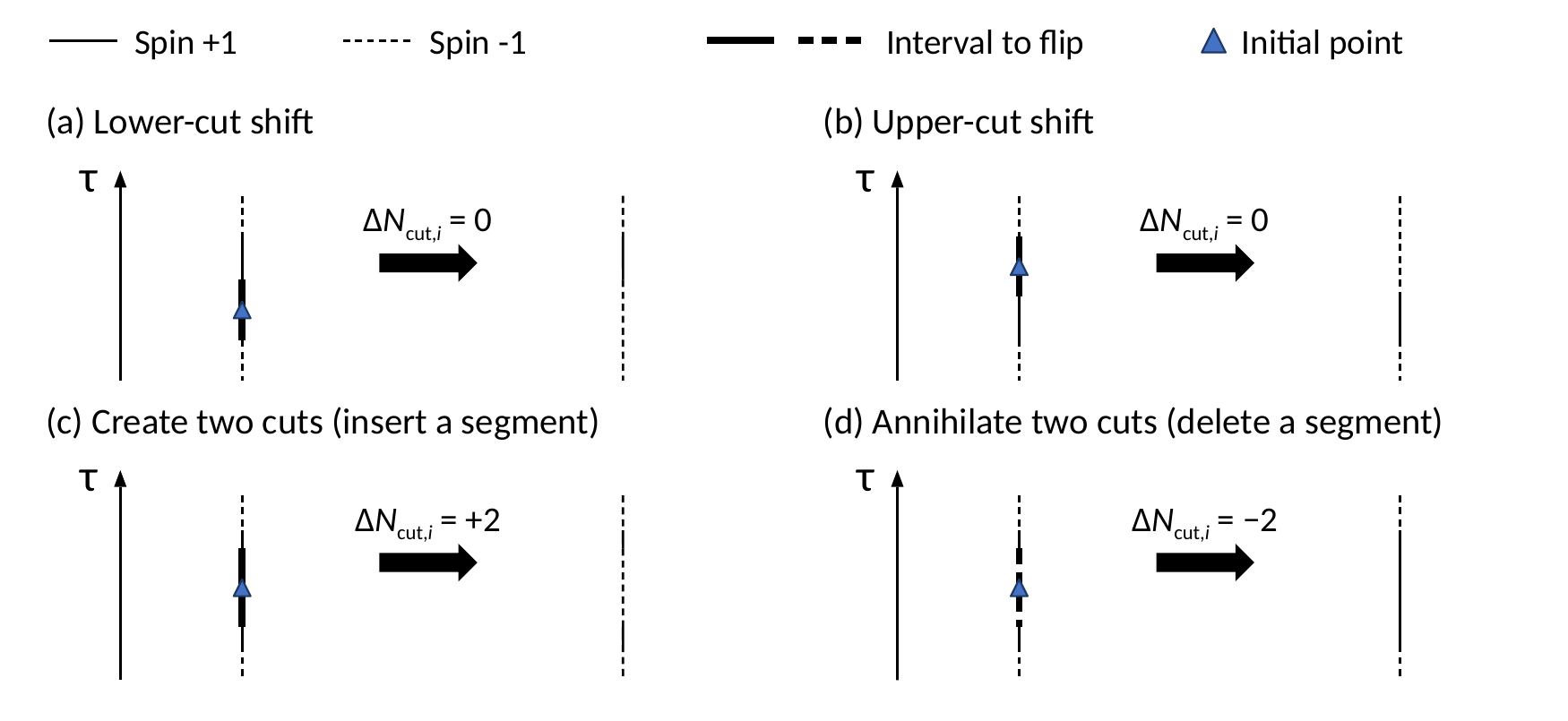}
\caption{Four local cut changes on one periodic worldline. Each panel shows the configuration before (left) and after (right) the flip of a range shorter than $\beta$. Imaginary time increases upward. Solid and dashed lines denote spins $+1$ and $-1$, respectively, thick lines mark the range to be flipped, and blue triangles mark the initial points. (a) Lower-cut shift and (b) upper-cut shift, $\Delta N_{\mathrm{cut},i}=0$. (c) Creation of two cuts, $\Delta N_{\mathrm{cut},i}=+2$. (d) Annihilation of two cuts, $\Delta N_{\mathrm{cut},i}=-2$. In (c) and (d), the segment count changes by one if the worldline is uniform before or after the flip, respectively, and by two otherwise.}
\label{Fig:segment_reconnections}
\end{figure}

To locate the segment containing a point $(i,\tau)$, we use the $N_{\mathrm{part}}$ partitions introduced in Sec.~\ref{subsec:CTReps}. If the total number $\mathcal M=\beta/\delta_\tau$ of intervals is not divisible by $K$, the last partition absorbs the remainder. One segment may span several partitions, and one partition may contain several segments. A segment contains its beginning grid point but not its ending grid point, so a point at a cut belongs to the segment that begins there.

A positive grid index $n$ ($\tau=n\delta_\tau$) belongs to partition
\begin{equation}
p=\min\big(\bm{\lceil} n/K \bm{\rceil}, N_{\mathrm{part}}\big),
\label{Eq:partition_index}
\end{equation}
where the ceiling function $\bm{\lceil}x\bm{\rceil}$ returns the smallest integer greater than or equal to $x$. For a point $(i,\tau)$ with $\tau>0$, Eq.~\eqref{Eq:partition_index} gives its partition $p$. The search then proceeds from the segment $\mathsf{Lookup}[i,p]$ and follows $\mathsf{NextLab}$ until it reaches the segment containing $\tau$, whose label is returned. Figure~\ref{Fig:segment_lookup}(b) illustrates such a search for a given point $\tau^\star$ residing in partition 3. The search starts from $\mathsf{Lookup}[i,3]=\kappa_4$ and reaches $\kappa_5$ after one $\mathsf{NextLab}$ step. A request at $\tau=0$ is answered directly by array 9. A flip can move cuts and insert or remove segments (Sec.~\ref{subsec:reconnections}). The array $\mathsf{Lookup}$ is then updated wherever the first grid point of a partition lies in a segment with a different label. The array $\mathsf{PartCd}$ storing these first grid points are fixed at initialization and do not change during updates.

\subsection{Four local reconnections}
\label{subsec:reconnections}

Upon an accepted update, the entire cluster ranges are flipped simultaneously (see Sec.~\ref{subsec:Imple_details}). Each range lies within a single segment $\kappa$, because the cluster growth along the imaginary-time direction must stop at the first cut, and it may cover part or all of the segment $\kappa$. For a range shorter than $\beta$, the flip changes the cuts on the $i$-th worldline in one of the following four manners, as listed in Sec.~\ref{subsubsec:TauWolffScheme} and shown in Fig.~\ref{Fig:segment_reconnections}.

(i) Lower-cut shift [see Fig.~\ref{Fig:segment_reconnections}(a)]. The range starts at the lower cut of the segment $\kappa$ and ends inside $\kappa$. After the flip, it carries the spin of the preceding segment, so the cut moves to the end of the range. The preceding segment is extended and $\kappa$ is shortened. It does not change the total number of cuts, i.e., $\Delta N_{\mathrm{cut},i}=0$, and $\kappa$ keeps its label.

(ii) Upper-cut shift [see Fig.~\ref{Fig:segment_reconnections}(b)]. The range starts inside the segment $\kappa$ and ends at its upper cut. Thus the cut moves to the beginning of the range, the following segment is extended, and $\kappa$ is shortened. It does not change the total number of cuts, i.e., $\Delta N_{\mathrm{cut},i}=0$, and $\kappa$ keeps its label.

(iii) Creation of two cuts [see Fig.~\ref{Fig:segment_reconnections}(c)]. Neither end of the range lies at a cut, so the flip creates two cuts, namely $\Delta N_{\mathrm{cut},i}=+2$, and the flipped range is inserted into the segment $\kappa$ as a new segment. On a worldline with cuts, this new segment splits $\kappa$ into two remaining pieces. The piece below the range keeps the label $\kappa$, and the piece above it receives another new label, which thus also increase two segments as $\Delta N_i=+2$. On a worldline with only one segment, the two pieces are connected through the periodic boundary and remain one segment with the label $\kappa$, which changes $N_i$ from 1 to 2.

(iv) Annihilation of two cuts [see Fig.~\ref{Fig:segment_reconnections}(d)]. Here the range covers all of the segment $\kappa$ on a worldline with cuts. After the flip, $\kappa$ has the same spin as its preceding and following segments, so both of its cuts disappear, namely $\Delta N_{\mathrm{cut},i}=-2$, and $\kappa$ is deleted. For $N_i\ge4$, the two neighbors are distinct and merge into one segment. The preceding segment keeps its label and extends across $\kappa$ and the following segment, whose records are removed, yielding $\Delta N_i=-2$. For $N_i=2$, the two neighbors are the same segment. Only the record of $\kappa$ is removed, and the worldline now only has one segment.

Thus we have $\Delta N_i=\Delta N_{\mathrm{cut},i}$, except when the worldline only has one segment before case (iii) or after case (iv), where $|\Delta N_i|=1$. Flipping an entire uniform worldline changes neither count. It reverses the spin stored in arrays 4 and 10, and $\kappa$ keeps its label, its length $\beta$, and its self-links. A range that crosses the periodic boundary point at $\tau=0\equiv\beta$ is treated as one connected interval, and the same rules apply. After each flip in an accepted update, the affected segment records, links, label maps, site information, and lookup labels are updated.

\bibliography{ContinuousRef}

\begin{thebibliography}{66}
\bibitem [{Cum()}]{CumuSample}%
  \BibitemOpen
  \href@noop {} {}\bibinfo {note} {Here we adopt the inverse transform sampling to obtain the integer $n$. Since $\mathcal{P}_{\tau}(n)=1 - (p_{\tau}^{\rm W})^n$ increases monotonically from 0 to 1 with increasing $n$, we draw a uniform random number $r$ ($0<r<1$) and determine $n$ as the smallest integer satisfying $r\le \mathcal{P}_{\tau}(n)$. Solving this inequality for $n$ gives $n_{\tau}=1+\bm{[}{\rm ln}(1-r)/{\rm ln}(p_{\tau}^{\rm W})\bm{]}$. Since $(1-r)$ is also uniformly distributed whenever $r$ is, the factor $(1-r)$ in in the expression for $n_{\tau}$ can be replaced by $r$ without changing the distribution of $n$. This leads to the solution $n_{\tau}=1+\bm{[}{\rm ln}(r)/{\rm ln}(p_{\tau}^{\rm W})\bm{]}$, which is the one used in this work. A similar strategy is applied to solve for $n_{\mathbf{r}}$ from the distribution $\mathcal{P}_{\mathbf{r}}(n)$, and the same inverse transform sampling yields the continuous lengths $l_{\tau}$ and $l_{\mathbf{r}}$ in Eqs.~(\ref{Eq:SampleLtau}) and~(\ref{Eq:SampleLr}) for CT-QMC simulations.}\BibitemShut {Stop}%
\end{thebibliography}
\end{document}